\PassOptionsToPackage{unicode}{hyperref}
\PassOptionsToPackage{hyphens}{url}
\documentclass[
  11pt,
]{article}
\usepackage{amsmath,amssymb}
\usepackage{iftex}
\ifPDFTeX
  \usepackage[T1]{fontenc}
  \usepackage[utf8]{inputenc}
  \usepackage{textcomp} 
\else 
  \usepackage{unicode-math} 
  \defaultfontfeatures{Scale=MatchLowercase}
  \defaultfontfeatures[\rmfamily]{Ligatures=TeX,Scale=1}
\fi
\usepackage{lmodern}
\ifPDFTeX\else
\fi
\IfFileExists{upquote.sty}{\usepackage{upquote}}{}
\IfFileExists{microtype.sty}{
  \usepackage[]{microtype}
  \UseMicrotypeSet[protrusion]{basicmath} 
}{}
\makeatletter
\@ifundefined{KOMAClassName}{
  \IfFileExists{parskip.sty}{%
    \usepackage{parskip}
  }{
    \setlength{\parindent}{0pt}
    \setlength{\parskip}{6pt plus 2pt minus 1pt}}
}{
  \KOMAoptions{parskip=half}}
\makeatother
\usepackage{xcolor}
\usepackage[margin=2.5cm]{geometry}
\usepackage{graphicx}
\makeatletter
\def\maxwidth{\ifdim\Gin@nat@width>\linewidth\linewidth\else\Gin@nat@width\fi}
\def\maxheight{\ifdim\Gin@nat@height>\textheight\textheight\else\Gin@nat@height\fi}
\makeatother
\setkeys{Gin}{width=\maxwidth,height=\maxheight,keepaspectratio}
\makeatletter
\def\fps@figure{htbp}
\makeatother
\providecommand{\tightlist}{%
  \setlength{\itemsep}{0pt}\setlength{\parskip}{0pt}}
\usepackage{amsmath,amssymb,amsthm,mathtools,bm}
\usepackage{booktabs,multirow,graphicx}
\usepackage[section]{placeins}
\usepackage{enumitem}
\usepackage{microtype}
\newsavebox{\cepbox}
\newcommand{\fitwidth}[1]{\sbox{\cepbox}{#1}\ifdim\wd\cepbox>\linewidth\resizebox{\linewidth}{!}{\usebox{\cepbox}}\else\usebox{\cepbox}\fi}
\usepackage[skip=4pt]{caption}
\AtBeginDocument{\setcounter{secnumdepth}{3}}

\newtheorem{theorem}{Theorem}
\newtheorem{proposition}[theorem]{Proposition}
\newtheorem{lemma}[theorem]{Lemma}

\newtheorem*{lemmaA}{Lemma A}
\theoremstyle{definition}
\newtheorem{definition}[theorem]{Definition}
\newtheorem{assumption}{Assumption}

\theoremstyle{remark}
\newtheorem{remark}[theorem]{Remark}

\newcommand{\R}{\mathbb{R}}
\newcommand{\E}{\mathbb{E}}
\newcommand{\A}{\mathcal{A}}
\newcommand{\ellrec}{\ell^{\mathrm{rec}}}
\newcommand{\bt}{\tilde\beta}
\DeclareMathOperator*{\argmax}{arg\,max}
\DeclareMathOperator*{\argmin}{arg\,min}

\AtBeginDocument{\author{Giovanni Tricella\\[2pt]
  {\small Laboratory of Clinical Data Science, Department of Medical Epidemiology,}\\ 
  {\small Mario Negri Institute for Pharmacological Research IRCCS, Ranica, Italy.}\\
  {\small\texttt{giovanni.tricella@marionegri.it}}\\[6pt]
}}
\ifLuaTeX
  \usepackage{selnolig}  
\fi
\usepackage[numbers,sort,compress]{natbib}
\IfFileExists{bookmark.sty}{\usepackage{bookmark}}{\usepackage{hyperref}}
\IfFileExists{xurl.sty}{\usepackage{xurl}}{} 
\hypersetup{
  pdftitle={Calibration-Enhancing Penalization for logistic regression: existence, uniqueness, asymptotics and computation},
  hidelinks,
  pdfcreator={LaTeX via pandoc}}

\title{Calibration-Enhancing Penalization for logistic regression:
\texorpdfstring{\\}{}existence, uniqueness, asymptotics and computation}
\author{}
\date{\vspace{-2.5em}}

\begin{document}
\maketitle

\begin{abstract}
\emph{Calibration-Enhancing Penalization} (CEP) is an estimator of the coefficients of a linear logistic model, an
alternative to maximum likelihood. It maximises the log-likelihood minus a weighted aggregate of recalibration
gains: for each covariate, the gain in log-likelihood achieved by a parametric recalibration model that transforms
the linear predictor in interaction with that covariate. The criterion is a saddle point of a sum of per-observation
terms, so the estimator solves stacked estimating equations, and the fitted model remains a linear logistic model in
the original covariates. We establish under which conditions the estimator is valid. A maximiser exists for every
weight. Under correct specification the true parameter is the unique maximiser of the population criterion for every
weight, and the estimator is consistent for fixed, growing and relative weights and, with the mean aggregate, asymptotically
normal, asymptotically no more efficient than maximum likelihood, and unique with probability tending to one for
weights of smaller order than $n$. These results need no regularisation of the recalibration fits when the recalibration designs have full
rank at the truth; a small ridge on the recalibration coefficients is needed only where those designs lose rank, and
in our theory under misspecification, where the estimator converges to a pseudo-true parameter with a sandwich
variance. An exact-Hessian continuation algorithm with a global search computes the estimator and is implemented in
an R package. In simulations under correct specification the variance exceeded that of maximum likelihood by
$8$\% at $n=1{,}000$ and by
$1$\% at $n=16{,}000$, sandwich
confidence intervals covered $94.4$--$96.2$\% on average, and the solutions computed without ridge and
with the default ridge differed by at most $0.02$ standard errors. Under misspecification CEP
reduced the global miscalibration statistic (the likelihood-ratio gain of recalibrating the linear predictor on test
data) in most designs at a small cost in log-loss, while its effect on covariate-dependent miscalibration was less
consistent and could be unfavourable: in the Adult income data the global statistic fell by
$67$\% at a cost of $2.8$ thousandths in
log-loss and the covariate-dependent part rose by $46$\%, whereas CEP changed
little in a model for 30-day mortality after myocardial infarction that showed little miscalibration. For a fixed
relative weight the absolute penalty grows with $n$, a regime that the uniqueness results do not cover.
\end{abstract}

\section{Introduction}\label{sec:intro}

A probabilistic classifier is calibrated when, among subjects who
receive predicted probability \(p\), the event occurs with frequency
\(p\). In clinical prediction calibration is required not only overall
but within clinically relevant subgroups \citep{vancalster2016}. For
logistic regression fitted by maximum likelihood (ML), the score
equations \(\sum_i (y_i-\hat p_i)x_i=0\) imply calibration in the large
and orthogonality of the residuals to every covariate, a property known
in the fairness literature as multi-accuracy over linear functions
\citep{hebertjohnson2018}. They do not imply calibration of the slope
within subgroups: under misspecification, predictions can be too extreme
in one subgroup and not extreme enough in another.

Calibration is usually \emph{assessed} after fitting: by the logistic
recalibration of \citet{cox1958},
\(\operatorname{logit} P(Y=1)=a+b\,\hat\eta\), by its polynomial
extension used in the calibration belt and the GiViTI calibration test
\citep{finazzi2011,nattino2014}, or by reliability diagrams based on
isotonic regression \citep{dimitriadis2021}. Here the same recalibration
models are used to \emph{estimate}. We maximise the log-likelihood minus
a weight \(\lambda\) times the \emph{recalibration gain} of the model:
the gain in log-likelihood achieved by a recalibration model that
transforms the linear predictor in interaction with one covariate,
computed for each covariate in turn and averaged, and follow the
solution along increasing \(\lambda\) from the ML fit, a continuation
(homotopy) method \citep{allgower1990} as in regularisation paths
\citep{efron2004,park2007}. We regard CEP as an estimator, not as a loss
for predictions. Maximum likelihood selects, within the linear logistic
family, the most likely model; CEP selects a model that is likely and,
at the same time, leaves little to gain from recalibration. When the
linear logistic model is correct the two criteria single out the same
parameter, the true one, for every weight of the penalty
(Lemma\nobreakspace{}\ref{lem:ident}): CEP reaches the true model by
another estimating principle. The first question we address is therefore
one of validity: under which conditions the estimator exists, is
consistent and asymptotically normal, what it costs in efficiency, when
it is unique, and whether it can be computed reliably. The second
question is what the estimator does when the model is misspecified,
where it no longer estimates the Kullback--Leibler projection but a
parameter that trades likelihood for calibration: whether a
recalibration-based penalty can improve calibration while retaining the
original linear logistic model, and how the improvement is distributed
between the global miscalibration, shared by all subgroups, and the
covariate-dependent miscalibration that differs between them. The answer
to the second question, developed below, is that the global part is the
one most reliably reduced, while the effect on the covariate-dependent
part depends on the form of the misspecification and can be
unfavourable. The ML score equations ensure calibration in the large
within each level of an included binary covariate. However, differences
in calibration slope or curvature between subgroups cannot generally be
eliminated by changing the coefficients of a logistic model that does
not contain the corresponding interactions, whereas the miscalibration
shared by all subgroups can be traded against the likelihood.
Recalibration gains also depend on subgroup prevalence
(Section\nobreakspace{}\ref{sec:groups}).

\paragraph{Recalibration and model updating.}

With no ridge, twice the recalibration gain is the likelihood-ratio
statistic of classical recalibration and link tests: the linear
recalibration of \citet{cox1958}, the goodness-of-link test of
\citet{pregibon1980}, the generalised logistic models of
\citet{stukel1988} and the polynomial calibration belt and test
\citep{finazzi2011,nattino2014,nattino2016}. The interaction with a
covariate corresponds to model updating by revision or extension, whose
closed testing procedure compares the same nested models
\citep{steyerberg2004,vergouwe2017}. Uniform shrinkage of the slopes by
a cross-validated calibration slope is the classical correction of
optimism within the linear model \citep{copas1983,vanhouwelingen1990}.

\paragraph{Multicalibration and calibration-aware estimation.}

In the machine-learning literature the moment conditions
\(\sum_i(y_i-p_i)\varphi_c(\eta_i,x_{ij})=0\) that make the
recalibration gain vanish are low-degree multicalibration with group
functions \(\{1,x_j\}\) \citep{hebertjohnson2018,kim2019,gopalan2022},
and the recalibration gain is the post-processing gap of
\citet{blasiok2023} restricted to a parametric family of recalibrations.
Multicalibration is usually obtained by post-processing
\citep{pfisterer2021,barda2021,tax2025}; calibration has also been added
to training losses through kernel measures \citep{kumar2018}, including
measures conditional on a group variable \citep{marx2023}, and through
fairness regularisers \citep{kamishima2012}. CEP differs in three
respects: the penalty is a likelihood-ratio statistic with an
interpretable scale; the fitted model remains a linear logistic model
with interpretable coefficients, which the recalibrated or revised model
is not; and the estimator comes with existence, consistency and
distributional theory. The criterion is a max-min problem, since \(S_j\)
is itself a maximum over recalibrations, a structure also used to
analyse multicalibration \citep{haghtalab2023}; near the truth the
penalty is a quadratic form in moment conditions, so CEP combines
likelihood and the generalised method of moments
\citep{hansen1982,qin1994,chatterjee2016}. Because logistic regression
on tabular data is often close to multicalibrated \citep{hansen2024},
modest gains are expected.

The penalty is not concave, is invariant to the scale of the slopes when
no ridge is used, and is singular at the intercept-only model, so
existence, uniqueness and consistency are not automatic. Our
contributions are:

\begin{enumerate}[leftmargin=*]
\item the estimator, for recalibration families nested on the identity, its saddle-point form and the structure of
the penalty (Sections\nobreakspace{}\ref{sec:setup}--\ref{sec:structure} and\nobreakspace{}\ref{sec:families});
\item its validity: existence for every weight, identification of the true parameter for every weight, consistency
in every regime of the weight, asymptotic normality with an efficiency comparison, and a sandwich variance under
misspecification, where the results under correct specification do not need the ridge
(Sections\nobreakspace{}\ref{sec:existence} and\nobreakspace{}\ref{sec:consistency});
\item conditions for uniqueness and an exact-Hessian continuation algorithm with a global search, in an R package
(Sections\nobreakspace{}\ref{sec:uniqueness} and\nobreakspace{}\ref{sec:algorithm});
\item numerical evidence on accuracy, coverage, the global search and the role of the ridge
(Section\nobreakspace{}\ref{sec:simulations}), and an empirical study of the effect on calibration under
misspecification, against alternative approaches, in simulations and two applications
(Sections\nobreakspace{}\ref{sec:calib}--\ref{sec:adult}).
\end{enumerate}

Proofs not given in the main text are in
Appendix\nobreakspace{}\ref{app:proofs}. The supplementary appendices
treat monotone families, the maximum aggregate, whose solution path is
piecewise smooth, numerical values of the asymptotic efficiency, and a
variant with frozen features. Appendix\nobreakspace{}\ref{app:proofs}
also contains the auxiliary Lemma\nobreakspace{}A, which replaces the
ridge by a rank condition.

\section{Setup}\label{sec:setup}

\subsection{Model and likelihood}

We observe i.i.d.~pairs \((x_i,y_i)\), \(i=1,\dots,n\), with
\(y_i\in\{0,1\}\) and \(x_i\in\R^{p+1}\) including a constant. Write
\(\beta=(\beta_0,\bt)\), \(\eta_i=x_i^\top\beta\),
\(\sigma(t)=1/(1+e^{-t})\), \(\ell_1(y,t)=yt-\log(1+e^t)\) and
\begin{equation}
\ell_n(\beta)=\sum_{i=1}^n \ell_1(y_i,x_i^\top\beta),\qquad
\nabla\ell_n=X^\top(y-p),\qquad \nabla^2\ell_n=-X^\top WX,
\end{equation} with \(W=\operatorname{diag}\{p_i(1-p_i)\}\). Because the
logit link is canonical, \(\ell_n\) is strictly concave when \(X\) has
full rank. Let \(\hat\beta\) denote the ML estimate and
\(\ell_{\rm null}\) the maximised log-likelihood of the intercept-only
model.

\subsection{Recalibration families and recalibration gain}
\begin{definition}[Recalibration family]
For a covariate index $j$, a recalibration family is a set of maps
$g_\theta(\eta,x_j)=\eta+\sum_{c=1}^{q}\theta_c\varphi_c(\eta,x_j)$, $\theta\in\Theta_j$, with $0\in\Theta_j$; the
identity is obtained at $\theta=0$.
\end{definition}

The main examples use a standardised predictor \(t=(\eta-m_0)/s_0\) and
a standardised covariate \(\tilde x_j=(x_j-\bar x_j)/{\rm sd}(x_j)\),
with the basis
\(\varphi\in\{t^k,\ \tilde x_jt^k,\ (t-\kappa_l)_+^m,\ \tilde x_j(t-\kappa_l)_+^m\}\),
\(k=0,\dots,m\), \(l=1,\dots,K\): polynomials (\(K=0\)), splines of
degree \(m\) with \(K\) fixed knots, and their monotone versions
(Section\nobreakspace{}\ref{sec:families}). The constants \((m_0,s_0)\)
are the mean and standard deviation of the ML linear predictor and are
kept fixed when \(\beta\) varies; the knots are quantiles of the ML
linear predictor. Each family has two sets of coefficients, one for the
transformation and one for its interaction with \(x_j\).

\begin{definition}[Recalibration gain]
For a ridge $\varepsilon\ge0$, the recalibration gain of $\beta$ for family $j$ is
\begin{equation}\label{eq:S}
S_j(\beta)=\ellrec_j(\beta)-\ell_n(\beta),\qquad
\ellrec_j(\beta)=\sup_{\theta\in\Theta_j}h_j(\beta,\theta),\qquad
h_j(\beta,\theta)=\sum_{i=1}^n\ell_1\{y_i,g_\theta(x_i^\top\beta,x_{ij})\}-\frac{\varepsilon n}{2}\Vert\theta\Vert^2 .
\end{equation}
\end{definition}

\paragraph{What $S_j$ measures.}

Three notions of calibration should be kept apart. A model with
predicted probability \(p(X)\) is \emph{calibrated} if
\(P\{Y=1\mid p(X)\}=p(X)\); it is \emph{calibrated in the subgroups of a
covariate} \(X_j\) if \(P\{Y=1\mid p(X),X_j\}=p(X)\), which for a
continuous \(X_j\) is a conditional statement and for a binary or
categorical \(X_j\) means calibration within each of its groups. The
recalibration gain measures neither directly. It is the improvement in
log-likelihood that the best member of one parametric family of
covariate-dependent recalibrations, \(\eta\mapsto g_\theta(\eta,x_j)\),
achieves over the identity. It is therefore relative to the family:
\(S_j=0\) (with \(\varepsilon=0\)) says that no member of the family
improves the fit, which is implied by calibration in the subgroups of
\(X_j\) but does not imply it. With the quadratic polynomial family,
\(S_j\) detects departures in intercept, slope and curvature of the
logit that vary linearly with \(x_j\); richer families detect more. We
call \(S_j\) a measure of miscalibration only in this family-relative
sense, and we evaluate the fitted models out of sample with statistics
that do not depend on the penalty
(Section\nobreakspace{}\ref{sec:simulations}).

Since \(\theta=0\) is admissible and pays nothing, \(S_j\ge 0\). With
\(\varepsilon=0\), \(2S_j\) is the likelihood-ratio statistic of the
recalibration test of family \(j\): this is the gain that defines the
estimator. With an isotonic family, \(S_j/n\) is the miscalibration
component of the CORP decomposition of the logarithmic score within
subgroups \citep{dimitriadis2021}; in general \(S_j/n\) estimates the
part of the reliability term of the decomposition of \citet{brocker2009}
that the family can capture
\citep{gneiting2007,brocker2012,gneiting2023}. The in-sample estimate is
biased upwards: under correct specification \(S_j(\hat\beta)\) is of
order one, not zero (Lemma\nobreakspace{}\ref{lem:quad}).

\paragraph{The role of the ridge.}

A ridge \(\varepsilon>0\) on the recalibration coefficients is a
regularisation of the inner problem, not part of the notion of
calibration. For an unconstrained family (\(\Theta_j=\R^{q_j}\)) and
every \(\varepsilon\ge0\), \(S_j(\beta)=0\) if and only if the
recalibration scores
\(m_j(\beta)=\sum_i(y_i-p_i)\varphi(\eta_i,x_{ij})\) vanish, because
\(h_j(\beta,\cdot)\) is concave and differentiable and its gradient at
\(\theta=0\) is \(m_j(\beta)\) whatever \(\varepsilon\); these are the
degree-\(m\) multicalibration constraints with group functions
\(\{1,x_j\}\) in the logit scale \citep{gopalan2022}. The ridge
therefore does not change which parameters are calibrated with respect
to the family. It changes the size of a gain that is not zero, which is
never larger than with \(\varepsilon=0\) and depends on the
parameterisation of \(\theta\); near the truth it changes the weighting
matrix of a quadratic form in the scores, not the scores
(Lemma\nobreakspace{}\ref{lem:quad}). Under correct specification the
asymptotic results of Sections\nobreakspace{}\ref{sec:consistency}
and\nobreakspace{}\ref{sec:uniqueness} hold with \(\varepsilon=0\) when
the recalibration designs have full rank at the truth
(Assumption\nobreakspace{}\ref{ass:rank}). What the ridge provides is
smoothness of the gain and bounded recalibration coefficients at
parameter values where those designs lose rank
(Proposition\nobreakspace{}\ref{prop:ridge}); we use it for the
localisation results that involve such values
(Lemma\nobreakspace{}\ref{lem:uniform} and
Proposition\nobreakspace{}\ref{prop:lamstar}), for the theory under
misspecification (Theorem\nobreakspace{}\ref{thm:misspec}) and for the
maximum aggregate (Appendix\nobreakspace{}\ref{sec:minimax}). In
computation we use \(\varepsilon=10^{-3}\) as a safeguard;
Section\nobreakspace{}\ref{sec:ridge} compares the solutions with those
obtained with \(\varepsilon=0\).

\subsection{The CEP estimator}

We use one family for each covariate, so that the number of families
\(N\) equals the number \(p\) of covariates (several families per
covariate, or none for some covariates, are allowed by the theory).
Given an aggregate \(\A\) of the \(N\) recalibration gains, the CEP
estimator is \begin{equation}\label{eq:cep}
\hat\beta_\lambda=\argmax_{\beta}\ M_n(\beta),\qquad M_n(\beta)=\ell_n(\beta)-\lambda R(\beta),\qquad
R(\beta)=\A\{S_1(\beta),\dots,S_N(\beta)\}.
\end{equation} The penalty \(R\) is the aggregated recalibration gain;
where no confusion arises we also write \(\A(\beta)\) for \(R(\beta)\).

\paragraph{CEP as an estimator defined by estimating equations.}

Because each gain is a maximum over recalibration coefficients, the
criterion is a saddle point. For the mean aggregate, with
\(\theta=(\theta_1,\dots,\theta_N)\), \begin{equation}\label{eq:saddle}
\begin{aligned}
M_n(\beta)&=\min_{\theta}\sum_{i=1}^n m_i(\beta,\theta),\\
m_i(\beta,\theta)&=(1+\lambda)\,\ell_1(y_i,x_i^\top\beta)-\frac\lambda N\sum_{j=1}^N\Bigl[\ell_1\{y_i,g_{\theta_j}(x_i^\top\beta,x_{ij})\}-\frac\varepsilon2\Vert\theta_j\Vert^2\Bigr],
\end{aligned}
\end{equation} a sum of per-observation terms that is maximised in
\(\beta\) and minimised in \(\theta\). At an interior solution
\((\hat\beta_\lambda,\hat\theta)\) solves the stacked equations
\(\sum_i\partial_\beta m_i=0\) and, for every \(j\),
\(\sum_i\varphi(\eta_i,x_{ij})\{y_i-\sigma(r_{ij})\}-\varepsilon n\theta_j=0\),
with \(r_{ij}\) the recalibrated predictor. CEP is thus an M-estimator
in the broad sense of an estimator defined by estimating equations, with
the recalibration coefficients as nuisance parameters; the constants of
the standardisation and, for a relative weight, the reference weight
defined below are further estimated components
(Theorem\nobreakspace{}\ref{thm:misspec}). It is not a penalised
likelihood with a fixed penalty function, and it is not a scoring rule
for predictions: the per-observation terms depend on \(\theta\), and the
criterion is additive only jointly in \((\beta,\theta)\).

The estimator we recommend, and the one used in the main simulations,
takes the mean of the \(S_j\), a quadratic polynomial family in the
standardised predictor interacting with each standardised covariate, and
a relative weight \(\kappa\) (defined below) that expresses how much
likelihood the user is willing to trade; the recalibration fits are
regularised with \(\varepsilon=10^{-3}\). The simulations of
Section\nobreakspace{}\ref{sec:simulations} study fixed weights between
\(0.1\) and \(0.5\); within a range chosen by the user, \(\kappa\) can
also be selected by cross-validation
(Section\nobreakspace{}\ref{sec:algorithm}). The other choices studied
in the paper are variations on this estimator. We consider three
aggregates: the mean; the weighted mean
\(\sum_j\omega_jS_j/\sum_j\omega_j\) with weights \(\omega_j>0\) fixed
before the fit (for instance proportional to \(S_j(\hat\beta)\)); and
the log-mean-exp \(\A_\tau(S)=\tau\log\{N^{-1}\sum_j e^{S_j/\tau}\}\), a
smoothed maximum with \(\max_jS_j-\tau\log N\le\A_\tau(S)\le\max_jS_j\).
All three are non-decreasing in each argument, translation equivariant
(\(\A(S+c)=\A(S)+c\)), satisfy \(\A(c,\dots,c)=c\), and therefore lie
between \(\min_jS_j\) and \(\max_jS_j\). The temperature \(\tau\) is
measured on the scale of \(S_j\), a difference of log-likelihoods. Under
misspecification \(S_j\) grows like \(n\), so with \(\tau\) fixed the
log-mean-exp behaves more and more like the maximum as \(n\) grows; a
temperature proportional to the sample size, \(\tau=\tau_0n\), keeps the
amount of smoothing fixed. The population counterparts are
\(L(\beta)=\E\,\ell_1(Y,X^\top\beta)\),
\(P_j(\beta)=\sup_\theta[\E\,\ell_1\{Y,g_\theta(X^\top\beta,X_j)\}-\frac\varepsilon2\Vert\theta\Vert^2]-L(\beta)\)
and \(Q_\lambda=L-\lambda\bar\A(P)\), where the population aggregate
\(\bar\A\) is the limit of \(\A(nP)/n\): \(\bar\A=\A\) for the mean and
the weighted mean; \(\bar\A=\max_j\) for the log-mean-exp with fixed
\(\tau\), because \(\A_\tau(S)/n=\A_{\tau/n}(S/n)\); and
\(\bar\A=\A_{\tau_0}\) for the log-mean-exp with \(\tau=\tau_0n\). The
weight \(\lambda\) has no natural unit, so we measure it against a
reference value computed at the ML fit, \begin{equation*}
\lambda_{\rm ref}=\frac{\ell_n(\hat\beta)-\ell_{\rm null}}{\A\{S(\hat\beta)\}},
\end{equation*} where \(\ell_{\rm null}\) is the log-likelihood of the
intercept-only model. At \(\lambda=\lambda_{\rm ref}\) the penalty at
the ML fit equals the whole gain in log-likelihood of the model over the
intercept-only fit; Section\nobreakspace{}\ref{sec:existence} shows that
for \(\lambda<\lambda_{\rm ref}\) no intercept-only fit can maximise
\(M_n\). We report the relative weight
\(\kappa=\lambda/\lambda_{\rm ref}\) (the R package returns
\(\lambda_{\rm ref}\) as \texttt{lambda\_ref}). The scale requires
\(R(\hat\beta)>0\). Since every aggregate lies between \(\min_jS_j\) and
\(\max_jS_j\), \(R(\hat\beta)=0\) only if no family improves the ML fit
at all; for unconstrained families this requires every recalibration
score to vanish at \(\hat\beta\), which has probability zero when the
features are not linear in \(x\) and the covariates are continuous. In
that case the ML fit is already a maximiser of \(M_n\) for every
\(\lambda\), because \(\ell_n(\beta)\le\ell_n(\hat\beta)\) and
\(R\ge0\); \(\lambda_{\rm ref}\) is undefined, and the software returns
the ML fit with a warning when a relative weight is requested; an
absolute weight \(\lambda\) can still be given.

\section{Structure of the penalty}\label{sec:structure}

The first fact is classical: it is the reason why the internal version
of the GiViTI calibration test starts at degree two \citep{nattino2016}.

\begin{proposition}[Linear recalibration does not alter the ML estimate]\label{prop:void}
Let the family be $g_{a,b}(\eta)=a+b\eta$, let $\varepsilon=0$ and let $X$ contain a constant. Then $S(\hat\beta)=0$,
and $\hat\beta$ is the unique maximiser of $M_n$ for every $\lambda\ge0$. More generally, $S_j(\hat\beta)=0$ if and
only if the recalibration scores $\sum_i(y_i-\hat p_i)\varphi_c(\hat\eta_i,x_{ij})$ vanish for every $c$; features in the
column space of $X$, such as $1$, $\eta$ and $x_j$, never contribute.
\end{proposition}
\begin{proof}
The ML score equations give $\sum_i(y_i-\hat p_i)=0$ and $\sum_i(y_i-\hat p_i)\hat\eta_i=\hat\beta^\top X^\top(y-\hat p)=0$,
which are the score equations of the recalibration model at $(a,b)=(0,1)$; by concavity in $(a,b)$ this is its
maximiser. Hence $M_n(\beta)\le\ell_n(\beta)\le\ell_n(\hat\beta)=M_n(\hat\beta)$, with equality only at $\hat\beta$ by
strict concavity of $\ell_n$.
\end{proof}

\begin{proposition}[Direction dependence and singularity without ridge]\label{prop:scale}
Let $\varepsilon=0$, $\Theta_j=\R^{q_j}$, and let the span of the basis be invariant under affine maps of $\eta$ and contain
the function $\eta$ (as for polynomials of degree $m\ge1$).
Then $\ellrec_j(\beta_0,c\bt)=\ellrec_j(\beta_0',\bt)$ for all $c\neq0$ and all $\beta_0,\beta_0'$: $\ellrec_j$ depends on
$\beta$ only through the direction of $\bt$. Its Hessian, where it exists, is homogeneous of degree $-2$ in $\bt$, and $\ellrec_j$ is in
general discontinuous at $\bt=0$.
\end{proposition}

With \(\varepsilon>0\) the recalibration gain depends on the
parameterisation of \(\theta\). With \((m_0,s_0)\) fixed along the path
the basis is a fixed smooth function of \(\eta\), direction dependence
is lost, and the singularity at \(\bt=0\) disappears
(Proposition\nobreakspace{}\ref{prop:ridge}). A standardisation that
moved with \(\beta\) would make the envelope gradient below inexact. For
the same reason the covariate enters the interaction columns
standardised: the span of \(\{t^k,\tilde x_jt^k\}\) equals that of
\(\{t^k,x_jt^k\}\), so nothing changes for \(\varepsilon=0\), while for
\(\varepsilon>0\) the penalty, and hence \(\hat\beta_\lambda\), becomes
invariant to the units, the centring and the \(0/1\) coding of every
covariate (the linear predictor and \(t\) are invariant already).

\paragraph{Loss of rank.}

Without ridge, the singular set is larger than \(\{\bt=0\}\). If
\(\eta\) depends on \(x_j\) only, the columns \(\{t^k,x_jt^k\}\)
collapse onto polynomials in \(x_j\) and the design loses rank; just
outside that set the span contains directions such as \(x_jx_k\), which
the recalibration can exploit with coefficients of order \(1/\sin\phi\),
where \(\phi\) is the angle to the set. With \(\varepsilon=0\), \(S_j\)
therefore jumps down on rank-deficient sets, and \(M_n\) can have
isolated maxima there that Newton's method cannot reach.

\begin{proposition}[Ridge recalibration]\label{prop:ridge}
Let $\varepsilon>0$ and let $B$ be compact. Then (i) $0\le S_j\le S_j^{(\varepsilon=0)}$; (ii) the recalibration
maximiser $\hat\theta_j(\beta)$ is unique and satisfies $\Vert\hat\theta_j\Vert^2\le 2S_j/(\varepsilon n)\le 2C_B/\varepsilon$
uniformly in $\beta\in B$ and $n$, where $C_B=\sup_{\beta\in B,\,x\in\mathcal X}\log(1+e^{|x^\top\beta|})$ and $\mathcal X$ is a bounded set
that contains the observed covariate vectors (the support of $X$ under Assumption\nobreakspace{}\ref{ass:x}); (iii) wherever the basis is
continuous (respectively $C^2$) in $\beta$, $S_j$ is continuous (respectively $C^2$), whatever the rank of the
recalibration design. With fixed standardisation this holds on all of $B$ for polynomials and for splines of
degree $m\ge3$.
\end{proposition}
\begin{proof}
(i) $\theta=0$ is admissible and the ridge is non-negative. (ii) Write
$h(\theta)=\sum_i\ell_1\{y_i,g_\theta(\eta_i,x_{ij})\}-\frac{\varepsilon n}2\Vert\theta\Vert^2$, so that $S_j=h(\hat\theta)-h(0)$
because $g_0(\eta)=\eta$. The function $h$ is $(\varepsilon n)$-strongly concave, since $\ell_1$ is concave in the linear
predictor and $g_\theta$ is linear in $\theta$; it has a unique maximiser $\hat\theta$, where $\nabla h(\hat\theta)=0$.
Strong concavity then gives $h(0)\le h(\hat\theta)-\frac{\varepsilon n}2\Vert\hat\theta\Vert^2$, that is,
$\frac{\varepsilon n}2\Vert\hat\theta\Vert^2\le S_j$. Finally
$S_j\le\sum_i\ell_1\{y_i,g_{\hat\theta}\}-\ell_n(\beta)\le-\ell_n(\beta)\le nC_B$, because $\ell_1\le0$. (iii)
The maximum theorem of \citet{berge1963} gives continuity, because the objective is jointly continuous and, by (ii),
the maximiser lies in a fixed compact set; the implicit function theorem applied to the inner score, whose Jacobian
is negative definite by strong concavity, gives $C^2$ without any rank condition.
\end{proof}

\paragraph{Non-concavity of the penalised criterion.}

Let \(r_i=g_{\hat\theta}(\eta_i,x_{ij})\) be the recalibrated predictor,
\(\tilde p_i=\sigma(r_i)\), \(\tilde w_i=\tilde p_i(1-\tilde p_i)\),
\(s_i=\partial g/\partial\eta\) the local recalibration slope and
\(g''_i=\partial^2 g/\partial\eta^2\). By the envelope theorem
\citep{danskin1967,milgrom2002}, \begin{equation}\label{eq:grad}
\nabla\ellrec_j=\sum_i x_is_i(y_i-\tilde p_i),\qquad
\nabla^2\ellrec_j=G_{\beta\beta}-G_{\beta\theta}G_{\theta\theta}^{-1}G_{\theta\beta},\qquad
G_{\beta\beta}=\sum_i\{-\tilde w_is_i^2+(y_i-\tilde p_i)g''_i\}x_ix_i^\top,
\end{equation} where \(G_{\cdot\cdot}\) are the second derivatives of
\(h_j\) at \(\hat\theta\). Since
\(M_n=(1+\lambda)\ell_n-\lambda\,\ellrec\) for a single family, the term
\(+\lambda\sum_i\tilde w_is_i^2x_ix_i^\top\) is the one that can destroy
concavity; the term
\(-G_{\beta\theta}G_{\theta\theta}^{-1}G_{\theta\beta}\) is positive
semidefinite and enters \(M_n\) with a negative sign. Near calibration
(\(s_i\approx1\), \(\tilde w_i\approx w_i\)) the Hessian is close to
\(-X^\top WX\) plus a negative semidefinite term; concavity fails where
predictions are not extreme enough (\(s_i>1\)) and, without ridge, near
\(\bt=0\).

\section{Existence and localisation}\label{sec:existence}

\begin{lemma}[Localisation]\label{lem:loc}
Every global maximiser of $M_n$ lies in $U_\lambda=\{\beta:\ell_n(\beta)\ge\ell_n(\hat\beta)-\lambda\A(\hat\beta)\}$, where
$\A(\hat\beta)=\A\{S(\hat\beta)\}$. $U_\lambda$ is convex, and compact when the data overlap \citep{albert1984}.
\end{lemma}
\begin{proof}
If $M_n(\beta)\ge M_n(\hat\beta)$ then $\ell_n(\beta)\ge M_n(\beta)\ge M_n(\hat\beta)=\ell_n(\hat\beta)-\lambda\A(\hat\beta)$
because $\A\ge0$. $U_\lambda$ is a superlevel set of a concave function, and under overlap $\ell_n$ is coercive.
\end{proof}

\begin{theorem}[Existence]\label{thm:exist}
Assume overlap. Then:
\begin{enumerate}[label=(\roman*)]
\item $M_n$ attains its maximum for every $\lambda\ge0$;
\item if $\lambda<\lambda_{\rm ref}$, then $U_\lambda\cap\{\bt=0\}=\emptyset$;
\item with $\varepsilon>0$ and fixed standardisation, each $S_j$ is $C^2$ on all of $B$ for polynomial families and for
spline families of degree $m\ge3$. With $\varepsilon=0$ this statement is false.
\end{enumerate}
\end{theorem}
\begin{proof}
(i) With continuous basis functions, $\ellrec_j$ is a supremum of continuous functions, hence lower semicontinuous, so $M_n$ is upper semicontinuous;
by Lemma\nobreakspace{}\ref{lem:loc} it suffices to maximise over the compact $U_\lambda$. (ii) If $\bt=0$ then
$\ell_n(\beta)\le\ell_{\rm null}<\ell_n(\hat\beta)-\lambda\A(\hat\beta)$. (iii) Proposition\nobreakspace{}\ref{prop:ridge}; for
$\varepsilon=0$, Proposition\nobreakspace{}\ref{prop:scale} and the loss-of-rank discussion.
\end{proof}

\begin{lemma}[Uniform localisation]\label{lem:uniform}
Assume overlap, $\varepsilon>0$, and that every family contains the constant recalibration (polynomials and splines
contain $1$ and $t$). Then there is $C$, depending only on the data and on $(m_0,s_0)$, such that every maximiser of
$M_n$, for every $\lambda\in(0,\infty)$, lies in the compact set
$V=\{\beta:\A(\beta)\le\A(\hat\beta),\ \ell_n(\beta)\ge\ell_{\rm null}-\A(\hat\beta)-C\varepsilon n\}$, which does not depend
on $\lambda$.
\end{lemma}

\begin{proposition}[A threshold excluding intercept-only solutions]\label{prop:lamstar}
Let $\varepsilon>0$, so that $S_j(\beta_0,0)$ is well defined on the singular set $\{\bt=0\}$, and let
$\ell_n(\hat\beta)>\ell_{\rm null}$. Then no maximiser of $M_n$ lies on $\{\bt=0\}$ when
\begin{equation*}
\lambda<\lambda^\star=\inf_{\beta_0}\frac{\ell_n(\hat\beta)-\ell_n(\beta_0,0)}{\{\A(\hat\beta)-\A(S(\beta_0,0))\}_+},
\end{equation*}
with the convention $c/0=\infty$; in particular for every $\lambda$ when $\A\{S(\beta_0,0)\}\ge\A(\hat\beta)$ for all
$\beta_0$. If $\A(\hat\beta)>0$, then $\lambda^\star\ge\lambda_{\rm ref}$. Moreover, for $\beta_0$ in a bounded set,
$S_j(\beta_0,0)\ge D_j-C\varepsilon n$ with $C$ depending on that set and on the coefficients of the logistic fit on $(1,x_j)$, where $D_j$ is the likelihood-ratio gain of the logistic fit
on $(1,x_j)$ over the intercept-only model, so $\lambda^\star$ is large when the covariates have marginal effects.
\end{proposition}

In the example of Section\nobreakspace{}\ref{sec:simulations}
(\(n=4{,}000\)), \(\A(\hat\beta)=14.6\), the minimum over \(\beta_0\) of
\(\A\{S(\beta_0,0)\}\) is \(110.1\), \(\lambda_{\rm ref}=31.2\) and
\(\lambda^\star=\infty\).

The relative weight \(\kappa=\lambda/\lambda_{\rm ref}\) plays the role
of \(\lambda/\lambda_{\max}\) in lasso paths \citep{friedman2010}: a
data-dependent unit for the weight. Under misspecification
\(\A(\hat\beta)\) grows like \(n\) and \(\lambda_{\rm ref}=O_p(1)\);
under correct specification \(\A(\hat\beta)=O_p(1)\) and
\(\lambda_{\rm ref}\) grows like \(n\).

\section{Consistency and asymptotic distribution}\label{sec:consistency}

Throughout this section the population criterion is
\(Q_\lambda=L-\lambda\bar\A(P)\), where the population aggregate
\(\bar\A\) of Section\nobreakspace{}\ref{sec:setup} is the limit of
\(\A(nP)/n\): it equals \(\A\) for the mean and the weighted mean, the
maximum for the log-mean-exp with fixed temperature, and \(\A_{\tau_0}\)
for the log-mean-exp with \(\tau=\tau_0n\).
Table\nobreakspace{}\ref{tab:regimes} at the end of
Section\nobreakspace{}\ref{sec:uniqueness} summarises which results
apply to which weights.

\begin{assumption}\label{ass:spec} $P(Y=1\mid X)=\sigma(X^\top\beta^\star)$ (correct specification).\end{assumption}
\begin{assumption}\label{ass:x} $X$ has bounded support and $\E XX^\top\succ0$.\end{assumption}
\begin{assumption}\label{ass:B} The parameter space $B$ is compact and convex with $\beta^\star$ in its interior.\end{assumption}
\begin{assumption}\label{ass:fam} Each basis function $\varphi_c$ is continuous and bounded on bounded sets, $0\in\Theta_j$,
and the standardisation constants $(m_0,s_0,\bar x_j,{\rm sd}(x_j))$ and the knots converge in probability to
population values with $s_0>0$ and ${\rm sd}(x_j)>0$.\end{assumption}

Assumption\nobreakspace{}\ref{ass:fam} implies \(\bt^\star\ne0\),
because the limit of \(s_0\) is the standard deviation of
\(X^\top\beta^\star\). The proofs treat the basis as a function of
\((\eta,x_j)\) and of the vector \(\gamma\) of standardisation constants
and knots. The results of order \(n^{-1/2}\)
(Lemma\nobreakspace{}\ref{lem:quad},
Theorems\nobreakspace{}\ref{thm:rate}(i), \ref{thm:normal}
and\nobreakspace{}\ref{thm:asyunique},
Proposition\nobreakspace{}\ref{prop:spline} for \(m\ge3\)) use in
addition that the basis functions are twice continuously differentiable
in \((\eta,\gamma)\) and that \(\hat\gamma-\gamma_0=O_p(n^{-1/2})\); for
\(m=2\), Proposition\nobreakspace{}\ref{prop:spline} uses the same rate
with a basis that is \(C^1\) with Lipschitz derivative. For polynomial
families this follows from\nobreakspace{}\ref{ass:spec}--\ref{ass:x} and
\(\bt^\star\ne0\), because the constants are sample means and standard
deviations of \(X^\top\hat\beta\) and \(x_j\); for splines with knots at
sample quantiles of the predictor it requires \(\sqrt n\)-consistent
quantiles, which hold when \(X^\top\beta^\star\) has a positive density
at the knots.

\begin{assumption}\label{ass:rank} For every family, $\Theta_j=\R^{q_j}$ and the features, evaluated at $\beta^\star$ and at the
limits of the constants of\nobreakspace{}\ref{ass:fam}, satisfy $\E[\varphi_j\varphi_j^\top]\succ0$.\end{assumption}

Assumption\nobreakspace{}\ref{ass:rank} is used only when
\(\varepsilon=0\), in place of the ridge: where a statement below reads
``\(\varepsilon\ge0\)'', \ref{ass:rank} is assumed when
\(\varepsilon=0\). It says that the recalibration design has full rank
in the population at the truth. For the polynomial families it holds
unless the functions \(\eta^k\) and \(x_j\eta^k\), \(k=0,\dots,m\), of
\(X\) are linearly dependent, as when \(X^\top\beta^\star\) depends on
\(x_j\) only. Under \ref{ass:rank} the inner problem is strongly concave
with a bounded maximiser for \(\beta\) near \(\beta^\star\)
(Lemma\nobreakspace{}A in Appendix\nobreakspace{}\ref{app:proofs}),
which is all that the ridge is used for in the results of this section
under correct specification.

\begin{lemma}[Identification for every weight]\label{lem:ident}
Under\nobreakspace{}\ref{ass:spec}--\ref{ass:x}, $P_j(\beta^\star)=0$ for every family and $Q_\lambda(\beta)<Q_\lambda(\beta^\star)$ for
every $\beta\neq\beta^\star$ and every $\lambda\ge0$.
\end{lemma}
\begin{proof}
Conditionally on $X=x$, $t\mapsto\E\{\ell_1(Y,t)\mid x\}$ is strictly concave and maximised at $t=x^\top\beta^\star$
(Gibbs' inequality). Hence $\E\,\ell_1\{Y,g_\theta(X^\top\beta^\star,X_j)\}\le L(\beta^\star)$ for all $\theta$, so
$P_j(\beta^\star)=0$: the true model is calibrated within every subgroup and for every recalibration family. Since
$P_j\ge0$, $Q_\lambda(\beta)\le L(\beta)<L(\beta^\star)=Q_\lambda(\beta^\star)$ for $\beta\ne\beta^\star$, by\nobreakspace{}\ref{ass:x}.
\end{proof}

Lemma\nobreakspace{}\ref{lem:ident} is the identification condition of
the estimator, and it holds for every \(\lambda\ge0\) and every
\(\varepsilon\ge0\): maximum likelihood (\(\lambda=0\)) and CEP
(\(\lambda>0\)) are members of one family of criteria that single out
the same parameter when the model is correct. They differ in finite
samples and, under misspecification, in what they estimate. The argument
does not use the linearity of the predictor: for any predictor the
population log-likelihood minus \(\lambda\) times a recalibration gain
is at most the population log-likelihood, which is maximised only by the
true logit; the penalty is the post-processing gap of
\citet{blasiok2023} restricted to the family, non-negative and zero at
the truth.

\begin{theorem}[Consistency for fixed $\lambda$]\label{thm:consistency}
Under\nobreakspace{}\ref{ass:spec}--\ref{ass:fam}, with a finite-dimensional family and $\varepsilon\ge0$, any measurable maximiser of
$M_n$ over $B$ satisfies $\hat\beta_\lambda\to\beta^\star$ in probability, for every fixed $\lambda\ge0$ and each of the
three aggregates.
\end{theorem}
\begin{proof}
Since $\hat\beta_\lambda$ maximises $M_n$ over $B\ni\beta^\star$, and every aggregate lies between $0$ and $\max_jS_j$,
\begin{equation*}
\ell_n(\hat\beta_\lambda)\ \ge\ M_n(\hat\beta_\lambda)\ \ge\ M_n(\beta^\star)\ \ge\ \ell_n(\beta^\star)-\lambda\max_jS_j(\beta^\star).
\end{equation*}
At the truth the gain is negligible on the scale of the likelihood: $S_j(\beta^\star)/n\to0$ in probability, for
$\varepsilon>0$ by the uniform convergence below and $P_j(\beta^\star)=0$ (Lemma\nobreakspace{}\ref{lem:ident}), and for
$\varepsilon=0$ by Lemma\nobreakspace{}A. Hence $n^{-1}\ell_n(\hat\beta_\lambda)\ge n^{-1}\ell_n(\beta^\star)-o_p(1)$. The class
$\{\ell_1(y,x^\top\beta):\beta\in B\}$ is Glivenko--Cantelli \citep[Example\nobreakspace{}19.7]{vdv1998}, so
$\sup_B|\ell_n/n-L|\to0$ in probability and $L(\hat\beta_\lambda)\ge L(\beta^\star)-o_p(1)$; since $L$ is continuous on the
compact $B$ with $\beta^\star$ as its unique maximiser (Lemma\nobreakspace{}\ref{lem:ident} with $\lambda=0$), this forces
$\hat\beta_\lambda\to\beta^\star$.
\end{proof}

The proof uses the penalty only through its value at the truth: the
estimator cannot lose more log-likelihood, relative to the true
parameter, than \(\lambda\) times the aggregate gain at \(\beta^\star\).

\paragraph{Uniform convergence with a ridge.}

With \(\varepsilon>0\) more is true,
without\nobreakspace{}\ref{ass:spec}: \(\sup_B|M_n/n-Q_\lambda|\to0\) in
probability, with \(Q_\lambda=L-\lambda\bar\A(P)\) continuous on \(B\).
This is used under misspecification
(Theorem\nobreakspace{}\ref{thm:misspec}).
\emph{Step 1 (standardisation).} The criterion is Lipschitz in the
standardisation constants and knots on compact sets, uniformly in
\(\beta\in B\), so by\nobreakspace{}\ref{ass:fam} it suffices to study
the criterion with their population values. \emph{Step 2 (continuity).}
By Proposition\nobreakspace{}\ref{prop:ridge}(iii) applied to the
population objective, \(P_j\) is continuous on \(B\); so are \(L\) and
\(Q_\lambda\). \emph{Step 3 (uniform convergence).} By
Proposition\nobreakspace{}\ref{prop:ridge}(ii) and its population
analogue, the empirical and population recalibration maximisers lie in
the fixed ball
\(\Theta_C=\{\Vert\theta\Vert\le(2C_B/\varepsilon)^{1/2}\}\) for every
\(\beta\in B\) and \(n\). The class
\(\{\ell_1(y,g_\theta(x^\top\beta,x_j))-\frac\varepsilon2\Vert\theta\Vert^2:\beta\in B,\theta\in\Theta_C\}\)
is indexed by a compact set and is Lipschitz in the index with a bounded
constant, because \(\ell_1\) is \(1\)-Lipschitz in its second argument
and basis functions, their derivatives and covariates are bounded on
bounded sets; it is therefore Glivenko--Cantelli
\citep[Example\nobreakspace{}19.7]{vdv1998}. Since
\(|\sup_\theta f-\sup_\theta g|\le\sup_\theta|f-g|\),
\(\sup_B|S_j/n-P_j|\to0\) in probability for every \(j\). The aggregates
are not homogeneous, so we pass to the limit separately. For the mean
and the weighted mean \(\A(S)/n=\A(S/n)\). For the log-mean-exp,
\(\A_\tau(S)/n=\A_{\tau/n}(S/n)\), which differs from \(\max_jS_j/n\) by
at most \((\tau/n)\log N\) when \(\tau\) is fixed, and equals
\(\A_{\tau_0}(S/n)\) when \(\tau=\tau_0n\). In each case \(\A(S)/n\) is
a \(1\)-Lipschitz function of \(S/n\) in the sup norm, up to a term that
vanishes uniformly in \(\beta\), so \(\sup_B|M_n/n-Q_\lambda|\to0\) in
probability, with \(\bar\A\) continuous.

\begin{remark}[Isotonic families]\label{rem:iso}
The proof of Theorem\nobreakspace{}\ref{thm:consistency} applies to any family for which $S_j(\beta^\star)=o_p(n)$, with
or without ridge and of finite dimension or not. For the isotonic family, formed by all functions $g(\eta,x_j)$ that
are non-decreasing in $\eta$ within each of finitely many fixed classes of $x_j$, there is no ridge, and
$S_j(\beta^\star)/n\to0$ almost surely under\nobreakspace{}\ref{ass:spec}--\ref{ass:x} (Appendix\nobreakspace{}\ref{app:proofs}).
A maximiser over $B$ exists, because the isotonic gain depends on $\beta$ only through the ordering, with its ties, of
the linear predictors within the classes and is lower semicontinuous. Theorem\nobreakspace{}\ref{thm:consistency}
therefore holds for the isotonic family. The same conclusion can be reached through the bracketing entropy of bounded
monotone functions \citep[Theorem\nobreakspace{}2.7.5]{vdvw1996} and the argmax theorem for upper semicontinuous
criteria \citep[Theorem\nobreakspace{}5.14]{vdv1998}, which goes back to \citet{wald1949}. For this family we do not
treat growing weights, classes defined by estimated quantiles, or the limit distribution.
\end{remark}

\begin{proposition}[Likelihood-based selection among calibrated solutions]\label{thm:selection}
Let $Z=\{\beta:P(\beta)=0\}$ be the set of perfectly calibrated parameters. Under\nobreakspace{}\ref{ass:spec}--\ref{ass:x},
$\beta^\star$ maximises $Q_\lambda$ for every $\lambda\in[0,\infty)$, and
$\beta^\star=\argmax\{L(\beta):\beta\in\argmin\A(P)\}$: other perfectly calibrated parameters always lose on the
likelihood.
\end{proposition}
\begin{proof}
$\beta^\star$ maximises $L$ uniquely and $\A\{P(\beta^\star)\}=0=\min\A(P)$.
\end{proof}

This is the lexicographic limit of a penalty method \citep{fiacco1968}.

Near the truth the penalty is a quadratic form in moment conditions. Let
\(\Phi_j\) be the \(n\times q\) matrix of recalibration features at
\(\beta\), and \(m_j(\beta)=\Phi_j^\top\{y-p(\beta)\}\) the
recalibration scores at \(\theta=0\).

\begin{lemma}[Quadratic approximation]\label{lem:quad}
Let $\varepsilon\ge0$, the family be finite-dimensional with bounded features that are Lipschitz in
$\eta$, and $\Vert m_j(\beta)\Vert=O_p(n^{1/2})$ uniformly on a set $N_n$ (contained, when $\varepsilon=0$, in the
neighbourhood $N_0$ of Lemma\nobreakspace{}A). Then, uniformly on $N_n$,
\begin{equation}\label{eq:gmm}
\hat\theta_j(\beta)=\{\Phi_j^\top W\Phi_j+\varepsilon nI\}^{-1}m_j(\beta)+O_p(n^{-1}),\qquad
S_j(\beta)=\tfrac12\,m_j(\beta)^\top\{\Phi_j^\top W\Phi_j+\varepsilon nI\}^{-1}m_j(\beta)+O_p(n^{-1/2}).
\end{equation}
Under\nobreakspace{}\ref{ass:spec}--\ref{ass:x} the condition holds on $\{\Vert\beta-\beta^\star\Vert\le Cn^{-1/2}\}$ for every $C$, and in
particular $\A\{S(\hat\beta)\}=O_p(1)$.
\end{lemma}

Equation\nobreakspace{}\eqref{eq:gmm} is the form of Hansen's \(J\)
statistic \citep{hansen1982}: CEP adds to the likelihood \(\lambda\)
times a criterion of the generalised method of moments on moment
conditions that are valid under correct specification, as in estimators
that combine likelihood and estimating equations
\citep{qin1994,chatterjee2016}.

\begin{theorem}[Weights growing with $n$]\label{thm:rate}
Under\nobreakspace{}\ref{ass:spec}--\ref{ass:fam}, with $\varepsilon\ge0$:
(i) for every $\lambda_n=o_p(n)$, $\hat\beta_{\lambda_n}\to\beta^\star$ in probability and
$\Vert\hat\beta_{\lambda_n}-\hat\beta\Vert=O_p\{(\lambda_n/n)^{1/2}\}$, whatever $Z$ is;
(ii) for $\lambda=\kappa\lambda_{\rm ref}$ with $\kappa\in(0,1)$ fixed (so that $\lambda\asymp n$), the limit points of
$\hat\beta_\lambda$ lie in $Z_\kappa=Z\cap\{L\ge(1-\kappa)L(\beta^\star)+\kappa L_{\rm null}\}$, with $L_{\rm null}$ the
population log-likelihood of the intercept-only model, so the estimator is consistent when $Z_\kappa=\{\beta^\star\}$;
(iii) if $H=N^{-1}\sum_j\nabla^2P_j(\beta^\star)\succ0$, then $\beta^\star$ is isolated in $Z$ and there is $\kappa_0>0$ such that
$Z_\kappa=\{\beta^\star\}$ for every $\kappa<\kappa_0$.
\end{theorem}

\begin{proposition}[Local identification by calibration]\label{prop:H}
Let $\varphi_j$ be the recalibration features at $\beta^\star$, $w=\sigma(1-\sigma)$ at $X^\top\beta^\star$,
$G_j=\E[w\,\varphi_jX^\top]$ and $V_j=\E[w\,\varphi_j\varphi_j^\top]+\varepsilon I$. Under\nobreakspace{}\ref{ass:spec}--\ref{ass:fam}
and $\varepsilon\ge0$, for the mean aggregate $H=N^{-1}\sum_jG_j^\top V_j^{-1}G_j$, and $H\succ0$ if and only if the stacked matrix
$(G_1^\top,\dots,G_N^\top)^\top$ has rank $p+1$. The condition can be assessed through the rank of its sample analogue.
\end{proposition}

\begin{proposition}[Identification for families that contain the main effects]\label{prop:auto}
Assume\nobreakspace{}\ref{ass:spec}--\ref{ass:fam} and suppose that every column of $X$ other than the intercept has at least one
family $j$ with $\Theta_j=\mathbb R^{q_j}$ whose features span the functions $1$ and $x_k$ of that column. This holds for
the polynomial and spline families of Section\nobreakspace{}\ref{sec:setup} with one family per covariate, which contain the
features $t^0=1$ and $\tilde x_jt^0$. Then $Z=\{\beta^\star\}$, so $Z_\kappa=\{\beta^\star\}$ for every $\kappa\in(0,1)$, and $H\succ0$.
\end{proposition}
\begin{proof}
Fix $\beta\in B$. The population objective $\theta\mapsto\E\,\ell_1\{Y,X^\top\beta+\theta^\top\varphi_j\}-\frac\varepsilon2\Vert\theta\Vert^2$ is
concave and differentiable on $\mathbb R^{q_j}$, so $P_j(\beta)=0$, that is, $\theta=0$ is a maximiser, if and only if its
gradient at $\theta=0$ vanishes: $m_j(\beta)=\E[\varphi_j\{Y-\sigma(X^\top\beta)\}]=0$. Since the features span $1$ and $x_k$,
this gives $\E\{Y-\sigma(X^\top\beta)\}=0$ and $\E[X_k\{Y-\sigma(X^\top\beta)\}]=0$. If $P(\beta)=0$, these equations hold for every
column, so $\nabla L(\beta)=\E[X\{Y-\sigma(X^\top\beta)\}]=0$; $L$ is strictly concave by\nobreakspace{}\ref{ass:x} and maximised at $\beta^\star$
by\nobreakspace{}\ref{ass:spec}, hence $\beta=\beta^\star$. For $H$: if $A\varphi_j=(1,x_k)^\top$, then $AG_j=\E[w(1,x_k)^\top X^\top]$,
so the row space of the stacked matrix contains every row of $I(\beta^\star)=\E[wXX^\top]$, which is non-singular
by\nobreakspace{}\ref{ass:x} because $w$ is bounded below on bounded supports. Proposition\nobreakspace{}\ref{prop:H} concludes.
\end{proof}

The first step is the observation, known from multicalibration, that
calibration constraints whose group functions include the covariates
imply the score equations of the canonical link
\citep{hebertjohnson2018,gopalan2022}. For these families the conditions
\(Z_\kappa=\{\beta^\star\}\) and \(H\succ0\) in
Theorems\nobreakspace{}\ref{thm:rate}--\ref{thm:asyunique} are therefore
automatic, and Theorem\nobreakspace{}\ref{thm:rate}(ii) gives
consistency for every \(\kappa\in(0,1)\), not only for small \(\kappa\).
They remain assumptions when some column has no family, when a family
omits the features \(1\) or \(x_k\), and for constrained or isotonic
families, whose parameter sets are not the whole space; in those cases
\(H\succ0\) can still be checked through the rank in
Proposition\nobreakspace{}\ref{prop:H}. In the base design of
Section\nobreakspace{}\ref{sec:simulations} (\(n\) = 20,000), minimising
the mean recalibration gain from 20 random starting points always
reached the same point, at distance 0.004 from \(\hat\beta\), below the
smallest standard error of \(\hat\beta\) (0.02); at \(\beta^\star\),
with \(n\) = 200,000, the stacked matrix had rank 5 of 5, and the
eigenvalues of \(I(\beta^\star)^{-1}H\) ranged from 0.26 to 0.995.

Define the instruments \begin{equation}\label{eq:Z}
z_\lambda(x)=x+\frac{\lambda}{N}\sum_{j=1}^NG_j^\top V_j^{-1}\varphi_j(x),\qquad
z_\infty(x)=\frac1N\sum_{j=1}^NG_j^\top V_j^{-1}\varphi_j(x).
\end{equation}

\begin{theorem}[Asymptotic normality]\label{thm:normal}
Assume\nobreakspace{}\ref{ass:spec}--\ref{ass:fam}, the mean aggregate, a finite-dimensional family whose features have bounded
second derivatives in $\eta$, $\varepsilon\ge0$, $\bt^\star\neq0$, and either (a) $\lambda$ fixed, or (b) $\lambda_n\to\infty$
in probability, $H\succ0$ and $\hat\beta_{\lambda_n}\to\beta^\star$ in probability. In (b) the
weight may depend on the data; in particular (b) covers $\lambda=\kappa\hat\lambda_{\rm ref}$ with $\kappa$ fixed and
small enough for Theorem\nobreakspace{}\ref{thm:rate}(iii), or any $\kappa\in(0,1)$ under Proposition\nobreakspace{}\ref{prop:auto}. Then $\sqrt n(\hat\beta_\lambda-\beta^\star)\to N(0,\Sigma)$ with
\begin{equation*}
\Sigma=B^{-1}\Omega B^{-\top},\qquad B=\E[w\,zX^\top],\qquad \Omega=\E[w\,zz^\top],
\end{equation*}
$z=z_\lambda$ in case (a) and $z=z_\infty$ in case (b). Moreover $\Sigma\succeq I(\beta^\star)^{-1}$, with equality if
and only if $z(x)=Mx$ almost surely for a non-singular matrix $M$.
\end{theorem}

The inequality is the efficiency bound for the conditional moment
restriction \(\E\{Y-\sigma(X^\top\beta)\mid X\}=0\)
\citep{chamberlain1987}: the optimal instrument is \(x\) itself. CEP is
not efficient in general, because \(z\) contains nonlinear features of
\(\eta\) and \(x_j\). The features span \(1\), \(\eta\) and \(x_j\),
which are linear in \(x\); what is lost is the projection of the other
covariates on the nonlinear features, and the theory does not bound its
size. Numerical evaluation of \(\Sigma\) in three designs
(Appendix\nobreakspace{}\ref{app:efficiency}) gave ratios
\(\mathrm{tr}\,\Sigma/\mathrm{tr}\,I^{-1}\) between \(1.0000\) and
\(1.0467\). These are limits. In finite samples the excess is larger:
under correct specification with \(\kappa=1\), the trace of
\(n\,\mathrm{Var}(\hat\beta_\lambda)\) divided by that of ML was
\(1.080\), \(1.048\), \(1.011\) at \(n=1{,}000\), \(4{,}000\),
\(16{,}000\) (300 replicates). The excess decreases as a higher-order
term, as for estimators with many moment conditions
\citep{neweysmith2004}, and plug-in sandwich estimators tend to
understate it in small samples \citep{kauermann2001,windmeijer2005};
Section\nobreakspace{}\ref{sec:coverage} measures the consequence for
confidence intervals. For the log-mean-exp and for weights estimated
from \(S(\hat\beta)\) under correct specification, the weights at
\(\beta^\star\) remain random in the limit and the limit law is a
mixture; we do not treat it.

\begin{theorem}[Misspecification]\label{thm:misspec}
Drop\nobreakspace{}\ref{ass:spec} and keep\nobreakspace{}\ref{ass:x} and\nobreakspace{}\ref{ass:fam} with $\varepsilon>0$, a finite-dimensional family with
continuous basis functions, and the mean or the weighted mean aggregate with fixed weights. Let $B$ be compact and
convex, let $L$ have a maximiser $\pi^\dagger$ with $\tilde\pi^\dagger\ne0$, and refer the limits of the standardisation
constants in\nobreakspace{}\ref{ass:fam} to $\pi^\dagger$. If $Q_\lambda$ has a unique maximiser $\beta^\dagger_\lambda$ on $B$, then
$\hat\beta_\lambda\to\beta^\dagger_\lambda$ in probability. For $\lambda=\kappa\hat\lambda_{\rm ref}$ the same holds with target $\beta^\dagger_{\lambda^\dagger}$,
$\lambda^\dagger=\kappa\lambda^\dagger_{\rm ref}$, provided $\lambda^\dagger_{\rm ref}=\{L(\pi^\dagger)-L_{\rm null}\}/\bar\A\{P(\pi^\dagger)\}$ is finite and
positive, that is $\bar\A\{P(\pi^\dagger)\}>0$ and $L(\pi^\dagger)>L_{\rm null}$, and $Q_{\lambda^\dagger}$ has a unique maximiser on $B$.
Suppose moreover that $\beta^\dagger_\lambda$ is interior, that the families have no knots estimated from the data (as
polynomial families) and features with bounded second derivatives in $\eta$, and that the Jacobian $J$ below is
non-singular. Let $\gamma$
collect all estimated quantities: the ML pilot $\pi$; the standardisation constants of the pilot logit and of the
covariates; the recalibration coefficients $\theta_j$ at $\beta$; when $\lambda=\kappa\hat\lambda_{\rm ref}$, also the
intercept-only fit $\alpha$, the recalibration coefficients $\theta^\pi_j$ at the pilot and $\lambda$ itself; and
$\beta$. Let $\psi(\gamma)$ stack the per-observation estimating functions: the scores of the pilot and of the
intercept-only model, the moment equations of the standardisations, the ridge recalibration scores
$\varphi_j\{y-\sigma(r_j)\}-\varepsilon\theta_j$ at $\beta$ and at the pilot, $\lambda\,a_i-\kappa\{\ell_1(y_i,x_i^\top\pi)-\ell_1(y_i,\alpha)\}$
with $a_i$ the per-observation contribution to $\A$ at the pilot, and the gradient of the criterion in $\beta$,
\eqref{eq:grad} evaluated at $\theta_j$. Let $J=\E\,\partial\psi/\partial\gamma$. Then $\sqrt n(\hat\beta_\lambda-\beta^\dagger_\lambda)$
is asymptotically normal with variance the $\beta$ block of $J^{-1}\mathrm{Var}(\psi)J^{-\top}$, where the target uses
$\lambda^\dagger=\kappa\lambda^\dagger_{\rm ref}$, the probability limit of $\kappa\hat\lambda_{\rm ref}$. Along any path of population
maximisers, $\lambda\mapsto\bar\A\{P(\beta^\dagger_\lambda)\}$ and $\lambda\mapsto L(\beta^\dagger_\lambda)$ are non-increasing.
\end{theorem}

For the log-mean-exp, the consistency part holds with the population
criterion \(Q_\lambda=L-\lambda\bar\A(P)\) of
Section\nobreakspace{}\ref{sec:setup}: with fixed \(\tau\) the target
maximises \(L-\lambda\max_jP_j\), a criterion that is not differentiable
where two \(P_j\) are equal, and we give no limit law; with
\(\tau=\tau_0n\) the target maximises \(L-\lambda\A_{\tau_0}(P)\), which
is smooth, but we have not worked out the stacked variance for this
case.

The proof of Proposition\nobreakspace{}\ref{prop:auto}
uses\nobreakspace{}\ref{ass:spec} only in its last step. Under
misspecification, with the families of that proposition, every \(\beta\)
with \(P(\beta)=0\) therefore solves the population score equations, so
\(Z\subseteq\{\beta^\dagger_0\}\), the pseudo-true parameter of maximum
likelihood: a perfectly calibrated parameter, if one exists, is the
population ML fit.

The ridge enters this theorem through the uniform convergence of the
criterion on a parameter set \(B\) that may contain points at which the
recalibration designs lose rank. We expect the same argument to go
through with \(\varepsilon=0\) when those designs have full rank, and
the inner population maximisers are bounded, uniformly on \(B\), a
condition on the parameter set and not only on the limit; we have not
worked it out.

This is stacked M-estimation \citep{stefanski2002}; the target is the
pseudo-true \(\beta^\dagger_\lambda\), a different parameter for each
\(\lambda\) \citep{buja2019}. The recalibration coefficients must be
treated as estimated: holding them at their population values, as if the
gradient of the criterion were an ordinary estimating function in
\(\beta\), gives a variance below the Cramér--Rao bound under correct
specification. The R function \texttt{vcov()} computes the stacked
sandwich, with the Jacobian obtained by central differences. In the
omitted-interactions design of
Section\nobreakspace{}\ref{sec:simulations} with \(\kappa=0.5\), the
trace of the sandwich, multiplied by \(n\), computed on one sample of
\(2\cdot10^{5}\) observations, was \(129.0\), against \(126.0\) for
\(n\) times the trace of the Monte Carlo variance in 300 replicates with
\(n=4{,}000\); for ML the values were \(96.7\) and \(90.9\). Under
misspecification the variance of CEP about \(\beta^\dagger_\lambda\) is
larger than that of ML about its own pseudo-true value; the two
estimators target different parameters, so this is not a comparison of
accuracy for one quantity, and we compare methods by out-of-sample
calibration and log-loss. If \(\kappa\) is chosen on the same data, for
instance by cross-validation, these intervals do not account for the
choice \citep{leeb2005}, and a bootstrap must repeat the selection.

\section{Uniqueness}\label{sec:uniqueness}

\begin{theorem}[Conditional global uniqueness]\label{thm:cert}
Let $\lambda>0$ and $M_n$ be twice continuously differentiable on $U_\lambda$. If $\nabla^2M_n(\beta)\prec0$ for every $\beta\in U_\lambda$, the global maximiser is unique and is the end point of the
continuation path $\lambda'\mapsto\hat\beta_{\lambda'}$, $\lambda'\in[0,\lambda]$, started at $\hat\beta$ and defined by
$\nabla M_n=0$, which is $C^1$ with $d\hat\beta_{\lambda'}/d\lambda'=\{\nabla^2M_n\}^{-1}\nabla\A$.
\end{theorem}
\begin{proof}
All maximisers lie in the convex set $U_\lambda$ (Lemma\nobreakspace{}\ref{lem:loc}), where $M_n$ is strictly concave. For
$\lambda'\le\lambda$, $U_{\lambda'}\subseteq U_\lambda$ and
$\nabla^2M_{\lambda'}=(\lambda'/\lambda)\nabla^2M_\lambda+(1-\lambda'/\lambda)\nabla^2\ell_n\prec0$ on $U_\lambda$, so the implicit
function theorem continues the path without bifurcations.
\end{proof}

\begin{theorem}[Asymptotic uniqueness]\label{thm:asyunique}
Assume\nobreakspace{}\ref{ass:spec}--\ref{ass:fam}, $\varepsilon\ge0$, $\bt^\star\ne0$, a finite-dimensional family whose features have
Lipschitz second derivatives in $\eta$, and the mean, weighted mean or log-mean-exp aggregate. With probability
tending to one $M_n$ has a unique global maximiser, reached by the continuation path of Theorem\nobreakspace{}\ref{thm:cert}, at
distance $O_p\{(\lambda/n)^{1/2}\}$ from $\hat\beta$, in each of the following cases: (i) $\lambda$ fixed; (ii)
$\lambda_n=o_p(n^{1/3})$; (iii) $\lambda_n=o_p(n)$ and $H\succ0$ (mean aggregate).
\end{theorem}

Near the truth the penalty therefore \emph{strengthens} concavity rather
than weakening it.

\begin{remark}[Local optimality does not guarantee global optimality]\label{rem:local}
The hypothesis of Theorem\nobreakspace{}\ref{thm:cert} concerns all of $U_\lambda$, and in finite samples under misspecification it
can fail. In the stress test of Section\nobreakspace{}\ref{sec:global}, 12\% of
5,400 points drawn at random in $U_\lambda$ had a positive eigenvalue of $\nabla^2M_n$. The software reports
the largest eigenvalue of $n^{-1}\nabla^2M_n$ at each point of the path; a negative value certifies a strict
\emph{local} maximum only. It does not exclude a better maximum elsewhere, nor a jump between two grid points. The
first possible bifurcation of the smooth branch is at the smallest $\lambda_c$ with $\lambda_c\,\rho(\hat\beta_{\lambda_c})=1$, where
$\rho(\beta)$ is the largest eigenvalue of $-\nabla^2\A(\beta)$ relative to $X^\top WX$; $1/\rho(\hat\beta)$ gives a local
estimate, and the criterion is again local. For a global search the software restarts Newton's
method, by default, from points with one coefficient set to zero, both at the ML fit and at the path point, where
recalibration designs lose rank and separate maxima tend to lie, and from the previous checked point; random
restarts in $U_\lambda$ can be added. The best value of $M_n$ is kept. This is a search, not a proof.
\end{remark}

\begin{proposition}[Monotone path]\label{prop:monotone}
Along any path of global maximisers, $\lambda\mapsto\A\{S(\hat\beta_\lambda)\}$ and $\lambda\mapsto\ell_n(\hat\beta_\lambda)$ are
non-increasing.
\end{proposition}
\begin{proof}
Adding the optimality inequalities of $\hat\beta_{\lambda_1}$ and $\hat\beta_{\lambda_2}$ gives
$(\lambda_2-\lambda_1)\{\A(\hat\beta_{\lambda_1})-\A(\hat\beta_{\lambda_2})\}\ge0$ \citep{everett1963}; the likelihood part
follows from the inequality for $\hat\beta_{\lambda_1}$.
\end{proof}

\begin{table}[t]\centering\small
\caption{Results by regime of the weight, under correct specification unless stated. Under correct specification
$\lambda_{\rm ref}$ grows like $n$, so a fixed relative weight $\kappa$, the recommended use, falls in the last row; under
misspecification $\lambda_{\rm ref}=O_p(1)$ and a fixed $\kappa$ is a fixed weight. The rows under correct
specification hold with $\varepsilon>0$ and, under\nobreakspace{}\ref{ass:rank}, with $\varepsilon=0$; the last row uses $\varepsilon>0$.}\label{tab:regimes}
\fitwidth{\begin{tabular}{@{}llll@{}}\toprule
Weight & Consistency & Asymptotic normality & Uniqueness with probability $\to1$\\\midrule
$\lambda$ fixed & Theorem\nobreakspace{}\ref{thm:consistency}, all aggregates & Theorem\nobreakspace{}\ref{thm:normal}(a), mean & Theorem\nobreakspace{}\ref{thm:asyunique}(i)\\
$\lambda_n=o(n)$ & Theorem\nobreakspace{}\ref{thm:rate}(i) & Theorem\nobreakspace{}\ref{thm:normal}(b) if $\lambda_n\to\infty$, $H\succ0$, mean & Theorem\nobreakspace{}\ref{thm:asyunique}(ii) if $\lambda_n=o(n^{1/3})$;\\
 & & & (iii) if $H\succ0$, mean\\
$\lambda=\kappa\hat\lambda_{\rm ref}\asymp n$ & Theorem\nobreakspace{}\ref{thm:rate}(ii): every $\kappa\in(0,1)$ under Proposition\nobreakspace{}\ref{prop:auto}; & Theorem\nobreakspace{}\ref{thm:normal}(b) under & not covered\\
 & otherwise $\kappa<\kappa_0$ if $H\succ0$ (Theorem\nobreakspace{}\ref{thm:rate}(iii)) & the same conditions & \\
Misspecified, $\lambda$ fixed & Theorem\nobreakspace{}\ref{thm:misspec}, if $\beta^\dagger_\lambda$ is unique & Theorem\nobreakspace{}\ref{thm:misspec}, mean or weighted mean, & not covered\\
 & & polynomial families & \\\bottomrule
\end{tabular}}
\end{table}

\section{Polynomial and spline recalibration families}\label{sec:families}

\subsection{A single hierarchy}

With \(t\) standardised at the ML pilot and knots
\(\kappa_1<\dots<\kappa_K\) at quantiles of the pilot predictor, the
spline family of degree \(m\) is \begin{equation}
g_\theta(\eta,x_j)=\eta+\sum_{k=0}^m(a_k+c_k\tilde x_j)t^k+\sum_{l=1}^K(b_l+d_l\tilde x_j)(t-\kappa_l)_+^m,
\end{equation} with \(q=2(m+1+K)\) parameters and smoothness \(C^{m-1}\)
in \(\eta\). Polynomials are splines without knots; the isotonic map is
the limit of degree \(0\) with a knot at every observation. Because the
knots are fixed in logit units, the family is a fixed class of functions
of \(\eta\) and the envelope formulas\nobreakspace{}\eqref{eq:grad}
apply with the derivatives of the basis.

\begin{table}[t]\centering\small
\caption{What holds for spline families of degree $m$.}\label{tab:hierarchy}
\begin{tabular}{@{}lllp{6.3cm}@{}}\toprule
$m$ & smoothness in $\eta$ & notable case & results \\\midrule
0 & discontinuous & isotonic (knot at every point) & existence; consistency for fixed $\lambda$ (Remark\nobreakspace{}\ref{rem:iso}); exact penalty piecewise constant in $\beta$\\
1 & $C^0$ & linear Cox ($K=0$) & Lemma\nobreakspace{}\ref{lem:loc}, Theorem\nobreakspace{}\ref{thm:exist}; no effect at ML (Proposition\nobreakspace{}\ref{prop:void})\\
2 & $C^1$ & quadratic spline & uniqueness, Lipschitz path with kinks (Proposition\nobreakspace{}\ref{prop:spline})\\
$\ge3$ & $C^{m-1}\supseteq C^2$ & cubic spline, polynomials & Theorems\nobreakspace{}\ref{thm:consistency}--\ref{thm:asyunique}; normality under misspecification (Theorem\nobreakspace{}\ref{thm:misspec}) only without estimated knots\\\bottomrule
\end{tabular}
\end{table}

\begin{proposition}\label{prop:spline}
Theorem\nobreakspace{}\ref{thm:asyunique} holds for spline families of degree $m\ge3$ with knots $\hat\kappa_l-\kappa_l=O_p(n^{-1/2})$.
For $m=2$ and $\varepsilon>0$, under the same conditions, $M_n$ is continuously differentiable with locally Lipschitz gradient but not twice
differentiable, and with probability tending to one: $M_n$ has a unique global maximiser, at distance
$O_p\{(\lambda/n)^{1/2}\}$ from $\hat\beta$; for every $\lambda'\in[0,\lambda]$ the maximiser of $M_{\lambda'}$ is unique; and the
path $\lambda'\mapsto\hat\beta_{\lambda'}$ is Lipschitz, $C^1$ except where a standardised logit $(x_i^\top\beta-m_0)/s_0$
crosses a knot, where it has kinks.
\end{proposition}

With a number of knots \(K_n\to\infty\) the splines form a sieve; we
expect consistency for \(K_n\log n/n\to0\) but do not prove it, and the
uniform convergence of Hessians in growing dimension, needed for
Theorem\nobreakspace{}\ref{thm:asyunique}, is open. Monotone families,
which preserve the ranking of the predictions within subgroups, are
treated in Appendix\nobreakspace{}\ref{app:mono}.

\section{Algorithm}\label{sec:algorithm}
\begin{enumerate}[leftmargin=*]
\item \emph{Inner problem.} For given $\beta$ each recalibration fit is a logistic regression with offset $\eta$
and design $\varphi(\eta,x_j)$, regularised by the ridge ($\varepsilon=10^{-3}$ by default; $\varepsilon=0$ is allowed,
\texttt{cep\_control(ridge = 0)}, and then leaves only an absolute ridge of $10^{-8}$ on the recalibration objective as a
numerical safeguard) and, for monotone families, by the barrier; it is solved by Newton's method with line
search and warm starts.
\item \emph{Derivatives.} $\nabla S_j$ and $\nabla^2S_j$ from\nobreakspace{}\eqref{eq:grad}; the log-mean-exp contributes
$\sum_j\omega_j\nabla^2S_j+\tau^{-1}\{\sum_j\omega_jg_jg_j^\top-\bar g\bar g^\top\}$, with $g_j=\nabla S_j$.
\item \emph{Outer problem.} Damped Newton on $M_n$ with a Levenberg--Marquardt safeguard and Armijo line search.
\item \emph{Path.} Compute $\lambda_{\rm ref}$ at ML, then solve for an increasing grid of $\kappa$ with warm starts;
report the largest eigenvalue of $n^{-1}\nabla^2M_n$ (Remark\nobreakspace{}\ref{rem:local}); run the global search of
Remark\nobreakspace{}\ref{rem:local}.
\item \emph{Stopping.} A relative bound on the Newton decrement, relaxed in proportion to $\lambda$ because the
numerical noise of $\lambda\A$ grows with $\lambda$ (Appendix\nobreakspace{}\ref{app:software}).
\item \emph{Inference.} \texttt{vcov()} computes the stacked sandwich of Theorem\nobreakspace{}\ref{thm:misspec}, and warns when a
recalibration fit fails or the stacked equations are not solved to a relative residual of $10^{-4}$; a bootstrap of
the whole procedure is available.
\end{enumerate}

Each outer iteration costs \(O\{nN(p+q)^2\}\). The core is written in
C++ without dependencies and is exposed through the R package
\texttt{CEP} (functions \texttt{cep}, \texttt{cep\_fit},
\texttt{cep\_families}, \texttt{cep\_miscalibration}, \texttt{cep\_cv},
\texttt{cep\_minimax}, \texttt{cep\_evaluate}, \texttt{cep\_maximize},
and methods \texttt{vcov} and \texttt{confint}). The weighted mean is
obtained by repeating families in proportion to integer weights.
Numerical checks of the implementation and computing times are reported
in Appendix\nobreakspace{}\ref{app:software}.

\paragraph{Choice of the weight.}

The function \texttt{cep\_cv} chooses \(\kappa\) from a grid by
\(K\)-fold cross-validation, stratified by the outcome: for each fold
the path is fitted on the other folds and evaluated on the held-out fold
by the log-likelihood and by the recalibration gains of the same
families recomputed on the held-out observations. By default the rule
picks the weight with the smallest cross-fitted mean recalibration gain,
without a bound on the loss of log-likelihood; the defaults are \(K=5\)
folds and the grid \(\kappa\in\{0,0.05,0.1,0.2,0.3,0.5\}\), whose
largest value bounds the trade. Two alternatives are available: a bound
on the increase of the held-out log-loss, in absolute terms or in
standard errors of the paired difference \(\mathrm{sd}(d_i)/\sqrt n\)
(with \(d_i\) the per-observation differences between the held-out
log-likelihood contributions of ML and of the candidate weight), and a
conservative rule that picks the smallest weight whose cross-fitted gain
is within one standard error of the minimum, in the spirit of the
one-standard-error rule of penalised regression \citep{hastie2009}.
Since \(\kappa=0\) is always in the grid, every rule can return ML.
Three limits apply. The cross-fitted gain avoids assessing the fitted
model on its training data, but the recalibration models fitted within
each validation fold remain subject to finite-sample estimation effects,
so it is a criterion for comparing weights rather than an unbiased
estimate of population miscalibration; the standard error above is an
operational approximation, since the fold models are fitted on
overlapping training sets and the \(d_i\) are not independent; and the
rule is an exploratory proposal, evaluated only in the simulations of
Section\nobreakspace{}\ref{sec:simulations} and in the applications of
Sections\nobreakspace{}\ref{sec:application}
and\nobreakspace{}\ref{sec:adult}.

\section{Numerical evidence on validity and computation}\label{sec:simulations}

This section examines in finite samples the properties that
Sections\nobreakspace{}\ref{sec:existence}--\ref{sec:uniqueness}
establish or leave open: the accuracy of the estimator under correct
specification for weights of any size, the coverage of confidence
intervals, the null level of the recalibration gain, the reliability of
the global search and the role of the ridge.
Section\nobreakspace{}\ref{sec:calib} then studies the effect of the
estimator on calibration when the model is misspecified, with the same
designs and statistics.

The base model has two standard normal covariates and two binary
covariates (probabilities \(0.5\) and \(0.3\)), with
\(\beta^\star=(-1,0.8,-0.5,0.6,-0.4)\). Scenarios: \emph{correct};
\emph{omitted interactions} (adding \(0.9x_1x_3-0.5x_2^2+0.6x_2x_4\) to
the logit); \emph{heterogeneous slopes} (logit multiplied by
\(1+0.8x_3\)); \emph{wrong link} (complementary log-log with the same
linear predictor). All CEP fits use quadratic polynomial families with
\(\varepsilon=10^{-3}\) and the default global search, unless stated
otherwise. Out-of-sample calibration is measured on independent test
sets, per 1000 test observations, with code that does not use the
package: the \emph{global} miscalibration statistic is half the
likelihood-ratio statistic of \(y\sim{\rm offset}(\eta)+\eta+\eta^2\),
zero in the population for a perfectly calibrated model and larger for
worse calibration; the \emph{subgroup} miscalibration statistic is the
same statistic for \((1+t+t^2)\times(1+x_j)\), for each covariate,
without ridge (for a continuous \(x_j\) it measures miscalibration that
varies linearly with \(x_j\), not calibration within discrete groups);
we report its mean over the covariates and its maximum over the
covariates, which identifies the covariate along which the
miscalibration is largest, not a group of patients; an \emph{isotonic}
miscalibration, free of any parametric family, is the log-score gain of
isotonic regression of the outcome on the predicted probability within
four quantile groups of each continuous covariate or the two levels of
each binary one. Replicate counts are those of the full computation
(\texttt{cep.scale} \(=1\) in this build).

\subsection{Accuracy under weights of any size}\label{sec:lambda}

\begin{table}[t]\centering
\small
\caption{Sensitivity to very large penalty weights: 40 replicates per row, test sets of $20{,}000$. RMSE to $\beta^\star$ under correct specification; mean subgroup test miscalibration per 1000 observations; rejection rate of the external GiViTI calibration test (level 5\%, first 5000 test observations) at $\kappa=0$ and $\kappa=1000$.}\label{tab:lambda}
\fitwidth{%
\begin{tabular}{@{}llcccc@{}}\toprule
Model & $n$ & mean $\lambda_{\rm ref}$ & RMSE $\kappa=0/1/1000$ & Subgroup miscal.\ $\kappa=0/0.3/1000$ & GiViTI rejections (\%) \\
\midrule
Correct & 500 & $35$ & $0.384$ / $0.411$ / $0.420$ & $2.82$ / $2.89$ / $2.99$ & 70 $\to$ 72 \\
 & 2{,}000 & $156$ & $0.186$ / $0.195$ / $0.196$ & $0.65$ / $0.67$ / $0.67$ & 32 $\to$ 35 \\
 & 8{,}000 & $809$ & $0.093$ / $0.093$ / $0.093$ & $0.33$ / $0.33$ / $0.33$ & 8 $\to$ 8 \\\midrule
Omitted interactions & 500 & $26$ & -- & $7.21$ / $7.16$ / $7.50$ & 85 $\to$ 80 \\
 & 2{,}000 & $28$ & -- & $4.63$ / $4.23$ / $4.20$ & 60 $\to$ 38 \\
 & 8{,}000 & $30$ & -- & $4.10$ / $3.67$ / $3.64$ & 62 $\to$ 28 \\
\bottomrule
\end{tabular}
}
\end{table}

Table\nobreakspace{}\ref{tab:lambda} follows the weight from \(0\) to
\(\kappa=1000\). Under correct specification \(\lambda_{\rm ref}\) grows
like \(n\), so \(\kappa=1000\) means \(\lambda\) of the order of
\(10^5\) at the largest \(n\). The estimator did not degenerate: the
RMSE at \(\kappa=1000\) differed from that of ML by \(+9\)\% at
\(n=500\) and by \(0\)\% at \(n=8{,}000\), an empirical observation that
is consistent with, but not quantitatively predicted by, the consistency
results of Section\nobreakspace{}\ref{sec:consistency}. The GiViTI
rejections under correct specification reflect the estimation error of a
model fitted on few data and evaluated on a large test set. Under
misspecification the gain grows with \(n\); at the smallest \(n\) the
penalty also responds to the sampling variability of the in-sample
recalibration gains, so small samples call for small \(\kappa\). The
local certificate was negative at 100.0\% of the 2,400 path points, and
the stopping rule was met at 98.6\% of them (the non-converged fits
occur at very large \(\lambda\), where the numerical noise of
\(\lambda\A\) limits the attainable precision).

\subsection{Coverage of confidence intervals}\label{sec:coverage}

\begin{table}[t]\centering
\small
\caption{Coverage (\%) of nominal 95\% Wald intervals with the stacked sandwich: mean over the five coefficients (minimum in brackets), and mean ratio of the sandwich standard error to the Monte Carlo standard deviation; 500 replicates. Targets: $\beta^\star$ under correct specification, the pseudo-true value computed on $10^6$ observations otherwise.}\label{tab:coverage}
\begin{tabular}{@{}llcccc@{}}\toprule
 & & \multicolumn{2}{c}{Correct} & \multicolumn{2}{c}{Omitted interactions}\\ $n$ & $\kappa$ & coverage & SE ratio & coverage & SE ratio\\
\midrule
500 & $0.0$ & $95.5$ ($94.4$) & $1.01$ & $94.8$ ($94.0$) & $0.97$ \\
 & $0.2$ & $96.2$ ($95.4$) & $1.05$ & $94.4$ ($93.0$) & $1.01$ \\
1{,}000 & $0.0$ & $95.1$ ($93.2$) & $0.99$ & $95.3$ ($94.8$) & $1.01$ \\
 & $0.2$ & $95.6$ ($94.2$) & $1.03$ & $95.6$ ($93.8$) & $1.04$ \\
4{,}000 & $0.0$ & $95.3$ ($94.6$) & $1.00$ & $94.6$ ($93.8$) & $1.00$ \\
 & $0.2$ & $95.5$ ($94.6$) & $1.01$ & $95.0$ ($94.8$) & $1.00$ \\
16{,}000 & $0.0$ & $94.9$ ($93.2$) & $1.00$ & $94.7$ ($92.8$) & $1.01$ \\
 & $0.2$ & $95.0$ ($93.2$) & $1.00$ & $95.4$ ($94.6$) & $1.02$ \\
\bottomrule
\end{tabular}
\end{table}

Table\nobreakspace{}\ref{tab:coverage} reports the coverage of Wald
intervals for ML (\(\kappa=0\)) and CEP (\(\kappa=0.2\)). Mean coverage
ranged over \(94.4\)--\(96.2\)\% and the lowest value for a single
coefficient was \(92.8\)\%; the standard-error ratios ranged over
\(0.97\)--\(1.05\). With cubic spline families (three knots at sample
quantiles of the standardised ML logit, held fixed by the sandwich, a
case that Theorem\nobreakspace{}\ref{thm:misspec} does not cover;
\(\kappa=0.5\), omitted interactions, 300 replicates per \(n\)) mean
coverage was \(92.2\), \(95.5\), \(94.7\)\% at \(n=500\), \(1{,}000\),
\(4{,}000\) (minimum \(90.7\)\%); the sandwich exceeded three times the
Monte Carlo standard deviation for at least one coefficient in 0.3\%,
1.0\%, 0.0\% of the data sets, and \texttt{vcov()} issued a warning in
0.0\%, 0.0\%, 0.0\% of them. Inflated standard errors are therefore
possible in small samples with flexible families, and in our runs
neither \texttt{vcov()} nor the local certificate flagged them; for such
fits the bootstrap is a useful check. With a bootstrap of the whole
procedure (200 replicates per cell, 100 resamples, \(n\in\{500,1000\}\),
\(\kappa=0.2\)) Wald intervals with the bootstrap standard error covered
\(94.2\)--\(96.5\)\% on average, while bootstrap percentile intervals
covered \(91.6\)--\(94.0\)\% (minimum over coefficients \(87.0\)\%) and
BCa intervals \citep{efron1987}, with the acceleration computed from the
empirical influence values of the stacked estimating equations, covered
\(90.7\)--\(94.0\)\% (minimum \(88.5\)\%). With only 100 resamples,
percentile and BCa interval endpoints are estimated imprecisely; these
results do not establish their relative coverage performance with a
larger number of resamples. We use the sandwich as the default because
it needs no resampling.

\subsection{Null level of the recalibration gain}\label{sec:nulllevel}

Under correct specification, \(2S_j(\hat\beta)\) is asymptotically
distributed as \(\sum_k\omega_k\chi^2_{1,k}\), with \(\omega_k\le1\) the
eigenvalues of \((I_j+\varepsilon nI)^{-1}V_j\), where \(I_j\) is the
information of the recalibration coefficients with the offset held fixed
and \(V_j=I_j-I_{j\beta}I_{\beta\beta}^{-1}I_{\beta j}\) the covariance
of their score after the estimation of \(\beta\)
(Appendix\nobreakspace{}\ref{app:null}). Hence
\(\E S_j\approx\tfrac12\mathrm{tr}\{(I_j+\varepsilon nI)^{-1}V_j\}\).
With \(\varepsilon=0\), the limit law reduces to \(\chi^2_{q_j-r_j}\),
with \(r_j\) the number of features of the family in the column space of
\(X\) (\(r_j=3\) for the quadratic families), when the remaining
features are orthogonal to \(X\) in the information metric, and is
stochastically smaller otherwise. With \(\varepsilon>0\) the nonzero
weights are generally below one, so the limit law remains a weighted sum
and \(\chi^2_{q_j-r_j}\) is a conservative approximation. In our base
design the formula and the simulated means agreed
(Appendix\nobreakspace{}\ref{app:null}). \((q_j-r_j)/2\) approximates
the reference level
\(\tfrac12\mathrm{tr}\{(I_j+\varepsilon nI)^{-1}V_j\}\), which can be
estimated from the fitted model; neither is a diagnostic threshold. A
min-max level substantially above it may indicate misspecification that
cannot be removed by changing the coefficients of the existing linear
predictor; it does not identify which term, if any, is missing.

\begin{figure}

{\centering \includegraphics{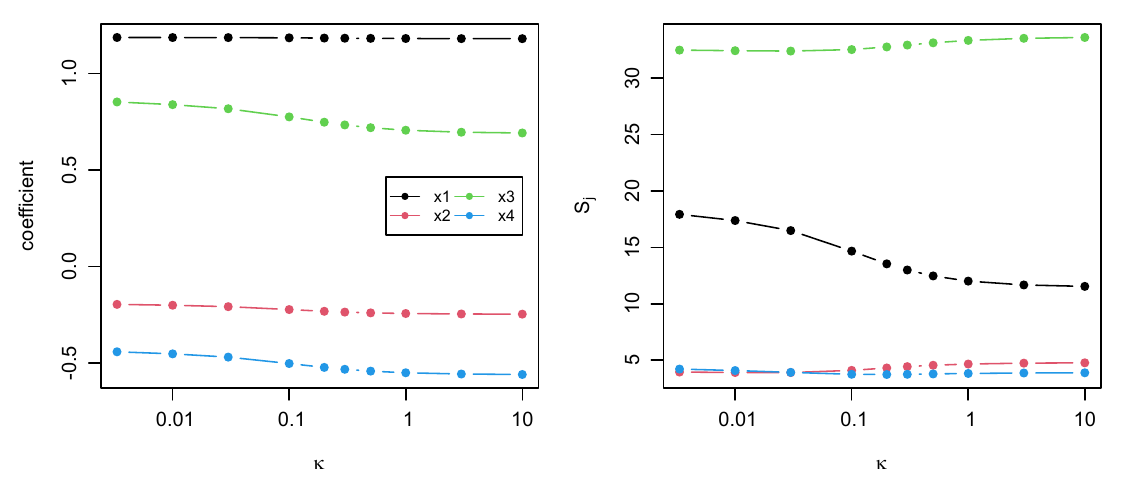} 

}

\caption{Mean-aggregate CEP path on the data set also used for the minimax analysis in Table~\ref{tab:minimax}: coefficients (left) and training recalibration gain of each family (right) against $\kappa$ (log scale; $\kappa=0$ drawn at the left edge).\label{fig:path}}\label{fig:fig-path}
\end{figure}

\subsection{The global maximum}\label{sec:global}

To probe the global search we drew 60 data sets with three predictors,
\(n=2000\) and random interactions, curvature and \(|x_1|\) terms, and
solved at \(\kappa\in\{0.3,0.6,0.9\}\). At each of the 180 points we
compared the path alone, the path with the default global search, and
the best of 40 Newton runs from random points in \(U_\lambda\). The path
alone was below the best random start at 4 points; with the default
search, at 1, and the default search found a higher value than all
random starts at 0. The path alone is not reliable as a global
maximiser; the default search removes most, but not necessarily all, of
its failures, and random restarts (\texttt{cep\_control(starts = K)})
can be added when the cost allows.

\subsection{The role of the ridge}\label{sec:ridge}

Under correct specification the theory needs no ridge
(Assumption\nobreakspace{}\ref{ass:rank}), and the ridge does not change
which parameters are calibrated (Section\nobreakspace{}\ref{sec:setup}).
To see what it changes in practice we refitted the path with
\(\varepsilon\in\{0,10^{-4},10^{-2}\}\) (with \(\varepsilon=0\) only the
absolute safeguard of \(10^{-8}\) of
Section\nobreakspace{}\ref{sec:algorithm} remains), on the same data and
with the same absolute weights \(\lambda=\kappa\lambda_{\rm ref}\) as
the default fit (\(\varepsilon=10^{-3}\)), for \(\kappa\in\{0.2,0.5\}\),
in 40 replicates of three designs, and measured the largest difference
between the coefficients and those of the default fit in units of the ML
standard errors (Table\nobreakspace{}\ref{tab:ridge}).

\begin{table}[t]\centering
\small
\caption{Role of the ridge: largest difference between the coefficients of the CEP fit with the indicated $\varepsilon$ and those of the default fit ($\varepsilon=10^{-3}$), in units of the ML standard errors, at $\kappa=0.5$ with the same absolute weight; median over 40 replicates, maximum in brackets. For scale, the column \emph{CEP vs ML} gives the median of the same distance between the default CEP fit and the ML fit.}\label{tab:ridge}
\begin{tabular}{@{}llcccc@{}}\toprule
Model & $n$ & CEP vs ML & $\varepsilon=0$ & $\varepsilon=10^{-4}$ & $\varepsilon=10^{-2}$ \\
\midrule
Correct & 1{,}000 & $0.24$ & $0.006$ ($0.021$) & $0.005$ ($0.019$) & $0.042$ ($0.128$) \\
 & 4{,}000 & $0.17$ & $0.006$ ($0.014$) & $0.005$ ($0.013$) & $0.045$ ($0.097$) \\
 & 16{,}000 & $0.08$ & $0.005$ ($0.011$) & $0.005$ ($0.010$) & $0.043$ ($0.082$) \\\midrule
Omitted interactions & 1{,}000 & $0.98$ & $0.053$ ($0.274$) & $0.047$ ($0.243$) & $0.238$ ($0.747$) \\
 & 4{,}000 & $1.99$ & $0.151$ ($0.260$) & $0.135$ ($0.231$) & $0.697$ ($1.156$) \\
 & 16{,}000 & $4.04$ & $0.304$ ($0.411$) & $0.271$ ($0.366$) & $1.413$ ($1.852$) \\
Heterogeneous slopes & 1{,}000 & $0.61$ & $0.016$ ($0.034$) & $0.014$ ($0.031$) & $0.115$ ($0.213$) \\
 & 4{,}000 & $1.18$ & $0.036$ ($0.070$) & $0.032$ ($0.062$) & $0.254$ ($0.416$) \\
 & 16{,}000 & $2.78$ & $0.073$ ($0.091$) & $0.066$ ($0.081$) & $0.523$ ($0.609$) \\
\bottomrule
\end{tabular}
\end{table}

Under correct specification the solutions computed without ridge and
with the default ridge were practically the same: over all replicates,
sample sizes and both weights the largest difference was \(0.021\)
standard errors, small also in comparison with the distance between CEP
and ML. Under misspecification the difference was larger and, in units
of standard errors, grew with \(n\): at \(n=16{,}000\) and
\(\kappa=0.5\) its median was \(0.30\) with omitted interactions and
\(0.07\) with heterogeneous slopes (largest value over all replicates
\(0.41\)), a fraction of the distance between the CEP and ML fits in the
same designs (\(4.0\) and \(2.8\) standard errors). This is what
Theorem\nobreakspace{}\ref{thm:misspec} leads one to expect: under
misspecification the recalibration coefficients do not vanish in the
limit, the pseudo-true parameter depends on \(\varepsilon\), and a
difference of fixed size is measured against standard errors that shrink
like \(n^{-1/2}\). A ridge ten times larger than the default moved the
solution by up to \(1.85\) standard errors. Without ridge the algorithm
behaved as with it: of the 720 fits with \(\varepsilon=0\), 100.0\% met
the stopping rule, the local certificate was negative at 100.0\% of
them, and the default global search replaced the path solution in 0 of
them. In these designs the ridge thus acts as a numerical regulariser:
with \(\varepsilon=10^{-3}\) it leaves the estimator essentially
unchanged when the model is correct, and under misspecification it
shifts the target by an amount that is small next to the difference
between CEP and maximum likelihood but, in large samples, not next to
the standard errors. We keep it as the default because it bounds the
recalibration coefficients at the rank-deficient points that the global
search visits, and \(\varepsilon=0\) can be used when a ridge-free
estimator is wanted.

\section{Calibration under misspecification}\label{sec:calib}

When the linear logistic model is misspecified, CEP estimates a
parameter that trades likelihood for calibration
(Theorem\nobreakspace{}\ref{thm:misspec}). This section studies, in the
designs of Section\nobreakspace{}\ref{sec:simulations} and with the
statistics defined there, how much out-of-sample calibration improves
and at what cost in log-loss, how the result compares with other
approaches, and how it depends on the aggregate, on the size of the
subgroups and on the recalibration family.

\subsection{Comparison with other approaches}\label{sec:comparators}

\begin{table}[t]\centering
\small
\caption{Comparison with maximum likelihood, $n=4000$, 100 paired replicates, test sets of $50{,}000$. Relative change (\%) of the global miscalibration statistic, of its covariate-dependent part (mean subgroup statistic minus global statistic) and of the maximum over covariates of the subgroup statistic, with the percentage of replicates in which it decreased in brackets (when AIC selected no interaction the fit is the ML fit and counts as unchanged); changes of log-loss and AUROC in thousandths. $^*$Post-processing of the ML fit; not a linear logistic model in the covariates.}\label{tab:comp}
\fitwidth{%
\begin{tabular}{@{}llccccc@{}}\toprule
Scenario & Method & Global & Covariate part & Max.\ over covariates & $\Delta$log-loss & $\Delta$AUROC \\
\midrule
Correct & CEP, mean, $\kappa=0.2$ & $0$ (45) & $+2$ (48) & $+1$ (51) & $+0.01$ & $-0.02$ \\
 & CEP, mean, $\kappa=0.5$ & $0$ (45) & $+2$ (48) & $+1$ (51) & $+0.01$ & $-0.02$ \\
 & CEP, weighted, $\kappa=0.5$ & $0$ (49) & $+4$ (42) & $+3$ (43) & $+0.02$ & $-0.03$ \\
 & CEP, mean, $\kappa$ by CV & $0$ (24) & $+1$ (19) & $+1$ (21) & $+0.01$ & $-0.01$ \\
 & Shrinkage (CV slope) & $+3$ (44) & $0$ (0) & $+1$ (44) & $+0.01$ & $0.00$ \\
 & Ridge (CV) & $+1$ (44) & $0$ (53) & $+1$ (44) & $0.00$ & $0.00$ \\
 & Interactions (AIC) & $+17$ (17) & $+38$ (6) & $+27$ (14) & $+0.53$ & $-0.55$ \\
 & Global recalibration$^*$ & $+36$ (14) & $+1$ (41) & $+17$ (14) & $+0.11$ & $0.00$ \\
 & Covariate recalibration$^*$ & $+54$ (19) & $+123$ (1) & $+72$ (2) & $+0.95$ & $-0.50$ \\\midrule
Omitted interactions & CEP, mean, $\kappa=0.2$ & $-34$ (100) & $+2$ (33) & $+1$ (42) & $+0.56$ & $-0.05$ \\
 & CEP, mean, $\kappa=0.5$ & $-41$ (100) & $+4$ (23) & $+3$ (39) & $+0.90$ & $-0.28$ \\
 & CEP, weighted, $\kappa=0.5$ & $-26$ (98) & $+4$ (35) & $-5$ (88) & $+1.00$ & $-0.74$ \\
 & CEP, mean, $\kappa$ by CV & $-36$ (97) & $+3$ (28) & $+2$ (40) & $+0.73$ & $-0.19$ \\
 & Shrinkage (CV slope) & $0$ (47) & $0$ (0) & $0$ (47) & $0.00$ & $0.00$ \\
 & Ridge (CV) & $0$ (47) & $0$ (56) & $0$ (47) & $0.00$ & $0.00$ \\
 & Interactions (AIC) & $-78$ (98) & $-92$ (100) & $-91$ (100) & $-31.98$ & $+31.91$ \\
 & Global recalibration$^*$ & $-71$ (97) & $-1$ (63) & $-12$ (99) & $-0.89$ & $0.00$ \\
 & Covariate recalibration$^*$ & $-70$ (97) & $-81$ (100) & $-83$ (100) & $-7.82$ & $+5.99$ \\\midrule
Heterogeneous slopes & CEP, mean, $\kappa=0.2$ & $-25$ (97) & $+3$ (27) & $+2$ (30) & $+0.16$ & $+0.15$ \\
 & CEP, mean, $\kappa=0.5$ & $-29$ (97) & $+4$ (25) & $+3$ (30) & $+0.23$ & $+0.12$ \\
 & CEP, weighted, $\kappa=0.5$ & $-10$ (96) & $+5$ (26) & $0$ (58) & $+0.30$ & $-0.21$ \\
 & CEP, mean, $\kappa$ by CV & $-21$ (75) & $+2$ (20) & $+2$ (24) & $+0.14$ & $+0.11$ \\
 & Shrinkage (CV slope) & $+1$ (48) & $0$ (0) & $0$ (48) & $0.00$ & $0.00$ \\
 & Ridge (CV) & $+1$ (48) & $0$ (46) & $0$ (47) & $+0.01$ & $0.00$ \\
 & Interactions (AIC) & $-52$ (94) & $-88$ (100) & $-90$ (100) & $-6.35$ & $+4.14$ \\
 & Global recalibration$^*$ & $-38$ (84) & $-1$ (66) & $-4$ (86) & $-0.25$ & $0.00$ \\
 & Covariate recalibration$^*$ & $-39$ (82) & $-82$ (100) & $-86$ (100) & $-6.14$ & $+4.34$ \\\midrule
Wrong link & CEP, mean, $\kappa=0.2$ & $0$ (65) & $+12$ (31) & $+2$ (34) & $+0.12$ & $-0.11$ \\
 & CEP, mean, $\kappa=0.5$ & $0$ (66) & $+14$ (30) & $+3$ (32) & $+0.15$ & $-0.14$ \\
 & CEP, weighted, $\kappa=0.5$ & $0$ (67) & $+14$ (31) & $+3$ (31) & $+0.15$ & $-0.14$ \\
 & CEP, mean, $\kappa$ by CV & $0$ (16) & $+5$ (5) & $+1$ (9) & $+0.05$ & $-0.05$ \\
 & Shrinkage (CV slope) & $0$ (48) & $0$ (0) & $0$ (48) & $0.00$ & $0.00$ \\
 & Ridge (CV) & $0$ (49) & $0$ (52) & $0$ (49) & $0.00$ & $0.00$ \\
 & Interactions (AIC) & $-69$ (97) & $+33$ (9) & $-50$ (97) & $-0.66$ & $-0.95$ \\
 & Global recalibration$^*$ & $-80$ (100) & $-1$ (64) & $-64$ (100) & $-1.90$ & $0.00$ \\
 & Covariate recalibration$^*$ & $-78$ (100) & $+18$ (36) & $-60$ (100) & $-1.46$ & $-0.46$ \\
\bottomrule
\end{tabular}
}
\end{table}

Table\nobreakspace{}\ref{tab:comp} compares CEP with five alternatives
on the same training and test sets. Ridge regression, with the penalty
at the minimum of the ten-fold cross-validated deviance over a grid that
extends to \(10^{-7}\) times the largest penalty, keeps the linear
logistic model in the original covariates, as CEP does. Interaction
selection extends the model: pairwise products and squares of the
continuous covariates are added to the ML fit by forward stepwise AIC
(on average 3.7 terms with omitted interactions at \(n=4000\)). Two
methods post-process the ML fit and are therefore not linear logistic
models: a global recalibration \(y\sim1+\hat\eta+\hat\eta^2\), and a
covariate-dependent recalibration with the union of the CEP features,
\((1,t,t^2)\otimes(1,x_1,\dots,x_p)\), both fitted on the training set.
Because the subgroup recalibration model nests the global one with the
same terms in \(\eta\), each subgroup statistic is the global statistic
plus a covariate-dependent part; the table reports the two separately.
In 15 of the 800 replicates (1 with omitted interactions at
\(n=1{,}000\), 7 with heterogeneous slopes at \(n=1{,}000\), 7 with
wrong link at \(n=1{,}000\)) a test fit used to compute the statistics
did not converge, for selected interactions and covariate recalibration,
because these models produced extreme predictions on the test set; these
replicates are excluded for all methods, so the comparison stays paired.

Three findings stand out. First, in these designs the gains of CEP with
the mean aggregate were global. With omitted interactions at \(n=4000\)
the global statistic fell by \(34\)\%, but the covariate-dependent part
changed by \(+2\)\% and decreased in only \(33\)\% of the replicates;
with heterogeneous slopes the pattern is the same. In these two designs,
of the CEP versions in the table only the weighted mean reduced the
maximum over covariates in most replicates, with omitted interactions by
\(4.8\)\% in \(88\)\% of the replicates. Second, post-processing is more
effective when the sample is large enough: at \(n=4000\) with omitted
interactions the global recalibration reduced the global statistic by
\(71\)\% and also lowered the log-loss, and the covariate-dependent
recalibration reduced the maximum over covariates by \(83\)\%. Both
adapt to sampling noise when there is nothing to correct, since their
extra coefficients are estimated from the same finite training sample:
under correct specification the global recalibration increased the
global statistic by \(36\)\% at \(n=4000\), and at \(n=1000\) the
covariate-dependent recalibration increased it by \(127\)\%, where CEP
changed it by less than \(1\)\%. Third, when the omitted terms are among
the candidates, as in our designs, selecting them is the most effective
remedy: with omitted interactions the AIC model reduced the maximum over
covariates by \(91\)\% and the log-loss by \(32\) thousandths, because
it estimates the missing terms rather than compensating for them. Ridge
regression stayed close to ML: at these sample sizes the cross-validated
penalty was small, and the global statistic changed by less than \(5\)\%
in every scenario at \(n=1000\) and \(n=4000\).

The two linear alternatives added to the comparison behave differently.
With \(\kappa\) chosen by cross-validation
(Tables\nobreakspace{}\ref{tab:cvsel}--\ref{tab:cvrules}), CEP kept most
of the global reduction of the fixed weights where the penalty helps
(\(-36\)\% with omitted interactions at \(n=4000\), where ML was chosen
in \(3\)\% of the replicates). Three features qualify this result. The
rule distinguished the scenarios only partially: at \(n=4000\) it chose
ML in \(54\)\% of the replicates under correct specification, with
negligible changes when it did not, but at \(n=1000\) it did not
distinguish heterogeneous slopes from the correct model. When the
penalty does reduce held-out miscalibration, the selected weight is
often the largest of the grid, which therefore bounds the penalty. And
the rules that bound the loss of log-likelihood or prefer the smallest
weight close to the minimum chose ML more often and retained less of the
calibration improvement. Uniform shrinkage by the cross-validated
calibration slope, the classical correction of optimism within the
linear model, changed the global statistic by less than \(3\)\% in every
scenario: at these sample sizes the ML slopes are hardly overfitted, and
the covariate-dependent part is unchanged by construction, since the
subgroup recalibration models contain an intercept and a slope in
\(\eta\).

The test sets of \(50{,}000\) observations make the paired comparison
precise; a single validation set of realistic size is much noisier. With
the first \(2{,}000\) observations of each test set, CEP with
\(\kappa=0.2\) improved the global statistic in \(93\)\% of the
replicates with omitted interactions (against \(100\)\% with the full
test sets), in \(81\)\% with heterogeneous slopes (against \(97\)\%) and
in \(49\)\% under correct specification. An external validation of
moderate size can confirm an effect of this magnitude only with some
uncertainty, and the absolute values in
Table\nobreakspace{}\ref{tab:abs} of
Appendix\nobreakspace{}\ref{app:tables} put the relative changes in
perspective.

\begin{table}[t]\centering
\small
\caption{Four further misspecifications of the linear predictor, $n=4000$, 40 paired replicates, test sets of $50{,}000$; statistics as in Table~\ref{tab:comp}. The designs add $0.6x_1^2$; multiply the predictor by $\exp(0.4x_1)$; add $0.5x_3\eta^2$; and replace it by $\eta(1-0.6x_3)+0.8x_3x_1$.}\label{tab:designs}
\fitwidth{%
\begin{tabular}{@{}llcccc@{}}\toprule
Design & Method & Global & Covariate part & Max.\ over covariates & $\Delta$log-loss \\
\midrule
Omitted square of x1 & CEP, mean, $\kappa=0.2$ & $-53$ (100) & $-9$ (100) & $-21$ (100) & $+2.28$ \\
 & CEP, mean, $\kappa=0.5$ & $-77$ (100) & $-18$ (100) & $-31$ (100) & $+6.19$ \\
 & CEP, weighted, $\kappa=0.5$ & $-75$ (100) & $-17$ (100) & $-30$ (100) & $+5.69$ \\\midrule
Slope varying with x1 & CEP, mean, $\kappa=0.2$ & $-23$ (100) & $+27$ (0) & $+2$ (28) & $+0.76$ \\
 & CEP, mean, $\kappa=0.5$ & $-41$ (100) & $+53$ (0) & $+9$ (12) & $+2.26$ \\
 & CEP, weighted, $\kappa=0.5$ & $-31$ (100) & $+38$ (0) & $+4$ (15) & $+1.42$ \\\midrule
Curvature only where x3 = 1 & CEP, mean, $\kappa=0.2$ & $-1$ (55) & $-1$ (78) & $-3$ (98) & $+0.52$ \\
 & CEP, mean, $\kappa=0.5$ & $+4$ (42) & $-3$ (85) & $-9$ (100) & $+1.79$ \\
 & CEP, weighted, $\kappa=0.5$ & $+71$ (30) & $-6$ (88) & $-35$ (100) & $+7.65$ \\\midrule
Slope and x1 effect differ with x3 & CEP, mean, $\kappa=0.2$ & $-7$ (98) & $+6$ (42) & $+4$ (40) & $+0.17$ \\
 & CEP, mean, $\kappa=0.5$ & $-7$ (98) & $+7$ (40) & $+5$ (40) & $+0.19$ \\
 & CEP, weighted, $\kappa=0.5$ & $-8$ (92) & $+19$ (35) & $+15$ (35) & $+0.35$ \\
\bottomrule
\end{tabular}
}
\end{table}

The split between the two components is a property of the designs, not
of the method. Table\nobreakspace{}\ref{tab:designs} repeats the
decomposition for four further misspecifications. With an omitted square
of \(x_1\) the mean aggregate at \(\kappa=0.2\) reduced the
covariate-dependent part by \(9\)\% and the maximum over covariates by
\(21\)\%, in \(100\)\% of the replicates, at a larger cost in log-loss
(\(2.3\) thousandths). With a slope that varies with the continuous
covariate \(x_1\) it reduced the global part but \emph{increased} the
covariate-dependent part by \(27\)\% at \(\kappa=0.2\) and by \(53\)\%
at \(\kappa=0.5\), in every replicate. The penalty moves the
coefficients in the direction that lowers the sum of the training gains;
which component of the test statistic falls, and whether the other
rises, depends on how the missing structure projects on the linear
predictor and on the features of the families, and we have no general
characterisation of it. The covariate-dependent part can therefore
increase, and a user who cares about it should check it on held-out
data.

In summary, with the mean aggregate at \(\kappa=0.2\) CEP reduced the
global statistic by between \(7\)\% and \(53\)\% in 5 of the 7
misspecified designs, changed it by less than \(1\)\% in the other 2 (a
wrong link and curvature confined to one subgroup), and changed little
when the model was correct; its effect on subgroup differences depended
on the design. It does not replace post-hoc recalibration when the model
can be replaced by a recalibrated one, nor the search for missing terms.

\subsection{Subgroups of different size}\label{sec:groups}

To study subgroups of different size, we added a binary covariate
\(x_5\) with prevalence \(0.05\) to the base model (coefficient \(0.3\))
and multiplied the logit by \(1+0.6x_3\) (\emph{half}), by \(1+1.5x_5\)
(\emph{rare}), or by \(1+0.6x_3+1.5x_5\) (\emph{both}); \(x_3\) has
prevalence \(0.5\). With \(n=4000\), 20 replicates and test sets of
\(100{,}000\), we measured the miscalibration statistic within each
level of \(x_3\) and of \(x_5\) (Table\nobreakspace{}\ref{tab:groups}).
At ML the gain of \(x_3\) was \(19.2\) in the \emph{half} design and
that of \(x_5\) was \(13.3\) in the \emph{rare} design, although the
departure in the small group is more than twice as large: in this
design, prevalence reduced the weight of the small subgroup, although it
is only one of the determinants of the gain. CEP reduced the global
statistic in the \emph{half} design from 0.54 to 0.43 at \(\kappa=0.5\),
but the statistics within \(x_3=0\) and \(x_3=1\) did not decrease (5.52
and 4.07 at ML, 5.88 and 4.19 at \(\kappa=0.5\)). The ML fit is already
calibrated in the large within each level of \(x_3\); the remaining
miscalibration is a difference of slope, which a model without the
interaction \(x_3\eta\) cannot generally represent exactly. An explicit
weight proportional to \(\pi_j(1-\pi_j)\) (not shown) did not change
this and worsened the rare subgroup.

\begin{table}[t]\centering
\small
\caption{Subgroups of different size: mean test miscalibration statistic per 1000 observations of the respective (sub)group, overall and within each level of $x_3$ (prevalence $0.5$) and $x_5$ (prevalence $0.05$), and test log-loss; $n=4000$, 20 replicates.}\label{tab:groups}
\begin{tabular}{@{}llcccccc@{}}\toprule
Design & $\kappa$ & Global & $x_3=0$ & $x_3=1$ & $x_5=0$ & $x_5=1$ & Log-loss ($\times1000$) \\
\midrule
Correct & ML & 0.27 & 0.49 & 0.43 & 0.29 & 3.54 & 554.6 \\
 & $0.2$ & 0.27 & 0.51 & 0.45 & 0.29 & 3.83 & 554.6 \\
 & $0.5$ & 0.27 & 0.51 & 0.45 & 0.29 & 3.89 & 554.6 \\
 & $1.0$ & 0.27 & 0.51 & 0.45 & 0.29 & 3.93 & 554.6 \\\midrule
Half ($x_3$) & ML & 0.54 & 5.52 & 4.07 & 0.58 & 3.72 & 512.3 \\
 & $0.2$ & 0.44 & 5.81 & 4.14 & 0.49 & 4.37 & 512.6 \\
 & $0.5$ & 0.43 & 5.88 & 4.19 & 0.48 & 4.59 & 512.7 \\
 & $1.0$ & 0.42 & 5.90 & 4.21 & 0.47 & 4.70 & 512.7 \\\midrule
Rare ($x_5$) & ML & 0.23 & 0.49 & 0.31 & 0.38 & 61.77 & 547.0 \\
 & $0.2$ & 0.23 & 0.52 & 0.32 & 0.38 & 62.59 & 547.0 \\
 & $0.5$ & 0.23 & 0.52 & 0.32 & 0.38 & 62.84 & 547.1 \\
 & $1.0$ & 0.23 & 0.52 & 0.32 & 0.38 & 62.94 & 547.1 \\\midrule
Both & ML & 0.52 & 4.36 & 5.23 & 0.52 & 54.05 & 505.2 \\
 & $0.2$ & 0.37 & 4.65 & 5.14 & 0.43 & 51.82 & 505.3 \\
 & $0.5$ & 0.35 & 4.72 & 5.17 & 0.42 & 51.86 & 505.4 \\
 & $1.0$ & 0.34 & 4.76 & 5.19 & 0.41 & 51.92 & 505.4 \\
\bottomrule
\end{tabular}
\end{table}

\subsection{Aggregates and weights}\label{sec:aggregates}

Table\nobreakspace{}\ref{tab:main} compares the aggregates of CEP in
paired replicates (same training and test data for every method), with
the subgroup statistics in their original form.

\begin{table}[t]\centering
\small
\caption{Paired comparison with maximum likelihood, $n=4000$, 100 replicates, test sets of $50{,}000$. Relative change (\%) of the test miscalibration (global; mean and maximum over the four covariates; isotonic mean), with the percentage of replicates in which it decreased in brackets; changes of log-loss and AUROC in thousandths. The replicates are independent of those of Table~\ref{tab:comp}, so the two tables differ by simulation error.}\label{tab:main}
\fitwidth{%
\begin{tabular}{@{}llcccccc@{}}\toprule
Scenario & Aggregate & Global & Subgroup mean & Max.\ over covariates & Isotonic mean & $\Delta$log-loss & $\Delta$AUROC \\
\midrule
Correct & Mean, $\kappa=0.2$ & $0$ (49) & $+2$ & $+2$ (48) & $0$ & $+0.02$ & $-0.03$ \\
 & Mean, $\kappa=0.5$ & $0$ (50) & $+2$ & $+3$ (48) & $0$ & $+0.02$ & $-0.03$ \\
 & Weighted mean, $\kappa=0.5$ & $0$ (50) & $+2$ & $+4$ (47) & $0$ & $+0.03$ & $-0.04$ \\
 & Soft max $\tau=0.25$, $\kappa=0.5$ & $+1$ (47) & $+15$ & $+23$ (33) & $+2$ & $+0.19$ & $-0.26$ \\\midrule
Omitted interactions & Mean, $\kappa=0.2$ & $-32$ (100) & $-8$ & $+1$ (43) & $-4$ & $+0.56$ & $-0.07$ \\
 & Mean, $\kappa=0.5$ & $-39$ (100) & $-9$ & $+3$ (42) & $-5$ & $+0.88$ & $-0.29$ \\
 & Weighted mean, $\kappa=0.5$ & $-24$ (93) & $-5$ & $-5$ (89) & $-1$ & $+1.03$ & $-0.79$ \\
 & Soft max $\tau=0.25$, $\kappa=0.5$ & $-4$ (58) & $+38$ & $-12$ (83) & $+19$ & $+5.97$ & $-7.14$ \\\midrule
Heterogeneous slopes & Mean, $\kappa=0.2$ & $-24$ (94) & $-3$ & $+3$ (29) & $-1$ & $+0.22$ & $+0.09$ \\
 & Mean, $\kappa=0.5$ & $-27$ (94) & $-3$ & $+4$ (25) & $-1$ & $+0.31$ & $+0.05$ \\
 & Weighted mean, $\kappa=0.5$ & $-10$ (92) & $+1$ & $0$ (54) & $+1$ & $+0.28$ & $-0.19$ \\
 & Soft max $\tau=0.25$, $\kappa=0.5$ & $+5$ (45) & $+88$ & $0$ (71) & $+40$ & $+6.62$ & $-7.40$ \\\midrule
Wrong link & Mean, $\kappa=0.2$ & $0$ (61) & $+1$ & $+2$ (34) & $0$ & $+0.09$ & $-0.08$ \\
 & Mean, $\kappa=0.5$ & $0$ (62) & $+1$ & $+2$ (34) & $+1$ & $+0.12$ & $-0.11$ \\
 & Weighted mean, $\kappa=0.5$ & $0$ (63) & $+1$ & $+2$ (34) & $+1$ & $+0.12$ & $-0.11$ \\
 & Soft max $\tau=0.25$, $\kappa=0.5$ & $-1$ (62) & $+6$ & $+12$ (29) & $+3$ & $+0.54$ & $-0.50$ \\
\bottomrule
\end{tabular}
}
\end{table}

With omitted interactions and heterogeneous slopes the mean aggregate
reduced the global miscalibration in \(94\)--\(100\)\% of the replicates
at \(\kappa=0.2\), and the mean subgroup miscalibration by
\(3\)--\(8\)\%, while the maximum over covariates changed by
\(+1\)--\(+3\)\%. The global miscalibration improves most, and in these
designs Table\nobreakspace{}\ref{tab:comp} shows that the decrease of
the subgroup statistics comes from their global part. Every family
contains the terms in \(t\) and \(t^2\) without interaction, so the mean
counts them once per covariate, and the curvature of the logit is the
part of the miscalibration that a linear predictor can best correct. The
maximum is typically attained at the covariate whose miscalibration
comes from a term the model lacks (the interaction with \(x_3\)), which
no linear predictor can produce.

The soft maximum with small \(\tau\) concentrates the penalty on the
family with the largest gain: with omitted interactions it reduced the
maximum over covariates by \(12\)\%, but raised the mean subgroup
miscalibration by \(38\)\% and the log-loss by \(6.0\) per mille,
levelling the subgroups as group distributionally robust optimisation
does \citep{sagawa2020,martinez2020}. The weighted mean, with weights
proportional to \(S_j(\hat\beta)\) rounded to the integers
\(1,\dots,4\), is intermediate: with omitted interactions it reduced the
global miscalibration in \(93\)\% of the replicates and the maximum over
covariates in \(89\)\%, both at once in \(82\)\%. Under correct
specification the mean and the weighted mean changed the test
miscalibration by a few per cent in either direction, about half of the
replicates improving, while the soft maximum worsened it; a wrong link
cannot be corrected, since the estimator stays in the linear-logistic
model. Table\nobreakspace{}\ref{tab:main1000} in
Appendix\nobreakspace{}\ref{app:tables} reports \(n=1000\) and two
intermediate temperatures.

\subsection{Recalibration families}\label{sec:fam-sim}

\begin{table}[t]\centering
\small
\caption{Recalibration families, $\kappa=0.2$, $n=4000$, 40 paired replicates. Omitted interactions: relative change (\%) of the test miscalibration and change of log-loss (per mille); last columns: change of log-loss under correct specification and computing time of the path.}\label{tab:families}
\fitwidth{%
\begin{tabular}{@{}lccccccc@{}}\toprule
Family & Global & Subgroup mean & Max. & Isotonic & $\Delta$log-loss & $\Delta$log-loss (correct) & s per fit \\
\midrule
Polynomial, m = 1 & $+3$ & $+1$ & $-1$ & $0$ & $+0.12$ & $0.00$ & $3.20$ \\
Polynomial, m = 2 & $-31$ & $-8$ & $+1$ & $-4$ & $+0.49$ & $-0.01$ & $4.08$ \\
Polynomial, m = 3 & $-30$ & $-8$ & $+1$ & $-4$ & $+0.44$ & $0.00$ & $6.65$ \\
Polynomial, m = 3, monotone & $-30$ & $-8$ & $+1$ & $-4$ & $+0.44$ & $0.00$ & $16.85$ \\
Spline, m = 2, K = 4 & $-29$ & $-8$ & $+1$ & $-4$ & $+0.45$ & $+0.01$ & $10.32$ \\
Spline, m = 3, K = 3 & $-29$ & $-8$ & $+1$ & $-4$ & $+0.43$ & $0.00$ & $13.63$ \\
Spline, m = 3, K = 3, monotone & $-28$ & $-7$ & $+1$ & $-4$ & $+0.42$ & $+0.01$ & $23.29$ \\
Spline, m = 3, K = 6, monotone & $-27$ & $-7$ & $+1$ & $-4$ & $+0.42$ & $+0.02$ & $28.00$ \\
\bottomrule
\end{tabular}
}
\end{table}

Table\nobreakspace{}\ref{tab:families}: degree \(1\) has little effect,
in line with Proposition\nobreakspace{}\ref{prop:void}; degrees \(2\)
and \(3\), splines and their monotone versions give similar results, and
richer families do not improve on the quadratic polynomial. A heuristic
explanation is that \(S_j(\hat\beta)\) is approximately a quadratic form
with \(q-r_j\) degrees of freedom, where \(r_j\) is the number of
features in the column space of \(X\)
(Lemma\nobreakspace{}\ref{lem:quad}), so the noise of the penalty grows
with \(q\) while the recalibration gain that a change of \(\beta\) can
remove does not. For the monotone families the minimum slope reported by
the software on the observed support was at least \(\delta\) in 100.0\%
of the 240 fits (smallest value \(0.001\)).

\section{Application: 30-day mortality after myocardial infarction}\label{sec:application}

\begin{table}[t]\centering
\small
\caption{GUSTO-I, external validation by region: development in 8 of the 16 regions, validation in the other 8, 20 random splits of the regions. Mean test miscalibration statistics per 1000 validation observations; relative change from maximum likelihood (\%) with the percentage of splits in which the statistic decreased in brackets. $^*$Post-processing of the ML fit; not a linear logistic model in the covariates.}\label{tab:gusto}
\fitwidth{%
\begin{tabular}{@{}lcccccccc@{}}\toprule
Method & Global & Covariate part & Max.\ over cov. & Global (\%) & Covariate part (\%) & Max.\ (\%) & Log-loss ($\times1000$) & AUROC \\
\midrule
Maximum likelihood & $0.27$ & $0.25$ & $0.96$ &  &  &  & $204.63$ & $0.816$ \\\midrule
CEP, mean, $\kappa=0.2$ & $0.25$ & $0.26$ & $0.91$ & $-6$ (90) & $+1$ (40) & $-6$ (60) & $204.68$ & $0.816$ \\
CEP, mean, $\kappa=0.5$ & $0.25$ & $0.26$ & $0.90$ & $-6$ (90) & $+1$ (40) & $-6$ (60) & $204.68$ & $0.816$ \\
CEP, weighted, $\kappa=0.5$ & $0.25$ & $0.27$ & $0.93$ & $-7$ (95) & $+7$ (40) & $-3$ (60) & $204.79$ & $0.816$ \\
CEP, mean, $\kappa$ by CV & $0.26$ & $0.25$ & $0.95$ & $-1$ (25) & $0$ (15) & $-2$ (25) & $204.63$ & $0.816$ \\\midrule
Shrinkage (CV slope) & $0.26$ & $0.25$ & $0.96$ & $-3$ (70) & $0$ (0) & $-1$ (70) & $204.62$ & $0.816$ \\
Ridge (CV) & $0.27$ & $0.25$ & $0.96$ & $-1$ (45) & $-1$ (90) & $0$ (65) & $204.62$ & $0.816$ \\\midrule
Interactions (AIC) & $0.44$ & $0.20$ & $1.00$ & $+66$ (10) & $-22$ (90) & $+4$ (40) & $202.91$ & $0.822$ \\
Global recalibration$^*$ & $0.24$ & $0.26$ & $0.94$ & $-9$ (70) & $+2$ (10) & $-3$ (70) & $204.60$ & $0.816$ \\
Covariate recalibration$^*$ & $0.30$ & $0.20$ & $0.74$ & $+10$ (40) & $-22$ (90) & $-24$ (75) & $204.07$ & $0.817$ \\
\bottomrule
\end{tabular}
}
\end{table}

The GUSTO-I trial randomised 41,021 patients with acute myocardial
infarction to four thrombolytic strategies \citep{gusto1993}; the
anonymised copy distributed with the R package \texttt{predtools}
\citep{predtools} contains 40,830 patients, \(7.0\)\% of whom died
within 30 days. We fitted a logistic model with eight covariates of the
model of \citet{lee1995}, all entered linearly: age, Killip class
(1--4), systolic blood pressure and heart rate (winsorised at 60--200
mmHg and 40--150 beats per minute), anterior infarct, previous infarct,
female sex and diabetes. Blood pressure and heart rate have nonlinear
effects \citep{lee1995}, so the model is a simple, mildly misspecified
version of published scores. For each of 20 random splits, 8 of the 16
regions coded in the data formed the development set (on average 20,990
patients) and the other 8 the validation set, an external validation
across regions \citep{steyerberg2019}. The methods are those of
Table\nobreakspace{}\ref{tab:comp}, with the same covariate families;
the interactions considered by the AIC search are all pairwise products
and the squares of age, blood pressure and heart rate.

Table\nobreakspace{}\ref{tab:gusto} reports the results. According to
the evaluated statistics, the ML model showed relatively little
miscalibration in the validation regions: the global statistic was
\(0.27\) per 1000 observations, against \(1.23\) in the simulations with
omitted interactions at \(n=4000\). CEP with \(\kappa=0.2\) reduced the
global statistic by \(6\)\% and the maximum over covariates by \(6\)\%,
in \(90\)\% and \(60\)\% of the splits, with an increase in log-loss of
\(0.05\) thousandths; the covariate-dependent part changed by
\(+0.8\)\%. In absolute terms these changes are small, and the
cross-validation rule chose ML in 14 of the 20 splits: within the
development regions the cross-fitted gain increased with \(\kappa\)
(from 0.895 at ML to 0.913 at \(\kappa=1\), per 1000 observations),
whereas in the validation regions the global statistic decreased (from
0.268 to 0.253), which suggests that the small improvement observed
across regions was not captured by the internal cross-validation
criterion. The cross-validated calibration slope was close to one (mean
0.994), so shrinkage changed little. Because the regional splits
overlap, the proportion of splits showing improvement describes
stability across the selected partitions and should not be interpreted
as a frequency from independent external validations; for the same
reason we do not use the variation across splits as a standard error.
Post-hoc recalibration with covariates reduced the covariate-dependent
part by \(22\)\% but increased the global statistic by \(10\)\%, and
interaction selection gave the best log-loss and AUROC but a global
statistic \(66\)\% higher than ML. In this application, CEP produced
only small changes in predictive performance and calibration, fairly
consistent across regions, because the linear model left little
miscalibration that a change of its coefficients could remove.

\begin{table}[t]\centering
\small
\caption{GUSTO-I, internal-external validation: each of the 16 regions is left out in turn. O/E, calibration slope and AUROC: random-effects pooled estimate with 95\% prediction interval for a new region in brackets; $\Delta$ log-loss: pooled increase relative to ML with 95\% confidence interval; global statistic and maximum over covariates: mean over regions, with the number of regions in which the statistic was lower than for ML.}\label{tab:loro}
\fitwidth{%
\begin{tabular}{@{}lcccccc@{}}\toprule
Method & O/E & Calibration slope & AUROC & $\Delta$ log-loss (\textperthousand) & Global & Max.\ over cov. \\
\midrule
Maximum likelihood & 1.007 (0.837, 1.211) & 0.996 (0.875, 1.118) & 0.818 (0.807, 0.828) &  & 1.05 & 3.44 \\
CEP, mean, $\kappa=0.2$ & 1.007 (0.838, 1.210) & 0.997 (0.878, 1.116) & 0.818 (0.807, 0.828) & 0.07 (-0.08, 0.22) & 1.03 (9/16) & 3.44 (8/16) \\
CEP, mean, $\kappa=0.5$ & 1.007 (0.838, 1.210) & 0.997 (0.878, 1.116) & 0.818 (0.807, 0.828) & 0.07 (-0.08, 0.23) & 1.03 (9/16) & 3.44 (7/16) \\
\bottomrule
\end{tabular}
}
\end{table}

\begin{figure}

{\centering \includegraphics{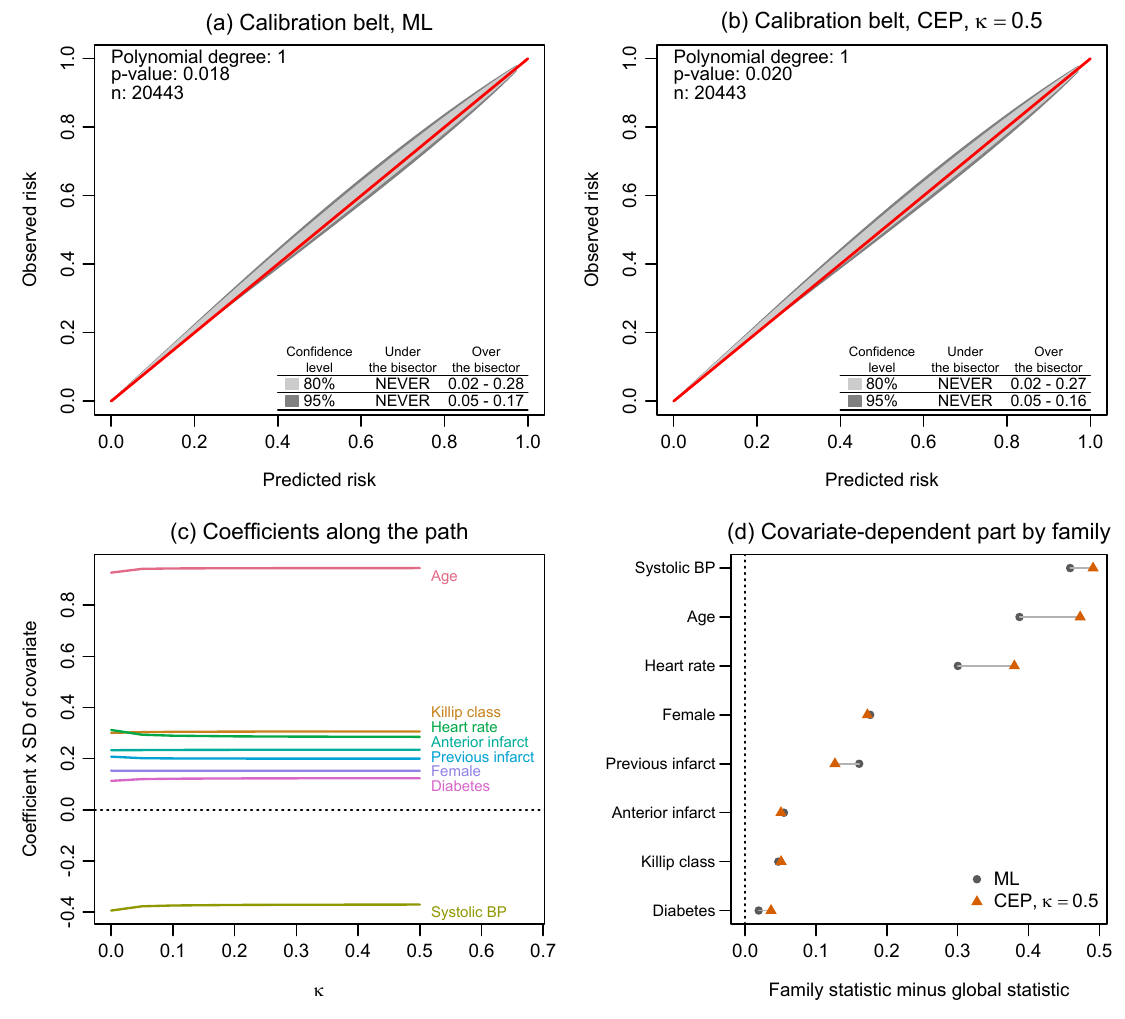} 

}

\caption{GUSTO-I, first random regional split (validation regions). (a, b) GiViTI calibration belts \citep{finazzi2011,nattino2014} of ML and of CEP with $\kappa=0.5$, with the 80\% and 95\% belts and the ranges of predicted risk where they exclude the bisector; (c) coefficients, multiplied by the standard deviation of the covariate, along the mean path; (d) covariate-dependent part of each family statistic (family statistic minus global statistic, per 1000 validation observations) for ML (circles) and CEP (triangles).\label{fig:gusto}}\label{fig:fig-gusto}
\end{figure}

Because the random regional splits overlap, we also used
internal-external validation \citep{royston2004,steyerberg2016}: each
region was left out in turn, the model was fitted on the other 15 and
evaluated on it, and the per-region estimates were pooled by
random-effects meta-analysis \citep{dersimonian1986,riley2011}, with
standard errors of the AUROC from \citet{hanley1982} and 95\% prediction
intervals for a new region \citep{riley2016}.
Table\nobreakspace{}\ref{tab:loro} reports the results; O/E, calibration
slope, AUROC and the log-loss difference are random-effects pooled
estimates, whereas the two miscalibration statistics are descriptive
means over regions. These means are larger than the statistics of
Table\nobreakspace{}\ref{tab:gusto} because each is computed on a
single, smaller region: the statistics are per 1000 observations but,
being maximised gains, carry a positive bias of order \(1/n\) per
observation that is larger in small validation sets. The estimated
between-region standard deviation was 0.000 for the AUROC, so its
prediction interval is close to its confidence interval, and 0.052 for
the calibration slope; with 16 regions an estimate of zero does not
establish that the regions are homogeneous in discrimination. The pooled
O/E ratio, calibration slope and AUROC of CEP were close to those of ML,
and the between-region heterogeneity, reflected in the prediction
intervals, was much larger than the differences between the methods. The
global statistic was lower than for ML in 9 of the 16 regions with
\(\kappa=0.2\), and the pooled increase in log-loss was 0.07
thousandths. These results agree with the random splits: in GUSTO-I CEP
changed the predictions little, in either direction.
Figure\nobreakspace{}\ref{fig:gusto} shows one split: the calibration
belts of the two fits were almost identical (GiViTI test \(p=0.018\) and
\(0.020\)), the coefficients hardly moved along the path, and the
covariate-dependent part of each family changed by small amounts,
increasing for most families. With about 20,000 validation patients the
test detects a small deviation: relatively little miscalibration in size
is not the same as no evidence of miscalibration.
Figures\nobreakspace{}\ref{fig:gusto} and\nobreakspace{}\ref{fig:adult}
are meant as a contrast between a model that the evaluated statistics
find to have little miscalibration and one they find clearly
miscalibrated.

\section{Application: income above 50,000 dollars}\label{sec:adult}

In GUSTO-I the linear model showed relatively little miscalibration by
the evaluated statistics, so the application could not show what CEP
does when maximum likelihood is clearly miscalibrated. As a second
application we used the Adult data of the 1994 US Census
\citep{kohavi1996,adultuci}: 32,561 adults with known income, \(24.1\)\%
of whom earned more than 50,000 dollars a year. We fitted a logistic
model with seven covariates entered linearly: age, years of education
and weekly working hours (continuous), and indicators of male sex, being
married, white ethnicity and any capital gain. The linear model is
misspecified: on the development sets the largest recalibration gain
\(S_j\) of the ML fit was on average \(61\), against a null level of
about \(1.5\) (Section\nobreakspace{}\ref{sec:nulllevel}). For each of
20 random splits, half of the data (16,280 observations) formed the
development set and the other half the validation set; methods and
families are those of Table\nobreakspace{}\ref{tab:gusto}, and the AIC
search considers all pairwise products and the squares of the three
continuous covariates. Being random halves of one sample, the splits
give a held-out validation in the same population, not an assessment of
transportability.

\begin{table}[t]\centering
\small
\caption{Adult data: development on a random half, validation on the other half, 20 random splits. Mean test miscalibration statistics per 1000 validation observations; relative change from maximum likelihood (\%) with the percentage of splits in which the statistic decreased in brackets. $^*$Post-processing of the ML fit; not a linear logistic model in the covariates.}\label{tab:adult}
\fitwidth{%
\begin{tabular}{@{}lcccccccc@{}}\toprule
Method & Global & Covariate part & Max.\ over cov. & Global (\%) & Covariate part (\%) & Max.\ (\%) & Log-loss ($\times1000$) & AUROC \\
\midrule
Maximum likelihood & $1.99$ & $1.05$ & $4.11$ &  &  &  & $357.1$ & $0.883$ \\\midrule
CEP, mean, $\kappa=0.2$ & $0.78$ & $1.43$ & $3.34$ & $-61$ (100) & $+37$ (0) & $-19$ (90) & $359.2$ & $0.881$ \\
CEP, mean, $\kappa=0.5$ & $0.65$ & $1.53$ & $3.40$ & $-67$ (100) & $+46$ (0) & $-17$ (85) & $359.9$ & $0.880$ \\
CEP, weighted, $\kappa=0.5$ & $0.63$ & $1.56$ & $3.34$ & $-68$ (100) & $+49$ (0) & $-19$ (90) & $359.8$ & $0.880$ \\
CEP, mean, $\kappa$ by CV & $0.65$ & $1.53$ & $3.40$ & $-67$ (100) & $+46$ (0) & $-17$ (85) & $359.9$ & $0.880$ \\\midrule
Shrinkage (CV slope) & $1.99$ & $1.05$ & $4.11$ & $0$ (50) & $0$ (0) & $0$ (50) & $357.1$ & $0.883$ \\
Ridge (CV) & $2.00$ & $1.05$ & $4.13$ & $0$ (40) & $0$ (60) & $0$ (30) & $357.1$ & $0.883$ \\\midrule
Interactions (AIC) & $0.17$ & $0.23$ & $0.72$ & $-91$ (100) & $-78$ (100) & $-83$ (100) & $340.7$ & $0.893$ \\
Global recalibration$^*$ & $0.18$ & $1.08$ & $2.44$ & $-91$ (100) & $+3$ (5) & $-41$ (100) & $355.3$ & $0.883$ \\
Covariate recalibration$^*$ & $0.19$ & $0.22$ & $0.75$ & $-90$ (100) & $-79$ (100) & $-82$ (100) & $350.2$ & $0.886$ \\
\bottomrule
\end{tabular}
}
\end{table}

\begin{figure}

{\centering \includegraphics{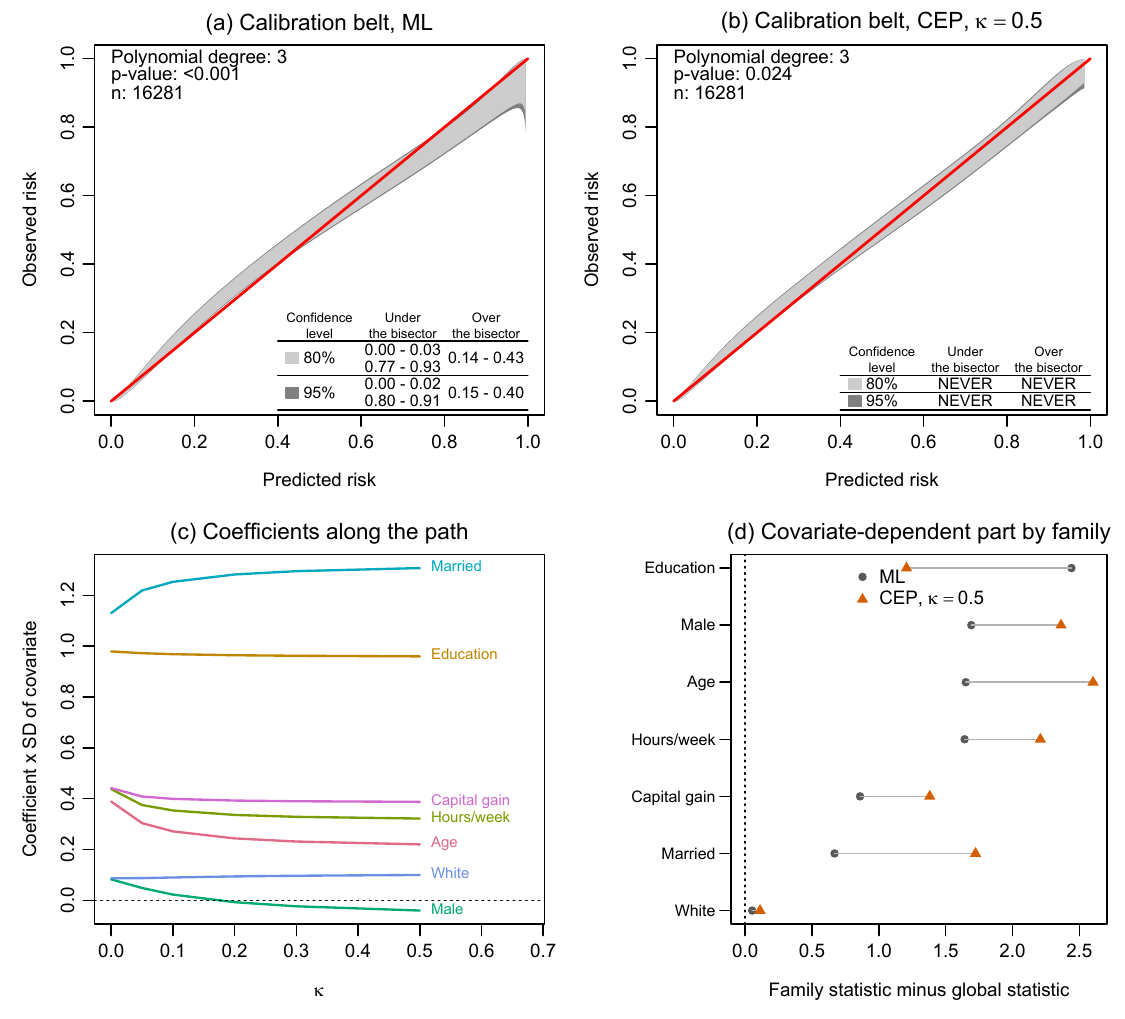} 

}

\caption{Adult data, first random split; panels as in Figure~\ref{fig:gusto}. Panel (d) shows the covariate-dependent part only: the family statistics themselves, which include the global component, decreased for every family.\label{fig:adult}}\label{fig:fig-adult}
\end{figure}

Table\nobreakspace{}\ref{tab:adult} reports the results. Here ML was
clearly miscalibrated: its global statistic was \(1.99\) per 1000
observations, against \(0.27\) in GUSTO-I. CEP with \(\kappa=0.2\) and
\(0.5\) reduced the global statistic by \(61\)\% and \(67\)\%, and the
maximum over covariates by \(19\)\% and \(17\)\%; with \(\kappa=0.5\)
the two statistics decreased in \(100\)\% and \(85\)\% of the splits, at
a cost of \(2.8\) thousandths in log-loss and \(0.003\) in AUROC. As in
the designs with omitted interactions, the covariate-dependent part
increased (\(+46\)\%): CEP traded likelihood mainly for global
calibration. The cross-validation rule chose the largest weight of the
grid, \(\kappa=0.5\), in 20 of the 20 splits. The minimum of the
cross-fitted gain was thus at the upper boundary of the grid: the
selection shows that \(\kappa=0.5\) was preferred to smaller weights,
not that it is preferable to larger ones, and the boundary is a choice
of the user. Global recalibration of the ML fit reached a lower global
statistic, and recalibration with covariates and the selected
interactions removed most of the covariate-dependent part, with a better
log-loss; these methods change the model class, which CEP does not.
Among the linear logistic models in the given covariates that we
compared, CEP gave the lowest global statistic and maximum over
covariates, at a small cost in discrimination.
Figure\nobreakspace{}\ref{fig:adult} shows one split. The 95\%
calibration belt of ML lay above the bisector for predicted risks
between 0.15 and 0.40 (under-prediction) and below it at the lowest and
highest risks (GiViTI test \(p<0.001\)); the belt of CEP with
\(\kappa=0.5\) did not exclude the bisector at either confidence level,
although the test still rejected (\(p=0.024\)). The two are different
criteria: the test assesses jointly all coefficients of the selected
recalibration polynomial, whereas the belt is a confidence region for
the calibration curve, which can contain the bisector at every risk even
when the coefficients jointly differ from those of the bisector; a belt
that never excludes the bisector does not mean a non-significant test.
Along the path the coefficient of marriage increased, those of age,
working hours and male sex decreased, the last one to about zero. The
family statistics, which include the global component, decreased for
every covariate, but their covariate-dependent part increased for all
families except education (panel d), in line with
Table\nobreakspace{}\ref{tab:adult}. The demographic covariates here
define subgroups for calibration only; these results do not support
conclusions about fairness across those groups.

\section{Discussion}

CEP is an estimator of the coefficients of a linear logistic model
defined by a saddle-point criterion: the likelihood, minus the gain that
a recalibration of the fitted predictor could still achieve. It turns
calibration diagnostics into an estimating criterion while keeping the
fitted model a linear logistic model in the original covariates. The
theory shows that it is a valid alternative to maximum likelihood when
the model is correct. A maximiser exists for every weight; the
population criterion identifies the true parameter for every weight; the
estimator is consistent whether the weight is fixed, grows more slowly
than \(n\) or is a fixed fraction of \(\lambda_{\rm ref}\); with the
mean aggregate it is asymptotically normal, with a variance that is
never below that of maximum likelihood and in our designs was close to
it, and for weights of smaller order than \(n\) it is unique with
probability tending to one and is reached by continuation from the ML
fit (for the other aggregates uniqueness is proved for weights of order
\(o(n^{1/3})\)). None of these results needs the ridge when the
recalibration designs have full rank at the truth: the ridge is a
regulariser of the inner problem, needed at parameter values where those
designs lose rank and in our treatment of misspecification; in the
simulations its effect at \(\varepsilon=10^{-3}\) was negligible when
the model was correct and a small shift of the target when it was not
(Section\nobreakspace{}\ref{sec:ridge}). The main gap of the theory
concerns the recommended use: for a fixed relative weight \(\kappa\) the
absolute penalty grows like \(n\), a regime in which consistency and
asymptotic normality hold under identification conditions that the
default families satisfy, but uniqueness is not covered
(Table\nobreakspace{}\ref{tab:regimes}), and in finite samples global
optimality can only be probed numerically
(Section\nobreakspace{}\ref{sec:global}).

\paragraph{When CEP is useful.}

The simulations point to a specific use: improving the global
calibration of a logistic model whose terms are fixed, for instance
because the covariate set is prescribed or the coefficients must remain
interpretable and comparable with earlier models. In that setting CEP
with the mean aggregate reduced the global miscalibration statistic
substantially in most of the misspecified designs, at a cost in log-loss
below one thousandth in most of them, and changed almost nothing when
the model was correct, where post-hoc recalibration worsened calibration
by adapting to sampling noise. When the largest covariate-specific
miscalibration matters, the best aggregate depended on the design: with
omitted interactions the mean weighted by the initial recalibration
gains improved it in most replicates while keeping most of the global
gain, but with an omitted square the simple mean did as well, with
curvature confined to one subgroup the weighted mean lost the global
gain, and in GUSTO-I the simple mean reduced the maximum over covariates
more. In GUSTO-I the gains were small and fairly consistent across
regions, which is what one should expect when the miscalibration of the
linear model is small; in the Adult data, where the linear model was
clearly miscalibrated, CEP reduced the global statistic substantially
and the maximum over covariates moderately, while the
covariate-dependent part increased, as in the simulated designs with
omitted interactions.

\paragraph{When CEP is less useful.}

CEP does not model what the linear predictor lacks. When the slope of
the logit differs within a subgroup that contains half of the sample, no
weight reduced the miscalibration within that subgroup in our designs
(Section\nobreakspace{}\ref{sec:groups}): without the interaction,
changing the coefficients can move miscalibration between subgroups but
cannot generally eliminate it. A small subgroup weighs little in the
penalty: with a subgroup of prevalence \(0.05\) whose logit slope
differed, its miscalibration statistic changed from 61.77 at ML to 62.84
at \(\kappa=0.5\) per 1000 of its observations, so CEP does not protect
small subgroups. Its gains with the mean aggregate came from the part of
the miscalibration shared by all subgroups in the designs of
Table\nobreakspace{}\ref{tab:comp}, while in further designs the
covariate-dependent part decreased or increased, so covariate-dependent
miscalibration can increase and should be checked on held-out data. If
the model may be replaced by a recalibrated one, post-hoc recalibration
achieved larger reductions in large samples, and if the missing terms
can be identified, adding them is better still. The penalty is not
designed to correct the optimism arising from model estimation, the
excess of extreme predictions out of sample that dominates
miscalibration in small samples
\citep{copas1983,vanhouwelingen1990,steyerberg2004}. Shrinkage addresses
optimism, but in our designs, where the samples were large relative to
the number of parameters, uniform shrinkage and ridge regression with
cross-validated penalties stayed close to ML.

\paragraph{The trade-off.}

The default cross-validation rule does not bound the loss of
log-likelihood because the purpose of the penalty is to trade likelihood
for calibration: a bound measured in standard errors of the log-loss
difference becomes strict as \(n\) grows and favours ML by construction.
Within the linear model, calibration along one covariate can be bought
only by moving the coefficients, and therefore the predictions
everywhere else. The aggregate decides how this cost is shared: the mean
lowers the total, whichever component it falls on, the maximum
prioritises the largest covariate-specific gain and may lead to a more
balanced distribution of gains, and in our designs it raised the average
miscalibration, consistent with the finding that fairness penalties in
the training of clinical risk models worsened performance and
within-group calibration \citep{pfohl2021}, and the weighted mean is in
between, although in our designs its effect was not always intermediate.

\paragraph{Open problems.}
\begin{enumerate}[label=(\roman*),leftmargin=*]
\item \emph{Theory.} Uniqueness for weights of order $n$, the regime of a fixed relative weight under correct
specification; the theory under misspecification without ridge; the limit law for the log-mean-exp aggregate and for
family weights estimated from the data; spline families with a growing number of knots; and, for isotonic families,
everything beyond consistency for a fixed weight.
\item \emph{Mechanism.} When the penalty reduces the shared and when the covariate-dependent part, and when it
increases the latter, has no general characterisation. In a pilot, a penalty on the covariate-dependent part alone,
$S_j$ minus the gain of the global family, reduced that part only where the linear model could represent the
departure and increased the global part markedly.
\item \emph{Choice of the weight.} The cross-validation rule is a heuristic: tuning parameters chosen on the
development sample are unstable for small $n$ \citep{pavlou2024}, the cross-fitted gain still contains the
estimation effects of the recalibration models \citep{chernozhukov2018}, and at large sample sizes the cross-fitted recalibration gain may decrease throughout the candidate grid, so that
the selected weight depends on its upper boundary. The grid and the optional bound on the log-loss express the
trade-off accepted by the user.
\item \emph{Empirical scope.} Further data sets, comparisons with post-processing multicalibration
\citep{pfisterer2021,tax2025} and with kernel calibration penalties \citep{marx2023}, and comparisons of the
diagnostic use of the gains with direct tests for missing terms \citep{lecessie1991} would show how often the
favourable and the unfavourable designs of Section\nobreakspace{}\ref{sec:comparators} occur in practice.
\end{enumerate}

\paragraph{Conclusions.}

CEP reaches the true model by an estimating principle other than maximum
likelihood. Under correct specification the two estimators share the
same limit (Theorems\nobreakspace{}\ref{thm:consistency}
and\nobreakspace{}\ref{thm:rate}), and with the mean aggregate CEP is
asymptotically no more efficient
(Theorem\nobreakspace{}\ref{thm:normal}). In finite samples, with
\(\kappa=1\), its variance exceeded that of ML by \(8\)\% at
\(n=1{,}000\) and by \(1\)\% at \(n=16{,}000\)
(Section\nobreakspace{}\ref{sec:consistency}; more at \(n=500\),
Table\nobreakspace{}\ref{tab:lambda}), sandwich confidence intervals had
coverage close to nominal (Table\nobreakspace{}\ref{tab:coverage}), and
its test calibration and log-loss changed very little, whereas post-hoc
recalibration and interaction selection by AIC, whose additional
coefficients are estimated from the same sample, worsened calibration,
consistently with the overfitting of model updating in small samples
\citep{steyerberg2004,vergouwe2017}. Applying CEP therefore costs little
if the model turns out to be correct. Under misspecification the
estimator converges to a pseudo-true parameter that trades likelihood
for calibration, with the population aggregate of the recalibration
gains non-increasing in the weight
(Theorem\nobreakspace{}\ref{thm:misspec}); in the simulations, with the
mean aggregate, this reduced the global miscalibration in 5 of the 7
misspecified designs, but not with a wrong link or with curvature
confined to one subgroup, and the covariate-dependent part could
increase. The reported odds ratios refer to the pseudo-true parameter,
which in general differs from the Kullback--Leibler projection estimated
by maximum likelihood. With the default families, a linear predictor
exactly calibrated with respect to every family, if one exists, is that
projection itself; when the projection is miscalibrated, no linear
predictor is.

The family-specific gains also serve as a diagnostic. A gain well above
its reference level under correct specification
(Section\nobreakspace{}\ref{sec:nulllevel}) indicates a departure from
the linear model, and in seven of our eight designs the covariate with
the largest gain at ML was usually involved in it; but a departure along
one covariate also raises the gains of the others, and when the omitted
structure involves several interacting covariates the indication can
fail (Appendix\nobreakspace{}\ref{app:pointer}). It should therefore be
read as a signal and not as an attribution; it does not identify the
missing terms and is not a variable selection procedure.

\section*{Use of generative AI}

The research originated from the author's idea. The author formulated
the research questions, specified the requirements for the estimator,
and directed the work throughout. A draft of the manuscript was
developed with the assistance of three AI agents based on Claude Opus
5.5 (Anthropic), each assigned a distinct role. The first developed the
proofs, implemented the estimator and the R package, conducted the
simulations, and drafted the manuscript. The second critically examined
the proofs, numerical results, and tables through repeated adversarial
reviews. The third assessed the work in relation to the existing
literature. A fourth agent, based on Claude Fable 5.2 (Anthropic), acted
as reviewer: it verified the proofs and prepared a revision of the
manuscript, including additional proofs and one simulation experiment,
which was then examined by the second agent. Intermediate versions were
reviewed in three separate conversations with Microsoft Copilot, acting
as additional critical reviewers. The author independently reviewed the
mathematical proofs and verified the numerical results, evaluated the
suggestions produced by the AI systems, and takes full responsibility
for the scientific content of the paper. No AI system is listed as an
author.

\appendix

\section{Proofs}\label{app:proofs}

Throughout, \(C\) denotes a constant that may change from line to line,
and \(\Vert\cdot\Vert\) the Euclidean or operator norm.
Under\nobreakspace{}\ref{ass:x}--\ref{ass:B} the linear predictors
\(x^\top\beta\), \(\beta\in B\), are bounded, so \(w=\sigma(1-\sigma)\)
is bounded away from zero, and the features and their derivatives up to
the order assumed are bounded on the relevant sets.

\begin{lemmaA}[Inner problem without ridge]
Let $\varepsilon=0$ and assume\nobreakspace{}\ref{ass:spec}, \ref{ass:x}, \ref{ass:fam} and\nobreakspace{}\ref{ass:rank}. There
are a compact neighbourhood $N_0$ of $\beta^\star$, a radius $R>0$ and a constant $c>0$ such that, with probability
tending to one, for every family $j$ and every $\beta\in N_0$: (a) $\theta\mapsto h_j(\beta,\theta)$ has a unique
maximiser $\hat\theta_j(\beta)$, and $\Vert\hat\theta_j(\beta)\Vert<R$; (b) $-n^{-1}\nabla_\theta^2h_j(\beta,\theta)\succeq cI$
for $\Vert\theta\Vert\le2R$. The same holds for the population objective
$\theta\mapsto\E\,\ell_1\{Y,g_\theta(X^\top\beta,X_j)\}$. Moreover $S_j(\beta^\star)/n\to0$ in probability.
\end{lemmaA}

\paragraph{Proof of Lemma A.}

Fix \(j\), write \(\gamma\) for the constants
of\nobreakspace{}\ref{ass:fam}, with limit \(\gamma_0\),
\(r=x^\top\beta+\varphi^\top\theta\) for the recalibrated predictor and
\(D(\beta,\theta;\gamma)=\E\,\ell_1(Y,r)-\E\,\ell_1(Y,X^\top\beta)\), a
concave function of \(\theta\) with \(D(\beta,0;\gamma)=0\) and Hessian
\(-\E[\sigma'(r)\varphi\varphi^\top]\); \(D\) and
\(\E[\varphi\varphi^\top]\) are continuous in \((\beta,\theta,\gamma)\),
because the features are continuous and bounded on bounded sets. Fix any
\(R>0\). By\nobreakspace{}\ref{ass:rank} and continuity there is a
compact neighbourhood \(N_0\times\Gamma\) of \((\beta^\star,\gamma_0)\)
on which \(\E[\varphi\varphi^\top]\succeq c_0I\) with \(c_0>0\); for
\(\Vert\theta\Vert\le2R\) and \(x\) in the support the predictor \(r\)
is bounded, so \(\sigma'(r)\ge w_R>0\) and
\(-\nabla_\theta^2D\succeq w_Rc_0I\). At \((\beta^\star,\gamma_0)\),
Gibbs' inequality gives \(D(\beta^\star,\theta;\gamma_0)\le0\) with
equality only if \(\varphi^\top\theta=0\) almost surely, that is,
by\nobreakspace{}\ref{ass:rank}, only if \(\theta=0\); hence
\(d=-\max_{\Vert\theta\Vert=R}D(\beta^\star,\theta;\gamma_0)>0\), and
after shrinking \(N_0\times\Gamma\), \(D\le-d/2\) on the sphere
\(\Vert\theta\Vert=R\) for every \((\beta,\gamma)\in N_0\times\Gamma\).
The classes \(\{\ell_1(y,r)\}\) and
\(\{\sigma'(r)\varphi\varphi^\top\}\) indexed by
\(N_0\times\Gamma\times\{\Vert\theta\Vert\le2R\}\) are bounded and
continuous in the index, hence Glivenko--Cantelli
\citep[Example\nobreakspace{}19.8]{vdv1998}. So with probability tending
to one, for every \((\beta,\gamma)\in N_0\times\Gamma\),
\(n^{-1}\{h_j(\beta,\theta)-h_j(\beta,0)\}\le-d/4\) on the sphere and
(b) holds with \(c=w_Rc_0/2\). If \(\Vert\theta\Vert>R\) and
\(u=R\theta/\Vert\theta\Vert\), concavity gives
\(h_j(\beta,\theta)-h_j(\beta,0)\le(\Vert\theta\Vert/R)\{h_j(\beta,u)-h_j(\beta,0)\}<0\):
the supremum over \(\theta\) is attained in the open ball of radius
\(R\), where \(h_j(\beta,\cdot)\) is strictly concave, so the maximiser
is unique. Since \(\hat\gamma\in\Gamma\) with probability tending to
one, this is (a); the population statement is the same argument without
the sampling step. Finally
\(0\le S_j(\beta^\star)/n=\sup_{\Vert\theta\Vert\le R}n^{-1}\{h_j(\beta^\star,\theta)-h_j(\beta^\star,0)\}\le \sup|n^{-1}\{h_j-h_j(\cdot,0)\}-D|+\sup_{\gamma\in\Gamma,\Vert\theta\Vert\le R}D(\beta^\star,\theta;\gamma)\);
the first term tends to zero, and the second is zero because
\(D(\beta^\star,\theta;\gamma)\le0\) for every \(\gamma\) by Gibbs'
inequality. \qed

On \(N_0\) the inner problem thus has, with probability tending to one,
the two properties for which the ridge is used in
Proposition\nobreakspace{}\ref{prop:ridge} and in the proofs below: a
unique maximiser in a fixed compact set, and strong concavity, with
modulus \(cn\), on that set. Consequently, for \(\beta\in N_0\) and
\(\varepsilon=0\): \(S_j\) is continuous, and \(C^2\) when the features
are \(C^2\), by the implicit function theorem applied to the inner
score; the envelope formulas\nobreakspace{}\eqref{eq:grad} hold;
\(\sup_{N_0}|S_j/n-P_j|\to0\) in probability; and the proofs of
Lemma\nobreakspace{}\ref{lem:quad} and of
Theorems\nobreakspace{}\ref{thm:normal}
and\nobreakspace{}\ref{thm:asyunique} apply with \(c\) in place of
\(\varepsilon\), with \(A_j=\Phi_j^\top W\Phi_j\succeq cnI\) and
\(V_j=\E[w\varphi_j\varphi_j^\top]\succ0\).

\paragraph{Proof of the claim in Remark\nobreakspace{}\ref{rem:iso}.}

Write \(\ell(y,q)=y\log q+(1-y)\log(1-q)\),
\(\eta_i=x_i^\top\beta^\star\), let \(c_i\) be the class of \(x_{ij}\),
with \(C\) classes, and let \(q=\sigma\circ g\) be a monotone
recalibration on the probability scale. For \(\delta\in(0,1)\) let
\(\tilde q=(1-\delta)q+\delta/2\in[\delta/2,1-\delta/2]\); since
\(\tilde q\ge(1-\delta)q\) and \(1-\tilde q\ge(1-\delta)(1-q)\),
\(\ell(y,q)\le\ell(y,\tilde q)-\log(1-\delta)\). Rounding \(\tilde q\)
down to a grid of \(m+1\) equally spaced values \(v_0<\dots<v_m\) in
\([\delta/2,1-\delta/2]\) gives \(q^m\), still monotone, with
\(\ell(y,\tilde q)\le\ell(y,q^m)+2/(\delta m)\), because the derivative
of \(\ell(y,\cdot)\) is at most \(2/\delta\) in absolute value on that
interval. Within each class the sets \(\{\eta:q^m\ge v_k\}\) are
half-lines, so \(n^{-1}\sum_i\ell\{y_i,q^m(\eta_i,c_i)\}\) is a
combination of the empirical frequencies of the events
\(\{\eta\in H,\ Y=y,\ c\}\), \(H\) a half-line: \(2C(m+1)\) differences
of two frequencies, with coefficients \(\ell(y,v_k)\) bounded by
\(\log(2/\delta)\). By the Glivenko--Cantelli theorem
\citep[Theorem\nobreakspace{}19.1]{vdv1998}, applied within each event
\(\{Y=y,\ c\}\), the largest error \(\Delta_n\) of these frequencies
over all half-lines tends to zero almost surely, and it does not depend
on \(g\). Hence the average differs by at most
\(4C(m+1)\log(2/\delta)\Delta_n\) from
\(\E\,\ell\{Y,q^m(X^\top\beta^\star,X_j)\}\), which by Gibbs' inequality
is at most \(L(\beta^\star)\). Therefore
\(\ellrec_j(\beta^\star)/n\le L(\beta^\star)+4C(m+1)\log(2/\delta)\Delta_n+2/(\delta m)-\log(1-\delta)\)
and, since \(\ell_n(\beta^\star)/n\to L(\beta^\star)\) almost surely,
\(\limsup_nS_j(\beta^\star)/n\le2/(\delta m)-\log(1-\delta)\); let
\(m\to\infty\) and then \(\delta\to0\). \qed

\paragraph{Proof of Proposition\nobreakspace{}\ref{prop:scale}.}

With \(\varepsilon=0\) the recalibrated predictor
\(r=\eta+\sum_c\theta_c\varphi_c(\eta,x_j)\) ranges, as \(\theta\)
varies, over the linear space
\(\mathcal L(\eta)=\mathrm{span}\{\eta^k,x_j\eta^k:k=0,\dots,m\}\)
evaluated at the observations (the identity term \(\eta\) belongs to the
span). Since
\(\eta(\beta_0',c\bt)=\beta_0'+c(\eta(\beta_0,\bt)-\beta_0)\) is an
affine function of \(\eta(\beta_0,\bt)\) with non-zero slope, and the
span of polynomials of degree \(m\) is invariant under such maps,
\(\mathcal L\{\eta(\beta_0',c\bt)\}=\mathcal L\{\eta(\beta_0,\bt)\}\),
and the supremum of the same function over the same set is the same.
Hence \(\ellrec_j\) is constant along the rays
\(\{(\beta_0',c\bt):c\ne0\}\), a function of the direction
\(\bt/\Vert\bt\Vert\) only (and of its sign, which is absorbed by
\(c<0\)), and therefore positively homogeneous of degree \(0\) in
\(\bt\); its second derivatives are homogeneous of degree \(-2\). At
\(\bt=0\), \(\eta\) is constant and \(\mathcal L\) reduces to
\(\mathrm{span}\{1,x_j\}\), so \(\ellrec_j(\beta_0,0)\) is the
log-likelihood of the logistic fit on \((1,x_j)\), whereas along a
direction \(u\) the value is the log-likelihood of the recalibration fit
on \(\mathcal L(x^\top u)\), which in general depends on \(u\) and
exceeds it. A function that is constant on rays and not constant on the
sphere has no limit at the origin. \qed

\paragraph{Proof of Lemma\nobreakspace{}\ref{lem:uniform}.}

Let \(\beta\) maximise \(M_n\) for some \(\lambda>0\). From
\(\ell_n(\beta)-\lambda\A(\beta)\ge\ell_n(\hat\beta)-\lambda\A(\hat\beta)\)
and \(\ell_n(\beta)\le\ell_n(\hat\beta)\) we get
\(\lambda\A(\beta)\le\lambda\A(\hat\beta)\), hence
\(\A(\beta)\le\A(\hat\beta)\). Next, because the family contains \(1\)
and \(t\), the recalibrated predictor \(r=\eta+a+bt\) with \(b=-s_0\)
equals the constant \(a+m_0\); choosing \(a\) so that \(a+m_0\) is the
intercept-only estimate gives
\(\ellrec_j(\beta)\ge\ell_{\rm null}-\frac{\varepsilon n}2\{(\hat\alpha-m_0)^2+s_0^2\}\),
where \(\hat\alpha\) is the logit of \(\bar y\). Hence
\(S_j(\beta)\ge\ell_{\rm null}-\ell_n(\beta)-C\varepsilon n\) with
\(C=\{(\hat\alpha-m_0)^2+s_0^2\}/2\), and since every aggregate is not
smaller than \(\min_jS_j\) (Section\nobreakspace{}\ref{sec:setup}) and
the bound holds for every \(j\),
\(\A(\beta)\ge\ell_{\rm null}-\ell_n(\beta)-C\varepsilon n\). Combining,
\(\ell_n(\beta)\ge\ell_{\rm null}-\A(\hat\beta)-C\varepsilon n\). The
set \(V\) is closed, because \(\A\) is continuous
(Proposition\nobreakspace{}\ref{prop:ridge}), and contained in a
superlevel set of \(\ell_n\), which is compact under overlap. \qed

\paragraph{Proof of Proposition\nobreakspace{}\ref{prop:lamstar}.}

Let \(\beta=(\beta_0,0)\). If \(\A\{S(\beta)\}<\A(\hat\beta)\) and
\(\lambda<\{\ell_n(\hat\beta)-\ell_n(\beta)\}/\{\A(\hat\beta)-\A(S(\beta))\}\),
then
\(M_n(\beta)=\ell_n(\beta)-\lambda\A\{S(\beta)\}<\ell_n(\hat\beta)-\lambda\A(\hat\beta)=M_n(\hat\beta)\);
if \(\A\{S(\beta)\}\ge\A(\hat\beta)\), the same inequality holds for
every \(\lambda\ge0\) because
\(\ell_n(\beta)\le\ell_{\rm null}<\ell_n(\hat\beta)\). So no point of
\(\{\bt=0\}\) is a maximiser for \(\lambda<\lambda^\star\). Since
\(\ell_n(\beta_0,0)\le\ell_{\rm null}\) and \(\A\ge0\), each ratio is at
least
\(\{\ell_n(\hat\beta)-\ell_{\rm null}\}/\A(\hat\beta)=\lambda_{\rm ref}\).
For the lower bound, at \(\bt=0\) the features are constant multiples of
\(1\) and \(\tilde x_j\), and the coefficients of \(t^0\) and
\(\tilde x_jt^0\) alone can produce the recalibrated predictor
\(\hat a_j+\hat c_j\tilde x_j\) of the logistic fit on \((1,x_j)\), at a
ridge cost \(\frac{\varepsilon n}2\{(\hat a_j-\beta_0)^2+\hat c_j^2\}\);
hence
\(S_j(\beta_0,0)\ge\ell_{\rm null}+D_j-\ell_n(\beta_0,0)-C\varepsilon n\ge D_j-C\varepsilon n\)
for \(\beta_0\) in a bounded set. \qed

\paragraph{Proof of Lemma\nobreakspace{}\ref{lem:quad}.}

Fix \(j\) and drop it from the notation. The inner objective
\(h(\theta)=\sum_i\ell_1(y_i,\eta_i+\varphi_i^\top\theta)-\frac{\varepsilon n}2\Vert\theta\Vert^2\)
has gradient \(m-A\theta+R_1(\theta)\) and Hessian
\(-\{\Phi^\top\tilde W(\theta)\Phi+\varepsilon nI\}\), with
\(A=\Phi^\top W\Phi+\varepsilon nI\) and
\(\Vert R_1(\theta)\Vert\le Cn\Vert\theta\Vert^2\), because
\(|\sigma''|\le1/(6\sqrt3)\) and the features are bounded. Strong
concavity gives
\(\Vert\hat\theta\Vert\le\Vert m\Vert/(\varepsilon n)=O_p(n^{-1/2})\)
(for \(\varepsilon=0\), Lemma\nobreakspace{}A gives the same bound with
\(c\) in place of \(\varepsilon\), and \(\Vert A^{-1}\Vert\le1/(cn)\)).
The first-order condition \(m-A\hat\theta+R_1(\hat\theta)=0\) gives
\(\hat\theta=A^{-1}m+A^{-1}R_1(\hat\theta)\), and
\(\Vert A^{-1}R_1(\hat\theta)\Vert\le C\Vert\hat\theta\Vert^2=O_p(n^{-1})\).
A third-order expansion of \(h\) at \(0\),
\(h(\theta)-h(0)=m^\top\theta-\frac12\theta^\top A\theta+R_2(\theta)\)
with \(|R_2(\theta)|\le Cn\Vert\theta\Vert^3\), evaluated at
\(\hat\theta\), gives
\(S=m^\top\hat\theta-\frac12\hat\theta^\top A\hat\theta+O_p(n^{-1/2})=\frac12m^\top A^{-1}m+O_p(n^{-1/2})\),
because the quadratic \(m^\top\theta-\frac12\theta^\top A\theta\) is
maximised at \(A^{-1}m\) and its value changes by
\(O(\Vert A\Vert\,\Vert\hat\theta-A^{-1}m\Vert^2)=O_p(n^{-1})\). The
constants do not depend on \(\beta\in N_n\), which gives uniformity.
Under correct specification,
\(m(\beta^\star)=\sum_i\varphi_i(y_i-p_i^\star)\) is a sum of mean-zero
bounded vectors, hence \(O_p(n^{1/2})\), and for
\(\Vert\beta-\beta^\star\Vert\le Cn^{-1/2}\) the difference
\(m(\beta)-m(\beta^\star)\) is bounded by
\(\sum_i\Vert\varphi_i(\beta)-\varphi_i(\beta^\star)\Vert\,|y_i-p_i|+\sum_i\Vert\varphi_i\Vert\,|p_i(\beta)-p_i^\star|=O(n\Vert\beta-\beta^\star\Vert)=O(n^{1/2})\),
uniformly; the first sum is in fact \(O_p(1)\) by the same mean-zero
argument applied to the derivative of the features. Since
\(\hat\beta-\beta^\star=O_p(n^{-1/2})\), \(S_j(\hat\beta)=O_p(1)\) for
every \(j\), and so is any of the aggregates. \qed

\paragraph{Proof of Theorem\nobreakspace{}\ref{thm:rate}.}

\begin{enumerate}
\def\labelenumi{(\roman{enumi})}
\tightlist
\item
  By Lemma\nobreakspace{}\ref{lem:loc} and
  Lemma\nobreakspace{}\ref{lem:quad},
  \(\ell_n(\hat\beta)-\ell_n(\hat\beta_{\lambda_n})\le\lambda_n\A(\hat\beta)=\lambda_nO_p(1)=o_p(n)\).
  With probability tending to one \(U_{\lambda_n}\) is contained in a
  fixed compact set, on which \(n^{-1}\ell_n\to L\) uniformly; since
  \(\beta^\star\) is the unique and well-separated maximiser of \(L\),
  \(n^{-1}\{\ell_n(\hat\beta)-\ell_n(\beta)\}\le o_p(1)\) forces
  \(\beta\to\beta^\star\). For the rate,
  \(-n^{-1}\nabla^2\ell_n\to I(\beta)\) uniformly near \(\beta^\star\),
  and \(I(\beta^\star)\succ0\), so with probability tending to one
  \(\ell_n(\hat\beta)-\ell_n(\beta)\ge c\,n\Vert\beta-\hat\beta\Vert^2\)
  on a fixed neighbourhood of \(\hat\beta\) (and, by concavity, a linear
  lower bound outside it). Hence
  \(c\,n\Vert\hat\beta_{\lambda_n}-\hat\beta\Vert^2\le\lambda_nO_p(1)\).
  No property of \(Z\) was used.
\item
  Write \(\lambda=\kappa\lambda_{\rm ref}\). By
  Lemma\nobreakspace{}\ref{lem:loc},
  \(\ell_n(\hat\beta_\lambda)\ge(1-\kappa)\ell_n(\hat\beta)+\kappa\ell_{\rm null}\);
  and the optimality of \(\hat\beta_\lambda\) together with
  \(\ell_n(\hat\beta_\lambda)\le\ell_n(\hat\beta)\) gives
  \(\A\{S(\hat\beta_\lambda)\}\le\A(\hat\beta)=O_p(1)\). Every aggregate
  satisfies \(\A(S)\ge c\max_jS_j-d\) for constants \(c>0\) and
  \(d\ge0\): \(c=1/N\) and \(d=0\) for the mean and, by Jensen's
  inequality, for the log-mean-exp with any temperature;
  \(c=\min_j\omega_j/\sum_j\omega_j\) and \(d=0\) for the weighted mean.
  Hence \(\max_jS_j(\hat\beta_\lambda)/n=O_p(n^{-1})\). The likelihood
  inequality places \(\hat\beta_\lambda\), with probability tending to
  one, in a fixed compact set \(K\): a superlevel set of the concave
  \(\ell_n\) is contained in one of \(L\), slightly enlarged, by the
  uniform convergence of \(\ell_n/n\) to \(L\) on compact sets. Only a
  lower bound on the gain is now needed, and it does not require the
  ridge. For a fixed \(\theta\),
  \(S_j(\beta)\ge h_j(\beta,\theta)-\ell_n(\beta)\), and by the uniform
  law of large numbers on \(K\) and on a neighbourhood of the limits of
  the constants, \(n^{-1}\{h_j(\beta,\theta)-\ell_n(\beta)\}\)
  converges, uniformly in \(\beta\in K\), to
  \(f_{j\theta}(\beta)=\E\,\ell_1\{Y,g_\theta(X^\top\beta,X_j)\}-\frac\varepsilon2\Vert\theta\Vert^2-L(\beta)\),
  which is continuous in \((\beta,\theta)\). Hence
  \(f_{j\theta}(\hat\beta_\lambda)\le o_p(1)\) for every \(\theta\), and
  every limit point \(\bar\beta\) satisfies
  \(f_{j\theta}(\bar\beta)\le0\) for all \(\theta\), that is
  \(P_j(\bar\beta)=\sup_\theta f_{j\theta}(\bar\beta)=0\), for every
  \(j\); dividing the likelihood inequality by \(n\),
  \(L(\bar\beta)\ge(1-\kappa)L(\beta^\star)+\kappa L_{\rm null}\). Thus
  \(\bar\beta\in Z_\kappa\).
\item
  Let \(\bar P=N^{-1}\sum_jP_j\), which has the same zero set \(Z\) as
  every aggregate because \(P_j\ge0\). At \(\beta^\star\), \(\bar P=0\)
  is the minimum, so \(\nabla\bar P(\beta^\star)=0\), and
  \(H=\nabla^2\bar P(\beta^\star)\succ0\) makes \(\beta^\star\) a strict
  local minimiser of \(\bar P\): there is \(r>0\) with
  \(Z\cap\{\Vert\beta-\beta^\star\Vert<r\}=\{\beta^\star\}\). Since
  \(L\) is strictly concave with maximiser \(\beta^\star\), the
  superlevel sets
  \(\{L\ge(1-\kappa)L(\beta^\star)+\kappa L_{\rm null}\}\) decrease to
  \(\{\beta^\star\}\) as \(\kappa\downarrow0\), and are inside the ball
  of radius \(r\) for \(\kappa<\kappa_0\). \qed
\end{enumerate}

\paragraph{Proof of Proposition\nobreakspace{}\ref{prop:H}.}

By the population version of Lemma\nobreakspace{}\ref{lem:quad} (with
expectations in place of sums),
\(P_j(\beta)=\frac12m_j(\beta)^\top V_j(\beta)^{-1}m_j(\beta)+O(\Vert m_j(\beta)\Vert^3)\),
with \(m_j(\beta)=\E[\varphi_j(\beta)\{Y-\sigma(X^\top\beta)\}]\) and
\(V_j(\beta)=\E[w\varphi_j\varphi_j^\top]+\varepsilon I\).
Under\nobreakspace{}\ref{ass:spec}, \(m_j(\beta^\star)=0\), and
\(\nabla m_j(\beta^\star)=-\E[w\varphi_jX^\top]+\E[\partial_\beta\varphi_j\{Y-\sigma(X^\top\beta^\star)\}]=-G_j\),
because the second term has conditional mean zero given \(X\). Hence
\(m_j(\beta)=-G_j(\beta-\beta^\star)+O(\Vert\beta-\beta^\star\Vert^2)\)
and \(\nabla^2P_j(\beta^\star)=G_j^\top V_j^{-1}G_j\), so
\(H=N^{-1}\sum_jG_j^\top V_j^{-1}G_j\). Each term is positive
semidefinite with kernel \(\ker G_j\), since \(V_j\succ0\); the sum is
positive definite if and only if \(\bigcap_j\ker G_j=\{0\}\), that is,
if and only if the stacked matrix has rank \(p+1\). The sample version
replaces expectations by averages at \(\hat\beta\). \qed

\paragraph{Proof of Theorem\nobreakspace{}\ref{thm:normal}.}

We first derive the gradient of \(S_j\). By the envelope
theorem\nobreakspace{}\eqref{eq:grad},
\(\nabla S_j=\sum_ix_i\{s_i(y_i-\tilde p_i)-(y_i-p_i)\}\), with
\(s_i=1+\varphi_i'^\top\hat\theta_j\) and
\(\tilde p_i=\sigma(\eta_i+\varphi_i^\top\hat\theta_j)=p_i+w_i\varphi_i^\top\hat\theta_j+O(\Vert\hat\theta_j\Vert^2)\),
where \(\varphi'\) is the derivative of the features in \(\eta\). Hence
\begin{equation*}
\nabla S_j=-X^\top W\Phi_j\hat\theta_j+\Big\{\sum_ix_i(y_i-p_i)\varphi_i'^\top\Big\}\hat\theta_j+O_p(n\Vert\hat\theta_j\Vert^2).
\end{equation*} Let \(\delta_n=\Vert\beta-\beta^\star\Vert\). On a
neighbourhood of \(\beta^\star\), the proof of
Lemma\nobreakspace{}\ref{lem:quad} gives
\(\Vert m_j(\beta)\Vert=O_p(n^{1/2}+n\delta_n)\), hence
\(\hat\theta_j=A_j^{-1}m_j+O_p\{(n^{-1/2}+\delta_n)^2\}\) and
\(\Vert\hat\theta_j\Vert=O_p(n^{-1/2}+\delta_n)\), with
\(A_j=\Phi_j^\top W\Phi_j+\varepsilon nI\). The middle term is
\(O_p(n^{1/2}+n\delta_n)\,O_p(n^{-1/2}+\delta_n)\) and the remainder
\(O_p\{n(n^{-1/2}+\delta_n)^2\}\), both \(O_p(1)+o_p(n\delta_n)\) when
\(\delta_n\to0\). Therefore, uniformly on \(\delta_n\to0\),
\begin{equation}\label{eq:gradS}
\nabla S_j(\beta)=-\hat G_j^\top\hat V_j^{-1}\Phi_j^\top\{y-p(\beta)\}+O_p(1)+o_p(n\delta_n),\qquad \hat G_j=n^{-1}\Phi_j^\top WX,\ \hat V_j=n^{-1}A_j .
\end{equation}

\emph{Case (a).} By Theorem\nobreakspace{}\ref{thm:asyunique} (or
Theorem\nobreakspace{}\ref{thm:rate}(i))
\(\hat\beta_\lambda\to\beta^\star\). The first-order condition
\(\nabla\ell_n-\lambda N^{-1}\sum_j\nabla S_j=0\)
and\nobreakspace{}\eqref{eq:gradS} give
\(\sum_i\hat z(x_i)\{y_i-p_i(\hat\beta_\lambda)\}=O_p(1)+o_p(n\hat\delta_n)\),
with
\(\hat z(x)=x+\lambda N^{-1}\sum_j\hat G_j^\top\hat V_j^{-1}\varphi_j(x;\hat\beta_\lambda)\).
Three replacements are negligible. (1) \(\hat G_j\to G_j\) and
\(\hat V_j\to V_j\) in probability, and
\(\sum_i\varphi_j(x_i)(y_i-p_i)=O_p(n^{1/2}+n\hat\delta_n)\), so
replacing \(\hat G_j,\hat V_j\) by \(G_j,V_j\) costs
\(o_p(n^{1/2}+n\hat\delta_n)\). (2) Replacing
\(\varphi_j(\cdot;\hat\beta_\lambda)\) by
\(\varphi_j(\cdot;\beta^\star)\): the class
\(\{\varphi_j(\cdot;\beta)(y-\sigma(x^\top\beta)):\beta\in B\}\) is
Donsker (it is Lipschitz in \(\beta\)), and the difference has mean
\(O(\hat\delta_n^2)\) plus a term linear in \(\beta-\beta^\star\) that
is absorbed below; by stochastic equicontinuity the centred difference
is \(o_p(n^{1/2})\) \citep[Lemma\nobreakspace{}19.24]{vdv1998}. (3) The
estimated standardisation constants and knots enter \(\varphi_j\)
smoothly, and the derivative of
\(\E[\varphi_j(X;\gamma)\{Y-\sigma(X^\top\beta^\star)\}]\) in \(\gamma\)
is zero under\nobreakspace{}\ref{ass:spec} (Neyman orthogonality;
\citealp[Section\nobreakspace{}6]{newey1994};
\citealp{chernozhukov2018}); with \(\hat\gamma-\gamma=O_p(n^{-1/2})\)
the effect is \(o_p(n^{1/2})\). Expanding
\(p_i(\hat\beta_\lambda)=p_i^\star+w_ix_i^\top(\hat\beta_\lambda-\beta^\star)+O(\hat\delta_n^2)\),
\begin{equation*}
\sum_iz(x_i)(y_i-p_i^\star)-\Big\{\sum_iw_iz(x_i)x_i^\top\Big\}(\hat\beta_\lambda-\beta^\star)=o_p(n^{1/2})+o_p(n\hat\delta_n).
\end{equation*} Since \(n^{-1}\sum_iw_iz_ix_i^\top\to B\) and
\(B=\E[wzX^\top]\) is non-singular (\(B=I(\beta^\star)+\lambda H\) for
\(z=z_\lambda\), and \(I(\beta^\star)\succ0\), \(H\succeq0\)), this
gives first \(\hat\delta_n=O_p(n^{-1/2})\) and then
\(\sqrt n(\hat\beta_\lambda-\beta^\star)=B^{-1}n^{-1/2}\sum_iz(x_i)(y_i-p_i^\star)+o_p(1)\).
The summands are i.i.d.~with mean zero and variance
\(\E[wzz^\top]=\Omega\), because \(\mathrm{Var}(Y\mid X)=w\); the
central limit theorem gives the result.

\emph{Case (b).} Divide the first-order condition by \(1+\lambda_n\).
Since \(\hat z=x+\lambda_n\hat\zeta\) with
\(\hat\zeta=N^{-1}\sum_j\hat G_j^\top\hat V_j^{-1}\varphi_j\), the
normalised instrument is
\(\hat z/(1+\lambda_n)=\hat\zeta+(x-\hat\zeta)/(1+\lambda_n)\). The
remainders of\nobreakspace{}\eqref{eq:gradS} are multiplied by
\((\lambda_n/N)/(1+\lambda_n)\le1\). The term
\((1+\lambda_n)^{-1}\sum_i(x_i-\hat\zeta_i)(y_i-p_i(\hat\beta_{\lambda_n}))\)
is \(o_p(1)\,O_p(n^{1/2}+n\hat\delta_n)\), because
\(\lambda_n\to\infty\) in probability. Explicitly, write the normalised
first-order condition as
\(\sum_i\hat\zeta(x_i)\{y_i-p_i(\hat\beta_{\lambda_n})\}+R_n=0\) with
\begin{equation*}
\Vert R_n\Vert\le\frac{1}{1+\lambda_n}\Big\Vert\sum_i(x_i-\hat\zeta_i)\{y_i-p_i(\hat\beta_{\lambda_n})\}\Big\Vert
+\frac{\lambda_n/N}{1+\lambda_n}\sum_j\Vert r_j(\hat\beta_{\lambda_n})\Vert ,
\end{equation*} where \(r_j\) is the remainder
of\nobreakspace{}\eqref{eq:gradS}. The bound on \(r_j\) comes from
Lemma\nobreakspace{}\ref{lem:quad} and the expansion of
\(\hat\theta_j\), which involve \(\beta\) but not \(\lambda\); hence,
for every \(\epsilon>0\) there are \(\delta_0>0\) and \(C\) such that,
with probability at least \(1-\epsilon\) for large \(n\),
\(\sup_{\Vert\beta-\beta^\star\Vert\le\delta}\Vert r_j(\beta)\Vert\le C+\epsilon n\delta\)
for all \(\delta\le\delta_0\), and this bound holds simultaneously for
all \(\lambda\ge0\). Since the factor \((\lambda_n/N)/(1+\lambda_n)\) is
at most one, and the first term is \(o_p(n^{1/2}+n\hat\delta_n)\)
because \((1+\lambda_n)^{-1}\to0\) in probability,
\(R_n=o_p(n^{1/2}+n\hat\delta_n)\) on the event
\(\{\hat\delta_n\le\delta_0\}\), whose probability tends to one by the
assumed consistency. The replacements (1)--(3) of case (a) concern
\(\hat\zeta\) only, which does not depend on \(\lambda_n\). The rest of
the argument is that of case (a) with \(z=z_\infty\) and
\(B=N^{-1}\sum_jG_j^\top V_j^{-1}G_j=H\), non-singular by assumption;
consistency of \(\hat\beta_{\lambda_n}\) is assumed. Nothing in the
argument requires \(\lambda_n\) to be deterministic, because all
remainders are bounded uniformly in \(\lambda\ge0\) on the event
\(\{\hat\delta_n\le\delta\}\). For
\(\lambda=\kappa\hat\lambda_{\rm ref}\),
\(\hat\lambda_{\rm ref}=\{\ell_n(\hat\beta)-\ell_{\rm null}\}/\A(\hat\beta)\)
has a numerator of order \(n\) and a denominator that is \(O_p(1)\)
(Lemma\nobreakspace{}\ref{lem:quad}) and bounded away from zero in
probability (its limit law is a continuous quadratic form), so
\(\lambda_n\to\infty\) in probability and \(\lambda_n=O_p(n)\).

\emph{Efficiency.} Let \(I=I(\beta^\star)=\E[wXX^\top]\) and
\(u=z-BI^{-1}X\). Using \(\E[wzX^\top]=B\), \begin{equation*}
\E[wuu^\top]=\Omega-BI^{-1}B^\top-BI^{-1}B^\top+BI^{-1}\,I\,I^{-1}B^\top=\Omega-BI^{-1}B^\top\succeq0 .
\end{equation*} Hence
\(\Sigma-I^{-1}=B^{-1}(\Omega-BI^{-1}B^\top)B^{-\top}\succeq0\), with
equality if and only if \(u=0\) almost surely, that is, \(z=MX\) with
\(M=BI^{-1}\), which is non-singular because \(B\) is. This is the bound
of \citet{chamberlain1987}. \qed

\paragraph{Proof of Theorem\nobreakspace{}\ref{thm:misspec}.}

Consistency: the uniform convergence established after
Theorem\nobreakspace{}\ref{thm:consistency} does not
use\nobreakspace{}\ref{ass:spec}, so \(\sup_B|M_n/n-Q_\lambda|\to0\) in
probability with \(Q_\lambda\) continuous, and Theorem\nobreakspace{}2.1
of \citet{newey1994} gives
\(\hat\beta_\lambda\to\beta^\dagger_\lambda\), as for quasi-likelihood
\citep{white1982}. When \(\lambda=\kappa\hat\lambda_{\rm ref}\),
\(\hat\lambda_{\rm ref}\) is a ratio of averages that converge, by the
same uniform convergence, to \(\lambda^\dagger_{\rm ref}\), finite and
positive by assumption, and the criterion is Lipschitz in \(\lambda\)
uniformly on \(B\), so the same argument applies with
\(\lambda^\dagger\), whose population criterion has a unique maximiser
by assumption. Every other component of \(\hat\gamma\) is consistent:
the pilot and the intercept-only fit are M-estimators with strictly
concave criteria; the standardisation constants are moments; the
recalibration coefficients are unique maximisers of strongly concave
criteria (Proposition\nobreakspace{}\ref{prop:ridge}) that converge
uniformly, evaluated at consistent arguments. Normality: knots at sample
quantiles and weights computed from the data do not solve smooth
estimating equations, which is why they are excluded. By construction
\(\hat\gamma\) solves \(n^{-1}\sum_i\psi_i(\hat\gamma)=0\). Each
component of \(\psi\) is continuously differentiable in \(\gamma\), with
derivatives dominated by an integrable function on a neighbourhood of
\(\gamma^\dagger\), because the features have bounded second derivatives
and the covariates are bounded; the gradient of the criterion in
\(\beta\) is an explicit function of \(\beta\) and \(\theta_j\)
by\nobreakspace{}\eqref{eq:grad}, so no envelope argument is needed once
the \(\theta_j\) are part of \(\gamma\). With \(J\) non-singular,
Theorem\nobreakspace{}3.4 of \citet{newey1994} gives
\(\sqrt n(\hat\gamma-\gamma^\dagger)\to N(0,J^{-1}\mathrm{Var}(\psi)J^{-\top})\).
Monotonicity: add the optimality inequalities of
\(\beta^\dagger_{\lambda_1}\) and \(\beta^\dagger_{\lambda_2}\) for
\(Q\), as in Proposition\nobreakspace{}\ref{prop:monotone}
\citep{everett1963}. \qed

\paragraph{Proof of Theorem\nobreakspace{}\ref{thm:asyunique}.}

\emph{Step 1 (localisation).} By Lemma\nobreakspace{}\ref{lem:quad},
\(\A(\hat\beta)=O_p(1)\), and by the argument of
Theorem\nobreakspace{}\ref{thm:rate}(i),
\(U_\lambda\subseteq\{\Vert\beta-\hat\beta\Vert\le r_n\}\) with
\(r_n=O_p\{(\lambda_n/n)^{1/2}\}\), which tends to zero in each of the
three cases; with \(\hat\beta-\beta^\star=O_p(n^{-1/2})\),
\(U_\lambda\subseteq\{\Vert\beta-\beta^\star\Vert\le\rho_n\}\) with
\(\rho_n=O_p\{(\max(\lambda_n,1)/n)^{1/2}\}\).
\emph{Step 2 (uniform convergence of Hessians).} Fix a compact
neighbourhood \(N\) of \(\beta^\star\) on which the slope part of
\(\beta\) stays away from zero (for \(\varepsilon=0\), contained in the
set \(N_0\) of Lemma\nobreakspace{}A, whose ball plays the role of
\(\Theta_C\)). By\nobreakspace{}\eqref{eq:grad},
\(n^{-1}\nabla^2\ellrec_j(\beta)\) is a continuous function of averages
of the form \(n^{-1}\sum_if(x_i,y_i;\beta,\hat\theta_j(\beta))\), where
\(f\) involves the features, their first two derivatives in \(\eta\),
\(\sigma\) and its derivatives, and is Lipschitz in \((\beta,\theta)\)
with a bounded constant when the second derivatives of the features are
Lipschitz. Such classes are Glivenko--Cantelli and in fact satisfy
\(\sup_{N\times\Theta_C}|n^{-1}\sum_if-\E f|=O_p(n^{-1/2})\)
\citep[Example\nobreakspace{}19.7 and Theorem\nobreakspace{}19.5]{vdv1998}.
The inner maximisers converge uniformly,
\(\sup_N\Vert\hat\theta_j(\beta)-\theta^\dagger_j(\beta)\Vert=O_p(n^{-1/2})\),
by strong concavity and the same uniform bound on the inner gradients.
By the population envelope theorem, the limits are the Hessians of
\(P_j\). Hence
\(\sup_N\Vert n^{-1}\nabla^2S_j-\nabla^2P_j\Vert=O_p(n^{-1/2})\), and
similarly for the gradients. For the log-mean-exp, the Hessian of
\(\A_\tau\) adds \(\sum_j\omega_j\nabla^2S_j\) and \(\tau^{-1}\) times a
weighted covariance of the gradients, which is positive semidefinite and
enters \(M_n\) with a negative sign; it can only help, and we drop it.
\emph{Step 3 (curvature of the penalty).} \(P_j\ge0\),
\(P_j(\beta^\star)=0\) and \(P_j\) is \(C^2\) near \(\beta^\star\), so
\(\nabla^2P_j(\beta^\star)\succeq0\), and since \(\nabla^2P_j\) is
Lipschitz, \(\nabla^2P_j(\beta)\succeq-C\rho I\) on
\(\{\Vert\beta-\beta^\star\Vert\le\rho\}\). If \(H\succ0\) (mean
aggregate), \(\nabla^2\A(P)(\beta)\succeq\frac12\lambda_{\min}(H)I\) for
\(\rho\) small enough. \emph{Step 4 (conclusion).} On \(U_\lambda\), by
Steps 1--3, \begin{equation*}
n^{-1}\nabla^2M_n(\beta)\preceq-I(\beta^\star)+o_p(1)-\lambda_n\nabla^2\A(P)(\beta)+\lambda_nO_p(n^{-1/2}).
\end{equation*} (i) \(\lambda\) fixed:
\(-\lambda\nabla^2\A(P)\preceq C\lambda\rho_n I=o_p(1)\) and
\(\lambda O_p(n^{-1/2})=o_p(1)\). (ii) \(\lambda_n=o_p(n^{1/3})\):
\(\lambda_n\rho_n=O_p(\lambda_n^{3/2}n^{-1/2})=o_p(1)\) and
\(\lambda_nn^{-1/2}=o_p(1)\). (iii) \(H\succ0\) and
\(\lambda_n=o_p(n)\): \(\rho_n\to0\), so
\(-\lambda_n\nabla^2\A(P)\preceq-\frac12\lambda_n\lambda_{\min}(H)I\),
which dominates \(\lambda_nO_p(n^{-1/2})\). In each case
\(n^{-1}\nabla^2M_n\preceq-\frac12I(\beta^\star)\prec0\) on
\(U_\lambda\) with probability tending to one, and
Theorem\nobreakspace{}\ref{thm:cert} applies. The distance to
\(\hat\beta\) is Step 1. \qed

\paragraph{Proof of Proposition\nobreakspace{}\ref{prop:spline}.}

For \(m\ge3\) only Step 2 of the previous proof changes, and only
through the regularity of the features: the truncated powers
\((t-\kappa_l)_+^m\) have Lipschitz second derivatives jointly in
\((t,\kappa_l)\), so Step 2 holds with the estimated knots handled like
the standardisation constants. For \(m=2\) the second derivative
\(2\cdot1\{t>\kappa_l\}\) is a step function. The features are \(C^1\)
in \(\eta\) with Lipschitz derivative, and \(\nabla_\theta h_j\)
contains the features but not their derivatives, so \(\hat\theta_j\) is
\(C^1\) in \(\beta\) by the implicit function theorem, and \(M_n\) is
\(C^1\) with locally Lipschitz gradient. Outside the finite union
\(\mathcal N\) of hyperplanes
\(\{\beta:(x_i^\top\beta-m_0)/s_0=\kappa_l\}\), no observation sits on a
knot near \(\beta\), the features are locally polynomials and \(M_n\) is
\(C^2\). Steps 1--4 of the previous proof use the Hessian only where it
exists, so with probability tending to one
\(n^{-1}\nabla^2M_{\lambda'}\preceq-cI\) on \(O\setminus\mathcal N\),
for a ball \(O\) containing \(U_\lambda\) and every
\(\lambda'\in[0,\lambda]\). Since \(\mathcal N\) is closed with Lebesgue
measure zero, for almost every segment in \(O\) the set of its points in
\(\mathcal N\) has measure zero; along such a segment the derivative of
\(s\mapsto M_{\lambda'}(\beta+sv)\) is Lipschitz with second derivative
at most \(-cn\Vert v\Vert^2\) almost everywhere, and by continuity the
strong-concavity inequality extends to every segment. Hence each
\(M_{\lambda'}\) is strongly concave on \(O\) and its maximiser, which
lies in \(U_{\lambda'}\subseteq U_\lambda\), is unique and the only zero
of \(\nabla M_{\lambda'}\) in \(O\). Strong concavity and
\(\nabla M_{\lambda'_1}(\hat\beta_{\lambda'_1})=\nabla M_{\lambda'_2}(\hat\beta_{\lambda'_2})=0\)
give
\(cn\Vert\hat\beta_{\lambda'_1}-\hat\beta_{\lambda'_2}\Vert\le|\lambda'_1-\lambda'_2|\sup_O\Vert\nabla\A\Vert\),
so the path is Lipschitz; away from \(\mathcal N\) the implicit function
theorem gives a \(C^1\) path, while on the two sides of a hyperplane of
\(\mathcal N\) the Hessian has different limits, and so in general has
the derivative \(\{\nabla^2M_{\lambda'}\}^{-1}\nabla\A\). \qed

\paragraph{Proof of Proposition\nobreakspace{}\ref{prop:mono}.}

\begin{enumerate}
\def\labelenumi{(\roman{enumi})}
\tightlist
\item
  The proofs use only that \(0\in\Theta_j\) (so \(S_j\ge0\) and
  \(P_j(\beta^\star)=0\) by Gibbs' inequality, since the constrained
  supremum is over a subset), that the inner problem has a unique
  maximiser in a compact set (strong concavity of the ridge objective on
  the closed convex set \(\Theta_{\rm mono}\)), and the continuity given
  by the maximum theorem; all hold for a closed convex
  \(\Theta_{\rm mono}\ni0\), and for the barrier version, whose inner
  objective is strictly concave with an interior maximiser.
\item
  On each interval of the construction the slope is a polynomial whose
  Bernstein coefficients are all at least \(\delta\); by the convex hull
  property it is at least \(\delta>0\) on the interval, and since it is
  affine in \(\tilde x_j\) and satisfies the bound at both ends of each
  class, it is at least \(\delta\) on the class. Hence
  \(g_\theta(\cdot,x_j)\) is strictly increasing on \(\mathcal R\) for
  each \(x_j\). For a binary \(x_j\), two observations with the same
  value of \(x_j\) and \(\eta_a<\eta_b\) satisfy
  \(g(\eta_a,x_j)<g(\eta_b,x_j)\), so the ranking within each subgroup,
  and hence any rank statistic such as the AUROC within subgroups, is
  preserved; without interaction terms \(g\) does not depend on \(x_j\)
  and the ranking is preserved globally.
\item
  The unconstrained population maximiser at \(\beta^\star\) is
  \(\theta=0\), an interior point of \(\Theta_{\rm mono}\), because the
  Bernstein coefficients of the identity slope equal \(1>\delta\). On
  \(U_\lambda\), which shrinks to \(\beta^\star\) (Step 1 of the proof
  of Theorem\nobreakspace{}\ref{thm:asyunique}), the unconstrained inner
  maximisers are \(O_p(n^{-1/2}+\rho_n)\) uniformly
  (Lemma\nobreakspace{}\ref{lem:quad}), so with probability tending to
  one they lie in the interior and coincide with the constrained ones.
  The barrier adds to the inner Hessian the term
  \(\mu\sum_rb''(s_r)\nabla s_r\nabla s_r^\top\), which near
  \(\theta=0\) equals
  \(-\mu(1-\delta)^{-2}\sum_r\nabla s_r\nabla s_r^\top\), a fixed
  negative semidefinite matrix that acts as an additional ridge; the
  proof of Theorem\nobreakspace{}\ref{thm:asyunique} is unchanged. \qed
\end{enumerate}

\paragraph{Proof of Theorem\nobreakspace{}\ref{thm:pieces}.}

In the variables \((\beta,t)\), problem\nobreakspace{}\eqref{eq:epi} has
a linear objective in \(t\) and constraints
\(c_j(\beta,t)=t-S_j(\beta)\ge0\) with gradients \((-\nabla S_j,1)\).
The assumptions are linear independence of the active constraint
gradients, strict complementarity and the second-order sufficient
condition; the Hessian of the Lagrangian in \((\beta,t)\) is
\(\mathrm{diag}(\nabla^2\ell_n-\sum_j\nu_j\nabla^2S_j,0)\), and the
critical cone, \(\{(d,\tau):\nabla S_j^\top d=\tau,\ j\in J\}\),
projects onto the set of \(d\) in the statement. Under these conditions
the Jacobian of the KKT system
\(\nabla\ell_n-\sum_{j\in J}\nu_j\nabla S_j=0\), \(S_j(\beta)=t\)
(\(j\in J\)), \(\sum_{j\in J}\nu_j=\lambda\) with respect to
\((\beta,t,\nu_J)\) is non-singular, and the implicit function theorem
gives a unique \(C^1\) branch of KKT points, which are strict local
solutions by the second-order condition
\citep[Theorem\nobreakspace{}3.2.2]{fiacco1983}. At a value of
\(\lambda\) where a multiplier vanishes or an inactive constraint
becomes active, strict complementarity fails but linear independence and
the second-order condition (on the larger cone) still give strong
regularity of the KKT system \citep{robinson1980}, so the local solution
is unique and Lipschitz in \(\lambda\), and it coincides on each side
with the \(C^1\) branch of the corresponding active set: the path is
Lipschitz, \(C^1\) on every interval on which the active set and strict
complementarity are constant, with one-sided derivatives that differ in
general where they change. \qed

\paragraph{Proof of Theorem\nobreakspace{}\ref{thm:end}.}

The set \(\mathcal M\) is closed and non-empty, and its intersection
with \(\{\sum_j\nu_j\le c\}\) is compact for \(c\) large, so
\(\lambda_{\rm end}\) is attained. Then \(\nu^\lambda\ge0\),
\(\sum_j\nu^\lambda_j=\lambda\) and
\(\sum_j\nu^\lambda_j\nabla S_j=\nabla\ell_n\) at \(\beta_{\rm lex}\),
because \(\sum_j\omega^\star_j\nabla S_j=0\):
\((\beta_{\rm lex},t_{\min})\) is a KKT point
of\nobreakspace{}\eqref{eq:epi} with multipliers \(\nu^\lambda\),
stationary in \(\beta\) and, through \(\sum_j\nu^\lambda_j=\lambda\), in
\(t\). The critical cone of\nobreakspace{}\eqref{eq:epi} at this point
is the set of \((d,\tau)\) in the statement; a non-zero element has
\(d\ne0\), because \(d=0\) forces \(\tau=0\) through any \(j\) with
\(\nu^\lambda_j>0\). The Hessian of the Lagrangian is
\(\mathrm{diag}(\nabla^2\ell_n-\sum_j\nu^\lambda_j\nabla^2S_j,0)\),
negative definite on the critical cone by assumption, so the point is a
strict local solution of\nobreakspace{}\eqref{eq:epi}
\citep[Theorem\nobreakspace{}12.6]{nocedal2006}. For fixed \(\beta\) the
best \(t\) in\nobreakspace{}\eqref{eq:epi} is \(\max_jS_j(\beta)\), so
\(\beta_{\rm lex}\) is a strict local maximiser of
\(\ell_n-\lambda\max_jS_j\). \qed

\section{Monotone recalibration families}\label{app:mono}
\subsection{Monotone maps with the identity in the interior}

A monotone recalibration family keeps the ranking of predictions, so
that the penalty measures calibration and not discrimination. We impose
a lower bound \(\delta\in(0,1)\) on the slope
\(s=\partial_\eta g_\theta\) on a region \(\mathcal R\) of
\((\eta,x_j)\) values. The covariate \(x_j\) is split into at most ten
quantile classes (or its distinct values); in each class the range of
the standardised pilot logit, widened by 50\% on each side because the
support moves with \(\beta\), is cut at the knots and each piece into
four intervals. On an interval \([a,b]\) without knots the slope
\(s(t,x_j)=1+\sum_c\theta_c\,\partial_\eta\varphi_c\) is a polynomial of
degree \(m-1\) in \(t\) whose Bernstein coefficients on \([a,b]\) are
linear in \(\theta\), and the polynomial lies in the convex hull of its
Bernstein coefficients. Requiring every coefficient to be at least
\(\delta\), at both ends of the class in \(x_j\) (the slope is affine in
\(\tilde x_j\)), is a finite set of linear constraints that implies
\(s\ge\delta\) on the whole region. The feasible set
\(\Theta_{\rm mono}\) is a convex polyhedron and contains a
neighbourhood of \(\theta=0\), where the slope is \(1>\delta\). The
constraints depend on the pilot only, so they leave the envelope
formulas for \(\nabla_\beta\) unchanged. Constraints imposed only at the
observed points would not suffice: \(s(\eta)=(\eta-1.5)^2-1\) is
positive at \(\eta=0\) and \(\eta=3\), yet \(g(3)<g(0)\).

\begin{proposition}[Monotone families]\label{prop:mono}
Let $\varepsilon>0$. (i) Lemma\nobreakspace{}\ref{lem:loc}, Theorem\nobreakspace{}\ref{thm:exist}(i)--(ii), Theorem\nobreakspace{}\ref{thm:consistency} and Proposition\nobreakspace{}\ref{thm:selection} hold
for the families $\Theta_{\rm mono}$. (ii) On $\mathcal R$, $g_\theta(\cdot,x_j)$ is strictly increasing for every
$\theta\in\Theta_{\rm mono}$; hence the recalibrated predictions preserve the ranking of the model's predictions within
each level of a binary $x_j$, and globally for a family without interaction terms, at all observations in
$\mathcal R$. (iii) Under the assumptions of Theorem\nobreakspace{}\ref{thm:asyunique}, $\sup_{U_\lambda}\Vert\hat\theta_j\Vert\to0$ in
probability, so with probability tending to one no constraint is active and Theorem\nobreakspace{}\ref{thm:asyunique} holds
unchanged.
\end{proposition}

The guarantee covers the region \(\mathcal R\), built at the pilot, not
the whole real line: new observations outside it, in the tails of the
logit, can have a decreasing recalibration map. The software reports,
after each fit, the minimum slope on a dense grid over the support
observed at the current \(\beta\). The usual parameterisation by
I-splines with non-negative coefficients \citep{ramsay1988} places the
identity on the boundary: constraints are active at the truth, the
likelihood ratio has a chi-bar-squared law \citep{self1987}, and
Theorem\nobreakspace{}\ref{thm:asyunique} would need a directional
analysis. The slope parameterisation, as in monotone polynomial fitting
with derivative constraints \citep{murray2016}, avoids this.

\paragraph{Barrier smoothing.}

In computation the constrained supremum is replaced by \begin{equation}
\ellrec_\mu(\beta)=\sup_\theta\Big[h_j(\beta,\theta)+\mu\sum_{r}b\{s_r(\theta)\}\Big],\qquad
b(s)=\log\frac{s-\delta}{1-\delta}-\frac{s-1}{1-\delta},
\end{equation} where \(s_r(\theta)\) are the Bernstein coefficients. The
function \(b\) is concave, \(b\le0\) and \(b(1)=b'(1)=0\), so the
barrier vanishes with zero slope at the identity and
\(0\le S_\mu\le S\); it does not reward steep slopes, as the uncorrected
barrier \(\log\{(s-\delta)/(1-\delta)\}\) would. It is a shifted barrier
in the spirit of \citet{polyak1992}. The inner problem is strictly
concave with an interior maximiser, so \(\ellrec_\mu\) is \(C^2\).

\section{Piecewise-smooth solution path for the maximum aggregate}\label{sec:minimax}

This appendix treats the aggregate \(\A=\max_j\), the limit of the
log-mean-exp as \(\tau\to0\). With \(\A=\max_j\) the criterion is not
differentiable where two recalibration gains are equal, but it can be
written as \begin{equation}\label{eq:epi}
\max_{\beta,t}\ \ell_n(\beta)-\lambda t\quad\text{subject to}\quad S_j(\beta)\le t,\ j=1,\dots,N .
\end{equation} The constraints are \(C^2\) by
Proposition\nobreakspace{}\ref{prop:ridge}, so only the individual
\(S_j\) need to be smooth. The KKT conditions read
\(\nabla\ell_n=\sum_{j\in J}\nu_j\nabla S_j\), \(\nu_j\ge0\),
\(\sum_j\nu_j=\lambda\), with \(J=\{j:S_j=\max_kS_k\}\) the active set.

\begin{theorem}[Piecewise smooth path]\label{thm:pieces}
Let $(\hat\beta_\lambda,t_\lambda)$ be a local solution of\nobreakspace{}\eqref{eq:epi} at which the vectors $(\nabla S_j,-1)$, $j\in J$, are
linearly independent, the multipliers are positive (strict complementarity) and the second-order sufficient
condition holds: $d^\top\{\nabla^2\ell_n-\sum_j\nu_j\nabla^2S_j\}d<0$ for every $d\ne0$ with $\nabla S_j^\top d$ equal for all
$j\in J$. Then on a neighbourhood of $\lambda$ there is a unique $C^1$ branch of local solutions with the same active
set. At values of $\lambda$ where a new $S_k$ reaches the maximum or a multiplier reaches zero, if the active gradients
stay linearly independent and the second-order condition holds on the larger set, the local solution is locally
unique and Lipschitz in $\lambda$: the path continues, in general with a kink, and is $C^1$ on every interval on which the
active set and strict complementarity do not change. A bifurcation can only occur where one of the conditions fails.
\end{theorem}

\begin{theorem}[A finite weight makes the min-max point a local solution]\label{thm:end}
Let $\beta_{\rm lex}$ minimise $\max_jS_j$, with $t_{\min}=\max_jS_j(\beta_{\rm lex})$ and active set $J$, and let $\omega^\star\ge0$,
supported on $J$, satisfy $\sum_j\omega^\star_j=1$ and $\sum_{j\in J}\omega^\star_j\nabla S_j(\beta_{\rm lex})=0$ (such $\omega^\star$ exists
because $\beta_{\rm lex}$ minimises $\max_jS_j$). Assume that the set of multipliers
\begin{equation*}
\mathcal M=\Big\{\nu\in\R^J:\ \nu\ge0,\ \nabla\ell_n(\beta_{\rm lex})=\sum_{j\in J}\nu_j\nabla S_j(\beta_{\rm lex})\Big\}
\end{equation*}
is non-empty, and let $\lambda_{\rm end}=\min\{\sum_j\nu_j:\nu\in\mathcal M\}$. For $\lambda\ge\lambda_{\rm end}$, $\lambda>0$, let
$\nu^\lambda=\nu^0+(\lambda-\lambda_{\rm end})\omega^\star$, with $\nu^0\in\mathcal M$ attaining $\lambda_{\rm end}$, and assume
$d^\top\{\nabla^2\ell_n-\sum_{j\in J}\nu^\lambda_j\nabla^2S_j\}d<0$ at $\beta_{\rm lex}$ for every $d\ne0$ for which there is $\tau$ with
$\nabla S_j^\top d=\tau$ when $\nu^\lambda_j>0$ and $\nabla S_j^\top d\le\tau$ when $j\in J$ and $\nu^\lambda_j=0$. Then $\beta_{\rm lex}$ is a strict
local maximiser of $\ell_n-\lambda\max_jS_j$.
\end{theorem}

The existence of multipliers is an assumption, not a consequence of
regularity: the feasible set \(\{\beta:\max_jS_j(\beta)\le t_{\min}\}\)
is the set of minimisers of \(\max_jS_j\), so no direction decreases
every active \(S_j\), and the usual constraint qualifications, such as
that of Mangasarian and Fromovitz, cannot hold. Maximising \(\ell_n\)
over the minimisers of \(\max_jS_j\) is a simple bilevel problem, for
which this failure is known in the value-function reformulation
\citep{yezhu1995}; the conclusion of the theorem, local exact
penalisation, is the partial calmness of \citet{yezhu1995}, a form of
the calmness that underlies exact penalisation \citep{burke1991}, and a
non-empty \(\mathcal M\) is necessary for it. Without multipliers the
conclusion can fail for every finite weight: with one parameter,
\(\ell(\beta)=-(\beta-1)^2/2\) and \(S(\beta)=\beta^2/2\), the min-max
point is \(0\), while \(\ell-\lambda S\) is maximised at
\(1/(1+\lambda)\). Multipliers exist only if
\(\nabla\ell_n(\beta_{\rm lex})\) lies in the span of the active
gradients, whose dimension is at most \(|J|-1\) because of the relation
\(\sum_j\omega^\star_j\nabla S_j=0\). With \(d\) coefficients, a min-max
point with \(|J|\le d\) active families is fixed by the \(d\) conditions
that the active \(S_j\) are equal and that their gradients are
positively dependent, and nothing then places \(\nabla\ell_n\) in that
span: we do not expect multipliers unless at least \(d+1\) families are
active, although we do not prove it. With one family per covariate
\(N=d-1\), so the theorem is not expected to apply to the default
families, and the path with the exact maximum then reaches the min-max
point only as \(\lambda\to\infty\); it can apply when the families
outnumber the coefficients, for instance with several families per
covariate. When multipliers exist this is the exact-penalty phenomenon
\citep{han1979} in its local form: the theorem does not say that the
path reaches \(\beta_{\rm lex}\) at \(\lambda_{\rm end}\), nor that
\(\beta_{\rm lex}\) is the global maximiser beyond it. With the mean, or
a log-mean-exp with fixed \(\tau>0\), the limit points of the path as
\(\lambda\to\infty\) maximise \(\ell_n\) among the minimisers of that
aggregate, which in general differ from \(\beta_{\rm lex}\); with the
log-mean-exp their largest recalibration gain is within \(\tau\log N\)
of \(t_{\min}\), and \(\beta_{\rm lex}\) is approached only as
\(\tau\to0\). The function \texttt{cep\_minimax} follows the path with a
log-mean-exp of small \(\tau\), flags the active set (weights
\(\omega_j\ge0.02\)) and its changes, and reports the sum of the
non-negative least-squares multipliers at the last point; it estimates
\(\lambda_{\rm end}\) only if multipliers exist at the min-max point.

\subsection{An example of the minimax path}\label{sec:minimax-sim}

\begin{table}[t]\centering
\small
\caption{Minimax path (log-mean-exp, $\tau=0.2$) on one data set with omitted interactions, $n=4{,}000$: training recalibration gain of each family and coefficients, at the start, at each change of the active set, near $\kappa=1$ and at the end.}\label{tab:minimax}
\fitwidth{%
\begin{tabular}{@{}lccccccccc@{}}\toprule
$\kappa$ & active set & $S_{x_1}$ & $S_{x_2}$ & $S_{x_3}$ & $S_{x_4}$ & $\beta_{1}$ & $\beta_{2}$ & $\beta_{3}$ & $\beta_{4}$ \\
\midrule
$0.00$ & $x_3$ & $17.9$ & $3.9$ & $32.5$ & $4.2$ & $1.187$ & $-0.195$ & $0.853$ & $-0.441$ \\
$0.35$ & $x_1$, $x_3$ & $24.3$ & $4.2$ & $25.1$ & $24.0$ & $1.079$ & $-0.162$ & $0.839$ & $-0.950$ \\
$0.52$ & $x_1$, $x_3$, $x_4$ & $24.3$ & $5.5$ & $24.9$ & $24.2$ & $1.081$ & $-0.121$ & $0.832$ & $-0.953$ \\
$0.92$ & $x_1$, $x_3$, $x_4$ & $22.8$ & $22.5$ & $23.4$ & $23.0$ & $1.060$ & $0.017$ & $0.830$ & $-0.939$ \\
$1.37$ & $x_1$, $x_2$, $x_3$, $x_4$ & $22.7$ & $22.7$ & $23.4$ & $23.0$ & $1.060$ & $0.018$ & $0.829$ & $-0.940$ \\
$17.27$ & $x_2$, $x_3$, $x_4$ & $22.7$ & $22.9$ & $23.4$ & $23.1$ & $1.059$ & $0.019$ & $0.826$ & $-0.941$ \\
$100.00$ & $x_2$, $x_3$, $x_4$ & $22.7$ & $22.9$ & $23.4$ & $23.1$ & $1.059$ & $0.019$ & $0.826$ & $-0.941$ \\
\bottomrule
\end{tabular}
}
\end{table}

Table\nobreakspace{}\ref{tab:minimax} follows the minimax path on one
data set. The worst-calibrated family drives the path alone at first;
other families join the active set as their recalibration gain reaches
the maximum, and at the end the four recalibration gains are levelled
near \(23.0\), against a maximum of \(32.5\) and a minimum of \(3.9\) at
ML. At the last point the non-negative least-squares estimate of
\(\lambda_{\rm end}\) is 11.3, with a relative KKT residual of
\(12.0\)\%. In this example, as expected with one family per covariate,
the multipliers of Theorem\nobreakspace{}\ref{thm:end} do not exist, so
this value is not a threshold. We computed the min-max point with a
constrained solver (an augmented Lagrangian on the epigraph form):
\(t_{\min}=23.31\), with active set \(x_2\), \(x_3\), \(x_4\). The
active gradients have rank 2 (singular values \(194.1\), \(88.4\),
\(1.4\cdot10^{-2}\)), and \(\nabla\ell_n\) lies at a relative distance
0.065 from their span, so \(\mathcal M\) is empty. Maximising \(\ell_n\)
subject to \(S_j\le t_{\min}(1+\delta)\), the solver converged for
\(\delta=1\cdot10^{-3}\), \(1\cdot10^{-4}\), \(3\cdot10^{-5}\), with
smallest multipliers summing to 11.3, 11.4, 23.0: stable while \(x_2\)
is inactive and larger once it becomes active. Each of these points is a
stationary point of \(\ell_n-\lambda\max_jS_j\) for \(\lambda\) equal to
that sum, so the path with the exact maximum approaches the min-max
point as \(\lambda\) grows and reaches it only in the limit:
\(\max_jS_j\) exceeds \(t_{\min}\) by a relative \(10^{-4}\) already at
\(\lambda=11.4\) (\(\kappa=0.80\)).

\section{Asymptotic efficiency: numerical values}\label{app:efficiency}

Evaluating \(\Sigma\) numerically with quadratic polynomial families and
\(\varepsilon=10^{-3}\) on samples of \(4\cdot10^{5}\) observations, the
ratio \(\mathrm{tr}\,\Sigma/\mathrm{tr}\,I^{-1}\) is \(1.0002\),
\(1.0006\), \(1.0007\) for \(\lambda/N=1\), \(10\) and \(\infty\) in the
design of Section\nobreakspace{}\ref{sec:simulations}; \(1.0000\) for
\(\lambda/N=\infty\) with four continuous covariates and stronger
effects; and \(1.0467\) (at most \(1.055\) for a single coefficient)
with an exponential covariate and a rare binary one.

\section{Null law of the recalibration gain}\label{app:null}

The null level follows from Lemma\nobreakspace{}\ref{lem:quad}. At the
ML fit the recalibration score \(U_j\) vanishes exactly on the features
in the column space of \(X\) (for the quadratic families, \(1\), \(t\)
and \(x_j\), so \(r_j=3\)), and
\(S_j(\hat\beta)=\tfrac12U_j^\top(I_j+\varepsilon nI)^{-1}U_j+o_p(1)\),
where \(I_j\) is the information of the recalibration coefficients with
the offset \(\hat\eta\) held fixed. Because \(\hat\beta\) is estimated,
under correct specification the covariance of \(U_j\) is not \(I_j\) but
\(V_j=I_j-I_{j\beta}I_{\beta\beta}^{-1}I_{\beta j}\), the information
that remains after adjusting for \(\beta\). Hence \(2S_j(\hat\beta)\) is
asymptotically \(\sum_k\omega_k\chi^2_{1,k}\), with \(\omega_k\) the
eigenvalues of \((I_j+\varepsilon nI)^{-1}V_j\), and
\(\E S_j\approx\tfrac12\mathrm{tr}\{(I_j+\varepsilon nI)^{-1}V_j\}\).
With \(\varepsilon=0\), \(r_j\) eigenvalues are zero and the others
equal one minus the squared canonical correlations between the remaining
features and \(X\), so the law is asymptotically \(\chi^2_{q_j-r_j}\)
when those features are uncorrelated with \(X\) in the information
metric, and stochastically smaller otherwise; this is the situation of
tests that add functions of the fitted predictor to the model, such as
the goodness-of-link test \citep{pregibon1980}. In the base design (one
sample of \(200{,}000\) under correct specification) the formula gives
\(1.499\)--\(1.500\) with \(\varepsilon=0\) and \(1.473\)--\(1.487\)
with \(\varepsilon=10^{-3}\): the canonical correlations are negligible
there, and the ridge, whose size \(\varepsilon n\) grows like the
information, lowers the expectation by a relative amount of order
\(\varepsilon\) that does not vanish with \(n\). In 200 replicates under
correct specification the mean of \(S_j(\hat\beta)\) with
\(\varepsilon=10^{-3}\) was \(1.59\), \(1.53\), \(1.37\) at
\(n=1{,}000\), \(4{,}000\), \(16{,}000\) (standard errors 0.07, 0.07,
0.06, from the replicate means of the four families), and the ratio of
the means with \(\varepsilon=0\) and with \(\varepsilon=10^{-3}\) on the
same data was 1.013, 1.012, 1.012, in line with the formula. In other
designs the canonical correlations need not be small.

\section{Supplementary tables}\label{app:tables}

\begin{table}[t]\centering
\scriptsize
\caption{As Table~\ref{tab:main}, $n=1000$, with more weights and temperatures; 100 replicates.}\label{tab:main1000}
\fitwidth{%
\begin{tabular}{@{}llcccccc@{}}\toprule
Scenario & Aggregate & Global & Subgroup mean & Max.\ over covariates & Isotonic mean & $\Delta$log-loss & $\Delta$AUROC \\
\midrule
Correct & Mean, $\kappa=0.1$ & $0$ (49) & $+1$ & $+1$ (47) & $+1$ & $+0.05$ & $-0.08$ \\
 & Mean, $\kappa=0.2$ & $0$ (49) & $+2$ & $+3$ (46) & $+1$ & $+0.10$ & $-0.15$ \\
 & Mean, $\kappa=0.5$ & $0$ (49) & $+3$ & $+4$ (47) & $+1$ & $+0.16$ & $-0.23$ \\
 & Weighted mean, $\kappa=0.5$ & $0$ (49) & $+6$ & $+11$ (40) & $+2$ & $+0.30$ & $-0.43$ \\
 & Soft max $\tau=10$, $\kappa=0.5$ & $-1$ (48) & $+3$ & $+5$ (45) & $+1$ & $+0.15$ & $-0.22$ \\
 & Soft max $\tau=3$, $\kappa=0.5$ & $-1$ (51) & $+4$ & $+6$ (43) & $+1$ & $+0.18$ & $-0.26$ \\
 & Soft max $\tau=0.25$, $\kappa=0.5$ & $-1$ (52) & $+19$ & $+34$ (32) & $+7$ & $+0.89$ & $-1.26$ \\\midrule
Omitted interactions & Mean, $\kappa=0.1$ & $-13$ (90) & $-5$ & $0$ (52) & $-3$ & $+0.20$ & $+0.11$ \\
 & Mean, $\kappa=0.2$ & $-17$ (88) & $-6$ & $+1$ (49) & $-3$ & $+0.46$ & $-0.04$ \\
 & Mean, $\kappa=0.5$ & $-23$ (88) & $-6$ & $+4$ (40) & $-3$ & $+0.95$ & $-0.40$ \\
 & Weighted mean, $\kappa=0.5$ & $-16$ (82) & $-2$ & $-1$ (67) & $-1$ & $+1.22$ & $-0.96$ \\
 & Soft max $\tau=10$, $\kappa=0.5$ & $-16$ (83) & $-4$ & $-1$ (59) & $-2$ & $+0.84$ & $-0.54$ \\
 & Soft max $\tau=3$, $\kappa=0.5$ & $-9$ (74) & $+4$ & $-3$ (75) & $+2$ & $+1.79$ & $-1.92$ \\
 & Soft max $\tau=0.25$, $\kappa=0.5$ & $-3$ (55) & $+25$ & $+2$ (63) & $+14$ & $+4.84$ & $-5.77$ \\\midrule
Heterogeneous slopes & Mean, $\kappa=0.1$ & $-7$ (76) & $-1$ & $0$ (49) & $-1$ & $+0.13$ & $+0.01$ \\
 & Mean, $\kappa=0.2$ & $-8$ (75) & $-1$ & $+1$ (47) & $0$ & $+0.25$ & $-0.08$ \\
 & Mean, $\kappa=0.5$ & $-10$ (75) & $0$ & $+2$ (46) & $0$ & $+0.42$ & $-0.21$ \\
 & Weighted mean, $\kappa=0.5$ & $-6$ (76) & $+8$ & $0$ (62) & $+5$ & $+1.24$ & $-1.26$ \\
 & Soft max $\tau=10$, $\kappa=0.5$ & $-8$ (76) & $+3$ & $0$ (55) & $+2$ & $+0.73$ & $-0.65$ \\
 & Soft max $\tau=3$, $\kappa=0.5$ & $-6$ (76) & $+17$ & $+1$ (60) & $+9$ & $+2.18$ & $-2.38$ \\
 & Soft max $\tau=0.25$, $\kappa=0.5$ & $-5$ (58) & $+58$ & $+15$ (51) & $+31$ & $+6.41$ & $-7.21$ \\\midrule
Wrong link & Mean, $\kappa=0.1$ & $0$ (47) & $+3$ & $+5$ (32) & $+1$ & $+0.32$ & $-0.30$ \\
 & Mean, $\kappa=0.2$ & $0$ (47) & $+4$ & $+8$ (31) & $+2$ & $+0.48$ & $-0.44$ \\
 & Mean, $\kappa=0.5$ & $0$ (47) & $+5$ & $+11$ (27) & $+3$ & $+0.68$ & $-0.63$ \\
 & Weighted mean, $\kappa=0.5$ & $0$ (47) & $+5$ & $+10$ (28) & $+2$ & $+0.64$ & $-0.60$ \\
 & Soft max $\tau=10$, $\kappa=0.5$ & $0$ (47) & $+4$ & $+9$ (31) & $+2$ & $+0.58$ & $-0.54$ \\
 & Soft max $\tau=3$, $\kappa=0.5$ & $0$ (47) & $+4$ & $+8$ (32) & $+2$ & $+0.54$ & $-0.50$ \\
 & Soft max $\tau=0.25$, $\kappa=0.5$ & $-1$ (55) & $+10$ & $+19$ (24) & $+5$ & $+1.31$ & $-1.24$ \\
\bottomrule
\end{tabular}
}
\end{table}

\begin{table}[t]\centering
\scriptsize
\caption{As Table~\ref{tab:main}, $n=4000$, remaining weights and temperatures; 100 replicates.}\label{tab:main4000b}
\fitwidth{%
\begin{tabular}{@{}llcccccc@{}}\toprule
Scenario & Aggregate & Global & Subgroup mean & Max.\ over covariates & Isotonic mean & $\Delta$log-loss & $\Delta$AUROC \\
\midrule
Correct & Mean, $\kappa=0.1$ & $0$ (49) & $+1$ & $+2$ (49) & $0$ & $+0.02$ & $-0.03$ \\
 & Soft max $\tau=10$, $\kappa=0.5$ & $0$ (50) & $+2$ & $+3$ (48) & $0$ & $+0.02$ & $-0.03$ \\
 & Soft max $\tau=3$, $\kappa=0.5$ & $0$ (51) & $+2$ & $+3$ (49) & $0$ & $+0.02$ & $-0.03$ \\\midrule
Omitted interactions & Mean, $\kappa=0.1$ & $-25$ (100) & $-7$ & $0$ (51) & $-4$ & $+0.31$ & $+0.07$ \\
 & Soft max $\tau=10$, $\kappa=0.5$ & $-13$ (88) & $+1$ & $-9$ (97) & $+2$ & $+1.58$ & $-1.71$ \\
 & Soft max $\tau=3$, $\kappa=0.5$ & $-5$ (62) & $+21$ & $-14$ (94) & $+12$ & $+4.07$ & $-4.82$ \\\midrule
Heterogeneous slopes & Mean, $\kappa=0.1$ & $-20$ (94) & $-3$ & $+2$ (29) & $-1$ & $+0.14$ & $+0.12$ \\
 & Soft max $\tau=10$, $\kappa=0.5$ & $-3$ (72) & $+15$ & $-2$ (84) & $+7$ & $+1.26$ & $-1.34$ \\
 & Soft max $\tau=3$, $\kappa=0.5$ & $+3$ (47) & $+61$ & $-4$ (92) & $+28$ & $+4.71$ & $-5.23$ \\\midrule
Wrong link & Mean, $\kappa=0.1$ & $0$ (61) & $+1$ & $+1$ (33) & $0$ & $+0.06$ & $-0.06$ \\
 & Soft max $\tau=10$, $\kappa=0.5$ & $0$ (64) & $+1$ & $+2$ (36) & $+1$ & $+0.11$ & $-0.10$ \\
 & Soft max $\tau=3$, $\kappa=0.5$ & $0$ (61) & $+1$ & $+2$ (38) & $+1$ & $+0.12$ & $-0.11$ \\
\bottomrule
\end{tabular}
}
\end{table}

\begin{table}[t]\centering
\small
\caption{Absolute values behind Table~\ref{tab:comp}: mean test miscalibration statistics per 1000 observations and test log-loss times 1000, $n=4000$, with the absolute difference from maximum likelihood in brackets.}\label{tab:abs}
\fitwidth{%
\begin{tabular}{@{}llcccc@{}}\toprule
Scenario & Method & Global & Covariate part & Max.\ over covariates & Log-loss ($\times1000$) \\
\midrule
Correct & Maximum likelihood & $0.31$ & $0.16$ & $0.66$ & $552.99$ \\
 & CEP, mean, $\kappa=0.2$ & $0.31$ ($0.00$) & $0.17$ ($0.00$) & $0.67$ ($+0.01$) & $553.01$ ($+0.01$) \\
 & CEP, mean, $\kappa$ by CV & $0.31$ ($0.00$) & $0.17$ ($0.00$) & $0.67$ ($0.00$) & $553.00$ ($+0.01$) \\\midrule
Omitted interactions & Maximum likelihood & $1.23$ & $2.86$ & $8.37$ & $482.61$ \\
 & CEP, mean, $\kappa=0.2$ & $0.82$ ($-0.42$) & $2.93$ ($+0.06$) & $8.47$ ($+0.10$) & $483.17$ ($+0.56$) \\
 & CEP, mean, $\kappa$ by CV & $0.79$ ($-0.45$) & $2.96$ ($+0.10$) & $8.57$ ($+0.20$) & $483.35$ ($+0.73$) \\\midrule
Heterogeneous slopes & Maximum likelihood & $0.65$ & $1.96$ & $7.52$ & $499.65$ \\
 & CEP, mean, $\kappa=0.2$ & $0.48$ ($-0.16$) & $2.01$ ($+0.05$) & $7.66$ ($+0.13$) & $499.81$ ($+0.16$) \\
 & CEP, mean, $\kappa$ by CV & $0.51$ ($-0.13$) & $2.00$ ($+0.04$) & $7.64$ ($+0.12$) & $499.79$ ($+0.14$) \\\midrule
Wrong link & Maximum likelihood & $2.35$ & $0.32$ & $2.94$ & $533.09$ \\
 & CEP, mean, $\kappa=0.2$ & $2.34$ ($0.00$) & $0.36$ ($+0.04$) & $3.00$ ($+0.07$) & $533.21$ ($+0.12$) \\
 & CEP, mean, $\kappa$ by CV & $2.35$ ($0.00$) & $0.34$ ($+0.02$) & $2.97$ ($+0.04$) & $533.14$ ($+0.05$) \\
\bottomrule
\end{tabular}
}
\end{table}

\begin{table}[t]\centering
\scriptsize
\caption{Weights chosen by \texttt{cep\_cv} ($K=5$) in the replicates of Table~\ref{tab:comp}: percentage of replicates choosing each value of the grid ($\kappa=0$ is ML, $0.5$ the grid maximum), and the change of CEP with the chosen weight relative to ML in test log-loss (absolute, thousandths) and in the global statistic and the maximum over covariates (relative).}\label{tab:cvsel}
\fitwidth{%
\begin{tabular}{@{}llcccccccccc@{}}\toprule
Scenario & $n$ & $\kappa=0$ & $\kappa=0.05$ & $\kappa=0.1$ & $\kappa=0.2$ & $\kappa=0.3$ & $\kappa=0.5$ & $\Delta$ log-loss (\textperthousand) & $\Delta$ global (\%) & $\Delta$ max.\ cov.\ (\%) \\
\midrule
Correct & 1{,}000 & $55$ & $3$ & $4$ & $1$ & $0$ & $37$ & $+0.18$ & $0$ & $+5$ \\
 & 4{,}000 & $54$ & $9$ & $0$ & $0$ & $0$ & $37$ & $+0.01$ & $0$ & $+1$ \\\midrule
Omitted interactions & 1{,}000 & $33$ & $8$ & $11$ & $6$ & $4$ & $37$ & $+0.77$ & $-12$ & $+4$ \\
 & 4{,}000 & $3$ & $9$ & $12$ & $14$ & $12$ & $50$ & $+0.73$ & $-36$ & $+2$ \\\midrule
Heterogeneous slopes & 1{,}000 & $54$ & $8$ & $2$ & $6$ & $6$ & $24$ & $+0.27$ & $-5$ & $+2$ \\
 & 4{,}000 & $25$ & $22$ & $12$ & $14$ & $5$ & $22$ & $+0.14$ & $-21$ & $+2$ \\\midrule
Wrong link & 1{,}000 & $61$ & $18$ & $0$ & $1$ & $0$ & $19$ & $+0.22$ & $0$ & $+4$ \\
 & 4{,}000 & $72$ & $12$ & $3$ & $3$ & $1$ & $9$ & $+0.05$ & $0$ & $+1$ \\
\bottomrule
\end{tabular}
}
\end{table}

\begin{table}[t]\centering
\small
\caption{Sensitivity of \texttt{cep\_cv} to the number of folds and to the grid: percentage of replicates choosing ML / choosing the largest weight of the grid ($0.5$, or $2$ in the last column, whose grid adds $1$ and $2$); 30 replicates per row, same data for all columns.}\label{tab:cvsens}
\begin{tabular}{@{}llcccc@{}}\toprule
Scenario & $n$ & $K=3$ & $K=5$ & $K=10$ & $K=5$, grid to $2$ \\
\midrule
Correct & 1{,}000 & $50$ / $37$ & $57$ / $27$ & $50$ / $40$ & $57$ / $23$ \\
 & 4{,}000 & $47$ / $30$ & $43$ / $50$ & $43$ / $50$ & $43$ / $50$ \\\midrule
Omitted interactions & 1{,}000 & $33$ / $47$ & $30$ / $37$ & $30$ / $37$ & $30$ / $27$ \\
 & 4{,}000 & $0$ / $53$ & $3$ / $43$ & $3$ / $53$ & $3$ / $13$ \\\midrule
Heterogeneous slopes & 1{,}000 & $43$ / $37$ & $50$ / $37$ & $50$ / $33$ & $50$ / $27$ \\
 & 4{,}000 & $10$ / $33$ & $10$ / $23$ & $13$ / $23$ & $10$ / $17$ \\
\bottomrule
\end{tabular}
\end{table}

\begin{table}[t]\centering
\scriptsize
\caption{Rules for choosing $\kappa$ from the grid $\{0,0.05,0.1,0.2,0.3,0.5,1\}$ by 5-fold cross-validation, 30 replicates per scenario and the 20 GUSTO-I splits: percentage of replicates choosing ML and mean change of the chosen fit relative to ML on the test set.}\label{tab:cvrules}
\fitwidth{%
\begin{tabular}{@{}lllcccc@{}}\toprule
Scenario & $n$ & Rule & ML chosen (\%) & $\Delta$ global (\%) & $\Delta$ max.\ cov.\ (\%) & $\Delta$ log-loss (\textperthousand) \\
\midrule
Correct & 1{,}000 & Minimum gain (default) & $50$ & $0$ & $+6$ & $+0.19$ \\
 &  & Minimum gain, log-loss within 1 SE & $53$ & $0$ & $+5$ & $+0.17$ \\
 &  & Smallest weight within 1 SE of minimum gain & $90$ & $0$ & $+1$ & $+0.04$ \\
 & 4{,}000 & Minimum gain (default) & $60$ & $0$ & $+1$ & $0.00$ \\
 &  & Minimum gain, log-loss within 1 SE & $60$ & $0$ & $+1$ & $0.00$ \\
 &  & Smallest weight within 1 SE of minimum gain & $90$ & $0$ & $0$ & $0.00$ \\\midrule
Omitted interactions & 1{,}000 & Minimum gain (default) & $47$ & $-13$ & $+7$ & $+0.98$ \\
 &  & Minimum gain, log-loss within 1 SE & $50$ & $-11$ & $+3$ & $+0.72$ \\
 &  & Smallest weight within 1 SE of minimum gain & $77$ & $-6$ & $+2$ & $+0.30$ \\
 & 4{,}000 & Minimum gain (default) & $3$ & $-39$ & $+2$ & $+0.76$ \\
 &  & Minimum gain, log-loss within 1 SE & $3$ & $-28$ & $0$ & $+0.39$ \\
 &  & Smallest weight within 1 SE of minimum gain & $40$ & $-14$ & $-1$ & $+0.11$ \\\midrule
Heterogeneous slopes & 1{,}000 & Minimum gain (default) & $57$ & $-5$ & $+2$ & $+0.27$ \\
 &  & Minimum gain, log-loss within 1 SE & $57$ & $-5$ & $+1$ & $+0.15$ \\
 &  & Smallest weight within 1 SE of minimum gain & $93$ & $-2$ & $+1$ & $+0.04$ \\
 & 4{,}000 & Minimum gain (default) & $37$ & $-21$ & $+3$ & $+0.21$ \\
 &  & Minimum gain, log-loss within 1 SE & $40$ & $-17$ & $+1$ & $+0.12$ \\
 &  & Smallest weight within 1 SE of minimum gain & $80$ & $-4$ & $0$ & $+0.03$ \\\midrule
Wrong link & 1{,}000 & Minimum gain (default) & $67$ & $0$ & $+3$ & $+0.14$ \\
 &  & Minimum gain, log-loss within 1 SE & $67$ & $0$ & $+3$ & $+0.14$ \\
 &  & Smallest weight within 1 SE of minimum gain & $100$ & $0$ & $0$ & $0.00$ \\
 & 4{,}000 & Minimum gain (default) & $70$ & $0$ & $+1$ & $+0.04$ \\
 &  & Minimum gain, log-loss within 1 SE & $73$ & $0$ & $+1$ & $+0.04$ \\
 &  & Smallest weight within 1 SE of minimum gain & $90$ & $0$ & $0$ & $+0.01$ \\\midrule
GUSTO-I &  & Minimum gain (default) & $70$ & $-3$ & $-1$ & $0.00$ \\
 &  & Minimum gain, log-loss within 1 SE & $75$ & $-3$ & $-2$ & $0.00$ \\
 &  & Smallest weight within 1 SE of minimum gain & $100$ & $0$ & $0$ & $0.00$ \\
\bottomrule
\end{tabular}
}
\end{table}

\section{Which covariate do the gains point to?}\label{app:pointer}

In eight misspecified designs we call \emph{culprits} the covariate that
modifies the slope or the curvature of the base predictor
\(e=x^\top\beta^\star\), together with the covariates of an explicitly
added term (a design that rescales \(e\) contains products of the
modifier with every covariate, so this is a convention; the definition
of a culprit covariate is specific to the data-generating mechanism and
is not necessarily unique when the omitted structure involves several
interacting predictors): heterogeneous slopes (\(x_3\)), the four
designs of Table\nobreakspace{}\ref{tab:designs} (\(x_1\); \(x_1\);
\(x_3\); \(x_1\) and \(x_3\)), and three single omitted terms,
\(0.9x_1x_3\) (\(x_1\), \(x_3\)), \(-0.5x_2^2\) (\(x_2\)) and
\(0.9x_2x_4\) (\(x_2\), \(x_4\)). In 100 replicates with \(n=4000\) we
recorded the training gains \(S_j\) of the four covariates at ML, on the
mean path at \(\kappa=0.2\) and \(0.5\), and at the log-mean-exp fit
with \(\tau=0.25\) and \(\kappa=0.5\), which is close to the min-max
solution. Table\nobreakspace{}\ref{tab:pointer} reports how often the
covariate with the largest gain is one of the culprits, and the ratio of
the largest to the smallest gain, a measure of how sharply the gains
separate. The covariate with the largest gain at ML was a culprit in at
least 79\% of the replicates in seven designs. The method failed in the
design \(e(1-0.6x_3)+0.8x_1x_3\), in which both the slope and the effect
of \(x_1\) change with \(x_3\): there the pointer was right in 51\% of
the replicates, at the level of chance, and no version of CEP did
better. Compared with ML, the mean path at \(\kappa=0.5\) kept the same
ranking and increased the ratio in 5 of the 8 designs, because it
lowered the gains that all covariates share (with \(x_2x_4\) omitted it
also raised the share of correct pointers, although the ratio fell); the
near-min-max fit lowered the ratio in 7 of the 8 designs. At an exact
min-max solution with several active gains the ranking is undetermined,
so the min-max level can indicate that a departure exists but not which
covariate carries it.

The ranking can be complemented by tests. Referring each
\(2S_j(\hat\beta)\) to a \(\chi^2\) distribution with \(q_j-r_j=3\)
degrees of freedom and adjusting the four \(p\)-values by Holm's
procedure \citep{holm1979}, in the spirit of the closed testing
procedure for model updating of \citet{vergouwe2017}, at least one
covariate was significant at the 5\% level in all replicates in 6 of the
eight designs and in 43\% and 72\% of the replicates in the other two.
The tests were less useful for locating the departure: of the
significant covariates, \(25\)--\(64\)\% were culprits, because a large
departure in one covariate also raises the gains of the others above the
reference, and in the design where the ranking failed the culprits were
significant in only 17\% of the cases. In these simulated designs the
ranking of the gains was therefore more informative than their
significance about which covariate is involved. Neither identifies which
interaction or transformation is missing, or which change of the model
would improve calibration; we regard both as exploratory diagnostics,
not as a variable selection procedure. Under correct specification, in
the replicates of Section\nobreakspace{}\ref{sec:nulllevel}, the
family-wise rejection rate was 5.5\%, 3.0\%, 5.0\% at \(n=1{,}000\),
\(4{,}000\), \(16{,}000\); the \(\chi^2\) reference is conservative
because the weights \(\omega_k\) of
Section\nobreakspace{}\ref{sec:nulllevel} are at most one.

\begin{table}[t]\centering
\scriptsize
\caption{Percentage of replicates in which the covariate with the largest training gain $S_j$ is a culprit, with the mean ratio of the largest to the smallest gain in brackets; $n=4000$, 100 replicates. Chance: share of culprits among the four covariates. Near min-max: log-mean-exp, $\tau=0.25$, $\kappa=0.5$.}\label{tab:pointer}
\fitwidth{%
\begin{tabular}{@{}lccccc@{}}\toprule
Design (culprits) & Chance & ML & Mean, $\kappa=0.2$ & Mean, $\kappa=0.5$ & Near min-max \\
\midrule
Heterogeneous slopes ($x_3$) & 25\% & 100\% ($41.6$) & 100\% ($52.9$) & 100\% ($53.0$) & 100\% ($4.6$) \\
Omitted $x_1^2$ ($x_1$) & 25\% & 100\% ($2.6$) & 100\% ($4.6$) & 100\% ($8.1$) & 100\% ($5.9$) \\
Slope varying with $x_1$ ($x_1$) & 25\% & 99\% ($1.9$) & 100\% ($2.5$) & 100\% ($3.5$) & 99\% ($1.8$) \\
Curvature where $x_3=1$ ($x_3$) & 25\% & 100\% ($82.0$) & 100\% ($58.0$) & 100\% ($31.5$) & 99\% ($8.8$) \\
Slope and $x_1$ effect vary with $x_3$ ($x_1,x_3$) & 50\% & 51\% ($7.2$) & 51\% ($7.4$) & 51\% ($7.5$) & 47\% ($3.2$) \\
Omitted $x_1x_3$ ($x_1,x_3$) & 50\% & 100\% ($10.0$) & 100\% ($14.1$) & 100\% ($15.3$) & 100\% ($2.6$) \\
Omitted $x_2^2$ ($x_2$) & 25\% & 99\% ($12.6$) & 100\% ($11.2$) & 100\% ($11.3$) & 100\% ($9.2$) \\
Omitted $x_2x_4$ ($x_2,x_4$) & 50\% & 79\% ($13.2$) & 88\% ($6.9$) & 89\% ($6.5$) & 88\% ($3.8$) \\
\bottomrule
\end{tabular}
}
\end{table}

\section{Frozen features}\label{app:frozen}

In the frozen variant the recalibration features are evaluated at a
pilot \(\hat\pi\) and enter additively,
\(r_i=x_i^\top\beta+z_{ij}(\hat\pi)^\top\theta\), so the recalibrated
predictor is linear in \(\beta\) for fixed \(\theta\). Let
\(R=\sup_{\beta\in B,x}|x^\top\beta|\) and
\(w_{\min}=\sigma(R)\{1-\sigma(R)\}\).

\begin{theorem}[Strict concavity of the frozen criterion]\label{thm:frozen}
If $X$ has full rank and $\lambda<\bar\lambda(B)=4w_{\min}/(1-4w_{\min})$, the frozen $M_n$ is $\mu$-strongly concave on $B$
with $\mu=\{(1+\lambda)w_{\min}-\lambda/4\}\lambda_{\min}(X^\top X)>0$, for the mean, the maximum and the log-mean-exp aggregates and
for every $\Theta_j\ni0$. Being also upper semicontinuous, as an infimum of continuous functions, it has a unique maximiser over $B$.
\end{theorem}
\begin{proof}
For one family, $\ell_n-\lambda S_j=\inf_\theta F_\theta$ with $F_\theta=(1+\lambda)\ell_n(\beta)-\lambda h_j(\beta,\theta)$. Since $r_i$ is linear in
$\beta$, $\nabla^2F_\theta=-X^\top\{(1+\lambda)W-\lambda W_\theta\}X\preceq-\mu I$ uniformly in $\theta$, because $W_\theta\preceq I/4$. An infimum of
$\mu$-strongly concave functions is $\mu$-strongly concave. The mean is an infimum over $(\theta_1,\dots,\theta_N)$ of the same form;
the maximum gives $\min_j(\ell_n-\lambda S_j)$; for the log-mean-exp, by the Gibbs variational principle,
$\ell_n-\lambda\A_\tau(S)=\inf_\omega\{\sum_j\omega_j(\ell_n-\lambda S_j)+\lambda\tau\,\mathrm{KL}(\omega\Vert\mathrm{unif})\}$, with $\omega$ in the
simplex, again an infimum of $\mu$-strongly concave functions plus terms that do not depend on $\beta$.
\end{proof}

\begin{remark}[Pilot]\label{rem:pilot}
For frozen variants the consistency argument holds uniformly in the pilot $\pi\in B$, because the identification
margin $L(\beta^\star)-\sup_{\Vert\beta-\beta^\star\Vert\ge\epsilon}L(\beta)$ does not depend on $\pi$. Hence the pilot need not be
consistent, and every iterate of re-freezing and every fixed point are consistent, provided the standardisation
constants computed at the pilot stay in a compact set on which the basis functions are continuous; in particular the
standard deviation of the pilot logit must stay away from zero, which excludes pilots with nearly zero slopes.
\end{remark}

If the features span the column space of \(X\) the frozen penalty is
void. Table\nobreakspace{}\ref{tab:frozen} compares the variants.

\begin{table}[t]\centering
\small
\caption{Exact and frozen variants. Left: RMSE to $\beta^\star$ under correct specification, 100 replicates. Right: omitted interactions, $n=4000$, 30 replicates; test log-loss, AUROC and subgroup miscalibration (mean and maximum over the covariates, per 1000 observations).}\label{tab:frozen}
\fitwidth{%
\begin{tabular}{@{}lccccccc@{}}\toprule
Variant & RMSE $n=500$ & RMSE $n=2{,}000$ & RMSE $n=8{,}000$ & log-loss & AUROC & $S$ mean & $S$ max \\
\midrule
ML & $0.388$ & $0.189$ & $0.100$ & $0.4827$ & $0.7835$ & $4.28$ & $8.60$ \\
Exact, mean, lambda 1 & $0.392$ & $0.189$ & $0.100$ & $0.4827$ & $0.7836$ & $4.08$ & $8.54$ \\
Exact, mean, lambda 5 & $0.411$ & $0.192$ & $0.100$ & $0.4831$ & $0.7835$ & $3.89$ & $8.65$ \\
Exact, soft max tau 1, lambda 5 & $0.429$ & $0.194$ & $0.100$ & $0.4873$ & $0.7779$ & $5.43$ & $7.76$ \\
Re-frozen polynomial, lambda 5 & $0.429$ & $0.204$ & $0.109$ & $0.4843$ & $0.7821$ & $5.99$ & $10.12$ \\
Re-frozen isotonic, lambda 5 & $0.486$ & $0.218$ & $0.108$ & $0.4828$ & $0.7835$ & $4.34$ & $8.69$ \\
\bottomrule
\end{tabular}
}
\end{table}

The frozen variants have finite-sample guarantees, but in our designs
they did not reduce out-of-sample miscalibration as the exact estimator
did, which is why the main text concerns the exact estimator.

\section{Software and reproducibility}\label{app:software}

Analytic gradients and Hessians agreed with central finite differences
to a relative error of \(5\cdot10^{-8}\) for quadratic polynomial
families and \(2\cdot10^{-5}\) for monotone cubic splines; \(\kappa=0\)
reproduced \texttt{glm} to \(10^{-10}\), and with \(\varepsilon=0\) the
recalibration gain reproduced half the likelihood-ratio statistic of
\texttt{glm} on the recalibration model to a relative error of
\(2\cdot10^{-10}\). With \(n=10^5\), \(p=10\) and \(N=10\) families, a
five-point path took \(48\) seconds without the global search and
\(2277\) seconds with it (one core), so for large problems the search
dominates the cost. The Newton iteration stops when the decrement is
below \(10^{-10}(1+|M_n|)\); when the line search cannot improve because
inner fits are solved to finite precision, it accepts if the decrement
is below \(10^{-7}(1+|M_n|)+10^{-6}(1+\lambda)\).

All numerical results, tables and figures in this paper were generated
by R code embedded in the manuscript source. The R package \texttt{CEP}
(version 0.8.0, used with R 4.3.3), the manuscript source and the
analysis code are available from the author on request.

  \bibliography{references.bib}

\end{document}